\pdfoutput=1
\documentclass[manuscript,screen,nonacm]{acmart}

\AtBeginDocument{}

\setcopyright{acmlicensed}
\copyrightyear{2026}
\acmYear{2026}
\acmDOI{XXXXXXX.XXXXXXX}
\acmConference[CHI '27]{ACM Conference on Human Factors in Computing Systems}{May 10--14, 2027}{Pittsburgh, PA, USA}
\acmISBN{978-1-4503-XXXX-X/2018/06}

\usepackage{tcolorbox} \tcbuselibrary{breakable} \usepackage{subfig}
\usepackage{enumitem}
\usepackage{array}

\begin{document}

  \titlenote{This is the authors' version of a paper accepted at the ACM Conference on Human Factors in Computing Systems (CHI~'27).}
\title[Why Adolescents’ Attempts to Manage Personalization Backfire]{``I Don’t Like That, Show Me Less'': Why Adolescent’s Attempts to Manage Personalization on Social Media Backfire, and How Design and Policy Can Support Them Better}

\author{Luka Bekavac}
\email{luka.bekavac@unisg.ch}
\orcid{0009-0009-3598-3012}
\affiliation{\institution{University of St. Gallen}
  \city{St. Gallen}
  \country{Switzerland}
}
\author{Alice Palmieri}
\email{alice.palmieri@student.unisg.ch}
\orcid{0009-0009-7863-9721}
\affiliation{\institution{University of St. Gallen}
  \city{St. Gallen}
  \country{Switzerland}
}
\author{Jannis Strecker-Bischoff}
\email{jannis.strecker-bischoff@unisg.ch}
\orcid{0000-0001-7607-8064}
\affiliation{\institution{University of St. Gallen}
  \city{St. Gallen}
  \country{Switzerland}
}

\author{Simon Mayer}
\email{simon.mayer@unisg.ch}
\orcid{0000-0001-6367-3454}
\affiliation{\institution{University of St. Gallen}
  \city{St. Gallen}
  \country{Switzerland}
}
\author{Aurelia Tamò-Larrieux}
\email{aurelia.tamo-larrieux@unil.ch}
\orcid{0000-0003-3404-7643}
\affiliation{\institution{University of Lausanne}
  \city{Lausanne}
  \country{Switzerland}
}

\renewcommand{\shortauthors}{Bekavac et al.}

\begin{abstract}
Social media platforms personalize young users' feeds through recommender systems, shaping what they encounter online. Personalization makes feeds enjoyable but raises concerns about excessive use, homogeneous recommendations, and exposure to harmful content. Pressured by regulation, platforms increasingly offer controls that promise users agency, yet whether young users can find, understand, and use them is unclear. In a mixed-methods workshop study in Switzerland, 18 children (10--14) and 12 older adolescents (16--20) drew and discussed their filter bubbles, attempted to diversify preconfigured Instagram feeds, and completed an algorithmic awareness scale before and after. Children's awareness scores rose on all dimensions, yet this did not translate into effective control: they could not locate explicit personalization controls and used actions, such as \textit{commenting}, that recommenders read as engagement, thereby inadvertently reinforcing patterns they tried to get rid of; older adolescents used purpose-built controls to reach their goals. We derive five design requirements and their policy implications, arguing that platform assessments should evaluate controls' practical usability, not merely their availability.
\end{abstract}


\begin{teaserfigure}
  \includegraphics[width=0.48\textwidth]{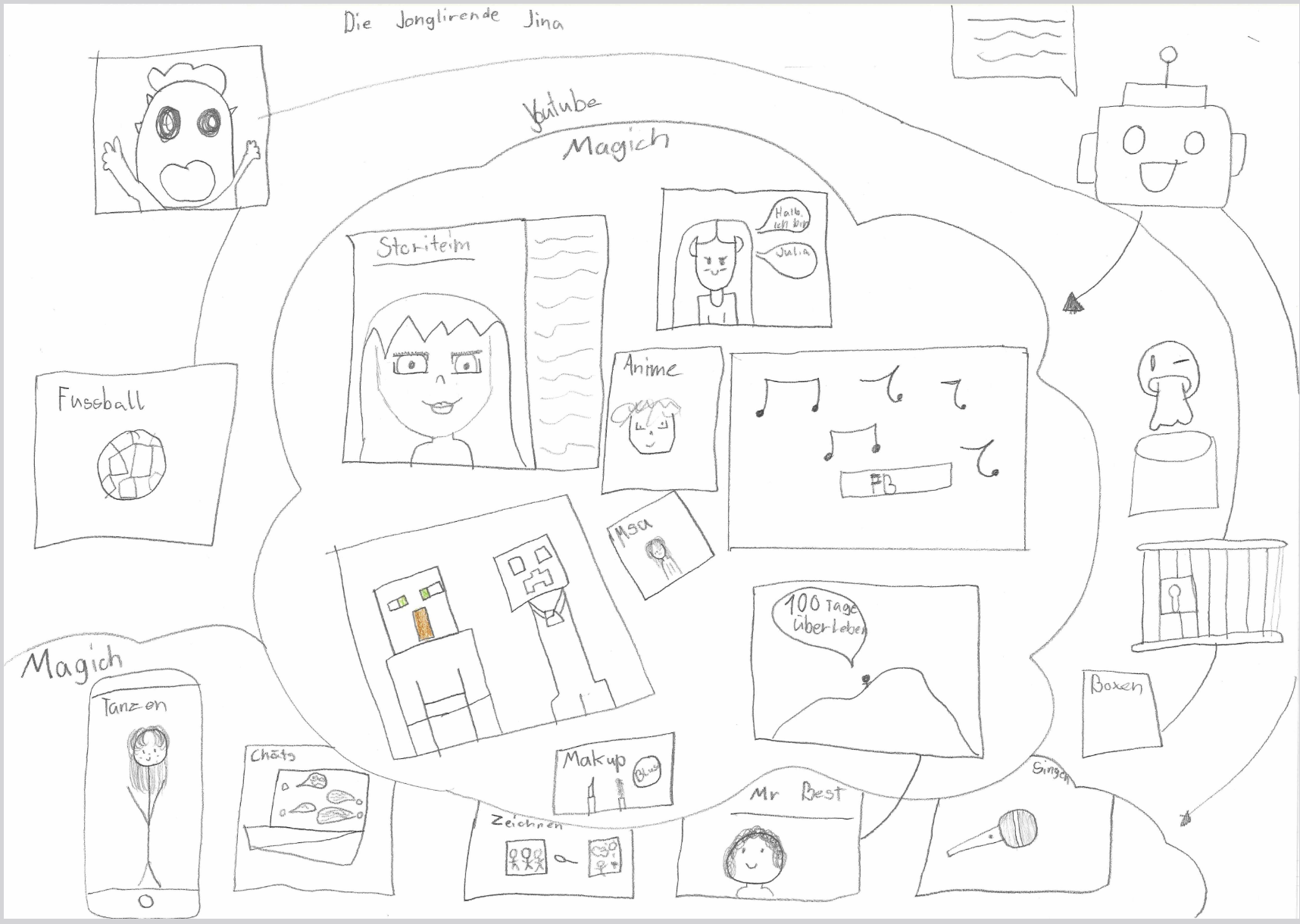}
  \hfill
  \includegraphics[width=0.455\textwidth]{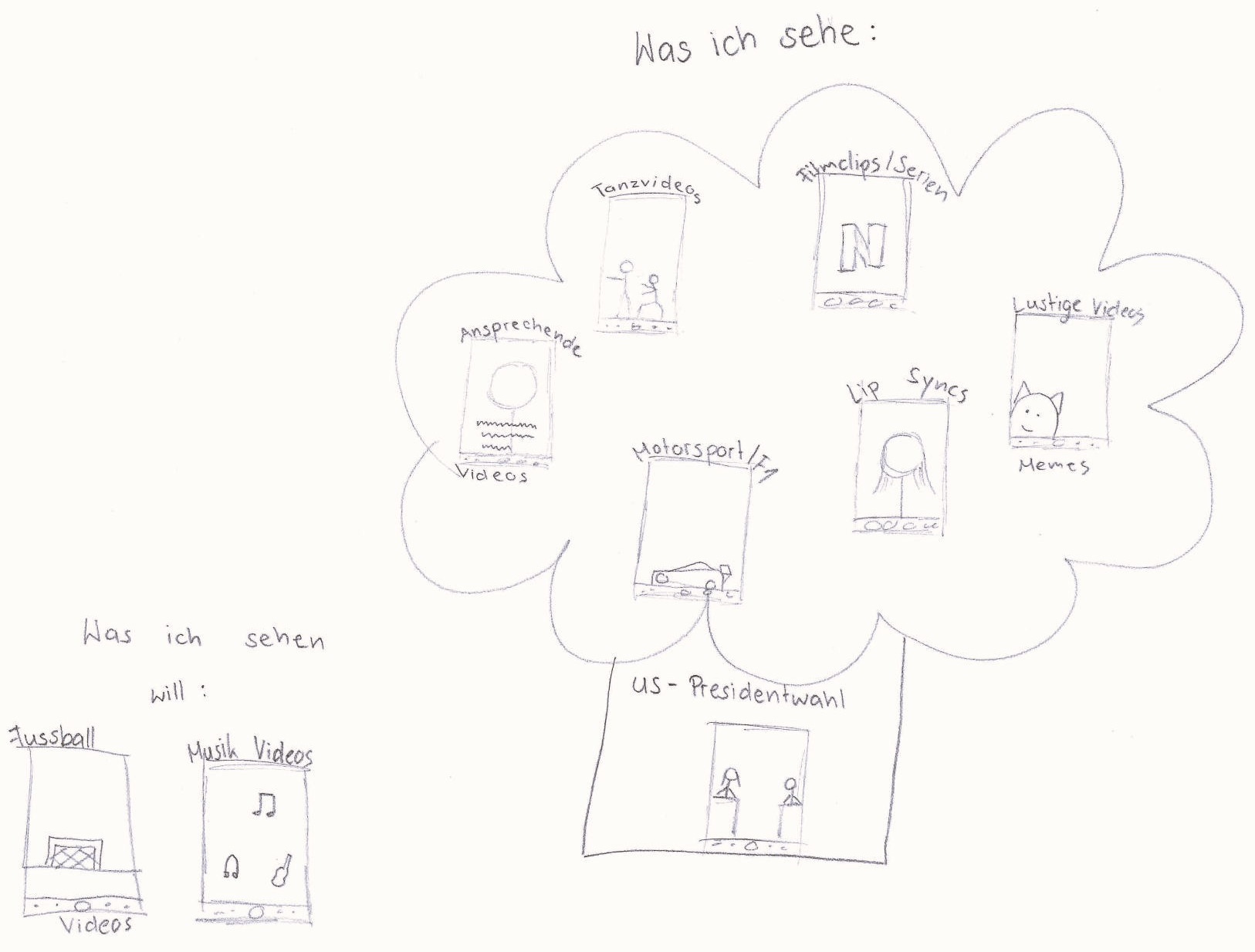}
  \caption{Two hand-drawn filter bubbles drawn by workshop participants, depicting the content the participants encounter on social media (lip-sync-videos, memes, etc.) and anthropomorphizing the recommender algorithm (left drawing).}
  \Description{The image shows two hand-drawn filter bubbles created by participants. The first bubble on the left includes sketches of various media content such as a soccer ball, a person dancing, a cartoon of a wizard, and a stack of photos. These symbols represent different types of social media content like sports and magical themes. The second bubble on the right, labeled "Was ich sehe" ("What I see"), contains drawings of diverse content like a figure watching a video, a meme, a music note, and a political figure referencing US politics. In the same drawing, on the bottom right it says "Was ich sehen will" ("What I want to see") with soccer videos and music videos as themes.}
  \label{fig:teaser}
\end{teaserfigure}

\maketitle

\section{Introduction}

The impact of social media on young people has become a growing concern for regulators and courts. Research has long linked engagement-optimized platform design to overuse and to exposure to harmful content~\cite{SM-usage, Nguyen2025, Dekker2025, Amnesty, ccdh2022deadly}, and policy responses are now taking effect on several continents. One approach is centered on age-based \textit{access restrictions}: Australia has attempted to bar under-16-year-olds from holding social media accounts since December 2025~\cite{AUS-SMMA2024}, and several other countries are debating similar measures~\cite{galissaire_agegate_2026, tech_policy_press_global_2026, vigil_youth_2026}. A second approach focuses on regulating the \textit{design} of social media features, and requires platforms to \textit{adapt} their systems while preserving access to their services for users. In the United States, this latter approach has been the focus in the August 2026 Meta Agreement with 52 bipartisan attorneys general over claims that Instagram and Facebook were engineered to be habit-forming for minors~\cite{NPR2026MetaSettle}. Meta agreed to several product changes, including the addition of a non-algorithmic feed that minors can choose as their default, and the option of turning off autoplay~\cite{meta2026agreement}. Regulation of recommender and interface design also plays a large role in the European Union, where the 2022 Digital Services Act (DSA)~\cite{DSA2022} obliges Very Large Online Platforms (VLOPs) to assess and mitigate systemic risks to minors, including to their mental health (Articles 34 and 35 DSA), and to offer the option of a recommender system not based on profiling (Article 38 DSA).

Personalization is the central target of design-level regulation. \emph{Algorithmic personalization}, ``the adaptation of information according to the user's individual needs, preferences, or behavior''~\cite[p.~2]{Moravec2025}, is what makes a feed worth opening, and users value it~\cite{McDonald2024}: adults who switched TikTok to its less personalized EU feed for a week used the app 40 minutes less per day but enjoyed it far less, and most intended to switch back~\cite{Dekker2025}. The same mechanism produces two harms that reinforce each other. At the \textit{usage level}, engagement optimization makes scrolling hard to stop~\cite{SM-usage, Nguyen2025, Dekker2025}. At the \textit{content level}, the feed narrows: past engagement determines what is shown next, which shapes future engagement, a loop described variously as echo chambers~\cite{Sunstein2017, Cinelli2021}, filter bubbles~\cite{pariser2011, ZuiderveenBorgesius2016}, and rabbit holes~\cite{Ribeiro2020, Amnesty}. Each pass makes the feed harder to leave and less diverse. In February 2026, the European Commission (EC) preliminarily found that TikTok's, Instagram's, and Facebook's designs can be addictive and that the platforms fail to assess and mitigate the resulting risks~\cite{ec2026tiktok_addictive_design, ec2026addictive_design}.

Design regulation relies on platforms offering \textit{controls}: features through which users, including minors, steer their own personalization.\footnote{See \url{https://transparency.meta.com/features/user-control-shape-your-experience-on-meta-platforms/}. Last updated March 2, 2026. Last accessed September 9, 2026.} These include options to \emph{Unfollow}, \emph{Snooze}, declare \emph{Not Interested}, and, in the EU, switch to the DSA-mandated \textit{non-personalized feed}. Such \textit{explicit} controls, however, are only effective when they increase user agency in practice, and hence when users can find, understand, and use them. For adults, the evidence on whether they increase such agency is sobering: controls are buried in menus~\cite{Mildner_2023, Flynn2025}, opaquely labeled~\cite{Smith2021DarkPatterns}, inconsistently effective~\cite{Panoptykon2023AlgorithmsTrauma, Mozilla2022DoesButtonWork}, or unknown~\cite{wu-rethinking-chi26, 10.1145/3544548.3581489}. Uptake data are even worse: Internal figures released in US litigation show that screen-time tools, take-a-break reminders, and parental controls reach fewer than 2\,\% of minor users, and that Instagram's \emph{Not Interested} control, which Meta presents as a core mitigation for recommender-system risks, was used by 0.029\,\% of users between November 2023 and April 2024~\cite[pp.~28--29]{KGI2026MeasuringRisk}. \textit{Explicit} controls are, furthermore, only one factor that contributes to the personalization of a platform feed; \textit{implicit} engagement signals, such as liking, commenting, searching, following, or the time spent reviewing content, greatly influence personalization.
For minors, we know even less: children and adolescents are broadly aware of personalization and have developed intuitive strategies to influence their feeds~\cite{Goray-Shoenebeck, Malcorps, deGroot2023, Ernst2024, Kresin2025, Wang2022, McDonald2024}, but, to our knowledge, no study has observed whether they can, \textit{in practice}, \textit{locate, understand, and operate} the controls platforms provide, or how this differs between younger and older minors. Audits do not close this gap: they document that controls exist, but not whether anyone can use them~\cite{dsa-audit, Admin_Admin_2025, KGI2026MeasuringRisk}. Asking minors themselves is also a matter of rights: children are entitled to be heard in decisions that affect them, including online~\cite{UNCRC-GC25, livingstone2024best}, and the EC's 2025 guidelines call for their participation in designing platform safety measures~\cite{EC-guidelines}. Based on these gaps, we formulate three empirical research questions (RQ) and one regulation-oriented RQ:
\begin{itemize}
    \item \textbf{RQ1:} How do children and older adolescents conceptualize personalization and filter bubbles, and how does their algorithmic awareness change after a hands-on workshop?
    \item \textbf{RQ2:} Which strategies do they use to manage their personalization, and how well do the controls that platforms provide support these strategies in practice?
    \item \textbf{RQ3:} What kind of control over personalization do they want, and what design requirements follow?
    \item \textbf{RQ4:} Given RQ1--RQ3, what would have to be mandated, by whom, and in what form, for platforms to provide adolescents with effective controls?
\end{itemize}

To respond to these questions, we conducted two 90-minute workshop studies in Switzerland with 18 children (10--14) and 12 older adolescents (16--20) that explore their perceptions of personalization and filter bubbles on social media. Participants completed the \emph{Algorithmic Media Content Awareness} (AMCA) scale~\cite{AMCA_scale} before and after each workshop and drew and discussed their own filter bubbles. To study the effectiveness of personalization controls in practice, we placed participants in artificially created filter bubbles that they then tried to diversify using whatever explicit and implicit controls they could find. Facilitators recorded which controls participants found, how they interpreted them, and where their strategies failed.

\begin{tcolorbox}[breakable, colback=gray!10, colframe=black, title=This paper contributes:]
\begin{itemize}[leftmargin=*]
    \item \textbf{A filter-bubble escape approach for observing personalization control in practice (method)}. Social media sock-puppet accounts are steered into homogeneous feeds and handed to participants, who then try to diversify their feed using explicit and implicit platform controls. The method records what controls participants find and how they understand them, as well as what strategies they used and where these failed or succeeded. This contributes to uncovering (mis)conceptions and strategies of controlling social media feeds; it can be combined with other instruments.

    \item \textbf{Comparative evidence of breakdowns in personalization controls (finding)}: We show how discoverability, interpretation, and effectiveness of platform tools differ between our younger and older participants. Children did not open settings but rather stayed with actions that are directly available in the feed. Many of these are engagement behaviors, which the recommender reads as interest, hence some strategies backfired. We further show that children explicitly avoided some privacy controls due to misunderstanding of what they would entail.

    \item \textbf{Evidence that awareness is not control (finding)}: Our results show that the workshop raised children's algorithmic awareness on the dimensions of the AMCA scale, yet the children still used counterproductive strategies, indicating that literacy measures alone do not make controls effective.

    \item \textbf{Design implications and regulatory approaches (finding)}: We propose a path forward for better youth-facing personalization controls which consider practical usability and effectiveness, not merely the formal existence of explicit controls, and link this proposal with current developments in the regulation of VLOPs.
\end{itemize}
\end{tcolorbox}
\section{Related Work}

Three bodies of work inform this study: what adolescents know and believe about personalization (Section~\ref{sec:related-skills}), why they should have a say in controlling it (Section~\ref{sec:related-personalization}), and which specific controls Instagram offers and whether they work (Section~\ref{sec:related-instagram}).

\subsection{Adolescents' Algorithmic Skills}
\label{sec:related-skills}

Michiels et al.\ define \textit{technological filter bubbles} as ``a decrease in the diversity of a user's recommendations over time \ldots\ resulting from the choices made by different recommendation stakeholders''~\cite[p.~275]{michiels2022}, of which users' own engagement is the most significant~\cite{michiels2022, pariser2011}. Whether stable, isolating bubbles result is debated~\cite{michiels2022}, but sock-puppet audits show recommenders collapsing topical and source diversity within hours~\cite{SOAP}, and homogeneity can reinforce overuse and amplify harmful content~\cite{Dekker2025, DCU, UCL, Amnesty, ccdh2022deadly}. We use ``filter bubble'' in this user-facing sense of \textit{experienced homogeneity}, because it matches how young users describe their feeds. Navigating such a feed requires algorithmic skills: \textit{awareness} that personalization occurs and \textit{understanding} of how it works, including that one's own actions---managing permissions, setting preferences, giving feedback---shape what the algorithm shows next~\cite{Gruber+Hargittai, Livingstone-Jessen2025, Dogruel2022, Dogruel2021, wu-rethinking-chi26}.

Children and adolescents are \emph{generally} aware that algorithms filter what they see, and this awareness is experiential: they notice that liking or following leads to more of the same~\cite{Malcorps, Goray-Shoenebeck, deGroot2023, Ernst2024, Wang2022, McDonald2024, Kresin2025, Livingstone-Jessen2025, kahila2024, CHAITok}. They struggle, however, with the \emph{exact} mechanism: they lack vocabulary for how filtering works, underestimate how much data is collected, and rarely recognize its commercial purpose~\cite{deGroot2023, Kresin2025, Wang2022, Goray-Shoenebeck, CHAITok}; implicit signals such as dwell time are especially hard to grasp~\cite{Goray-Shoenebeck}. Where explanation fails, folk theories fill in: ``intuitive, informal theories that individuals develop to explain the outcomes, effects, or consequences of technological systems''~\cite[p.~3]{folk-theories1, folk-theories2}, such as the algorithm as a biased ``strainer'' suppressing certain identities~\cite{Karizat2021} or as a mirror that confirms one's sense of self~\cite{McDonald2024}.

Attitudes are ambivalent. Adolescents appreciate personalization for finding content and saving time~\cite{Goray-Shoenebeck, Malcorps, deGroot2023, McDonald2024, LacziPoser2025}, but feel spied on when it works ``too well''~\cite{Goray-Shoenebeck, deGroot2023, McDonald2024, Wang2022, Ernst2024, Malcorps, CHAITok, Bell} and irritated when it misreads them~\cite{Swart2021, BrissonBoivin2021}. They act on this: reported strategies range from liking and (un)subscribing to keyword search and creating second accounts to see beyond their bubble~\cite{Goray-Shoenebeck, Malcorps, Kresin2025, deGroot2023, Ernst2024, McDonald2024}. When platforms offer no adequate tools or explanations, they report resignation and loss of control~\cite{Wang2022, Swart2021, deGroot2023}. The literature accordingly calls for algorithm literacy that builds on this experiential knowledge through active manipulation~\cite{deGroot2023, Kresin2025} and for tools that let adolescents exercise their rights~\cite{CHAITok}.
However, this evidence is almost entirely self-reported: what adolescents \emph{say} they understand and do, {gathered through interviews, focus groups, diaries, and surveys~\cite{Ernst2024, leonhard_being_2026, deGroot2023}}, and not whether their strategies work when they try them on a real feed. {This becomes important because where studies have related awareness to behavior, more awareness does not reliably mean more control: knowing how algorithms work does not necessarily lead young people to intervene~\cite{Swart2021}, adolescents report a persistent sense of limited control despite high awareness~\cite{winstone_algorithmic_2026}, and German adolescents with higher algorithm awareness report more \emph{indifferent} behavior, continuing to scroll so as not to send signals to the algorithm~\cite{leonhard_being_2026}. The few studies that observe behavior involve young adults~\cite{Swart2021, Fabbri2026Feeding}, or place their focus on completing a delimited task, such as reporting a post~\cite{dong_available_2026}.}

{Moreover, although prior work gives reasons to expect differences between children and adolescents~{\cite{livingstone_developing_2014, starks_childrens_2024}}, no study has simultaneously observed the behavior of these two groups, so whether differences in understanding carry over into differences in what children and adolescents can \emph{do} with a platform's controls is unknown. RQ1 and RQ2 address both gaps.}

\subsection{Personalization}
\label{sec:related-personalization}

\subsubsection{Algorithmic Personalization and Control}

Recommender-systems research has distinguished two ways in which users shape what they are shown~\cite{jawaheer_modeling_2014, jannach_user_2017}. Through \emph{explicit} controls, users state preferences or give feedback on purpose, for example by switching personalized ranking off. \emph{Implicit} feedback is inferred from ordinary behavior such as clicks, likes, comments, and dwell time. Li et al.\ specified this dichotomy further~\cite{li_beyond_2025}. They distinguish \textit{intentional} and \textit{unintentional implicit feedback} to capture indirect and ordinary behaviors that users perform (in)deliberately to steer their feed. In this paper, \emph{personalization controls} are explicit controls; liking, commenting, following, and searching are \emph{behaviors that indirectly influence personalization}. \emph{Agency} denotes users' capacity to shape their feed by either route, as distinct from \emph{self-control} over the time they spend.

Literature points to challenges both in the interpretation of explicit and (un)intentional implicit feedback. Many users do not know explicit controls exist: 44\% of surveyed YouTube users did not know about \emph{Not interested}~\cite{liu2024trainyoutuberecommenderavoid}, and those who use them are unsure how their feedback is taken into account~\cite{hong_why_2025}, also because unwanted content often returns despite repeated attempts to remove it~\cite{vera_theyve_2025, mccrosky_does_2026}. Implicit feedback can be misinterpreted by platforms~\cite{li_beyond_2025, vera_theyve_2025, chang_mend_2026}.

Personalization is therefore not only a matter of individual skill; it raises questions of control and well-being that regulators are beginning to answer. Users should be, and feel, in control of their feeds~\cite{elicitation-CHI26, Bonsai2025}: self-control and agency are the core of \textit{digital well-being}, the ability to align digital habits with one's long-term goals~\cite{Lyngs-selfcontrol2019}. Personalized feeds undermine both, through opacity~\cite{eckles2022algorithmic, wu-rethinking-chi26, Bonsai2025} and through engagement loops that are hard to leave~\cite{SM-usage, Nguyen2025}---Milton et al.\ call TikTok's feed a ``runaway train'' that users ``cannot control but feel that they cannot leave''~\cite{10.1145/3544548.3581489}. Users lose track of time~\cite{Dekker2025, Yang2024, Roberts2022}, and reducing personalization measurably reduces use and increases perceived control~\cite{Dekker2025}. Whether this amounts to ``social media addiction'' is contested: it is not an established disorder~\cite{Moretta2025, Dumitrescu2023, Andreassen2015, Kuss2011, Kircaburun2018, Cecchinato2019, EG, haidt2024anxious}, a causal link to minors' mental health is unproven~\cite{HaidtCollaborativeReview, ECAT-mentalhealth, Liu2024, hampton_constrained_2026}, effects vary by person and context, and positive effects are also documented~\cite{Dyer2024, ECAT-mentalhealth, Cocchi2025, Vaid2024, chen-mobilephone}. What is not contested is that users, including minors, want and lack control over the loop.

\subsubsection{Improving Personalization Through Co-Design and Participation}

Involving users in the design of controls has a track record with adults. Co-design on YouTube showed that recommendations and autoplay undermine users' sense of agency while search, playlists, and subscriptions support it, and that users want control that adapts to whether they arrive with a goal or to browse~\cite{Ulrik_agency}, and a 70-minute workshop in which students explore the available self-control tools and commit to one or two improved their digital self-control months later~\cite{Lyngs-selfcontrol2019}. For minors the argument is more fundamental: digital safety requires proactively involving young users in the creation of the spaces they inhabit~\cite{nyhan-IDC26}. \textit{Child-centered design} presents itself as a valuable approach to enable such involvement, as it places children’s rights, experiences, and ideas at the core of decision-making~\cite{HadfieldHill2020}. Building digital environments that are secure, empowering, and developmentally appropriate means actively supporting youth agency and integrating education directly into the co-design of safety practices~\cite{Livingstone2023, Gasser+Cortesi, Marsden2022, Grace-Abel-Salen}.

\subsubsection{Personalization and Policy} European policy is increasingly reflecting this standard. The 2022 DSA in the European Union mandates VLOPs, such as Instagram, to guarantee a high level of privacy, safety, and security for minors on their services (Article 28 DSA). The 2025 EC Guidelines~\cite{New_EU_guidelines} operationalize this by emphasizing a culture of \textit{child participation}: Platforms are directed to actively involve children in the design of their services in an ethical and inclusive way, and to establish transparent feedback loops demonstrating how minors' input has directly influenced platform safety and functionality~\cite[p.~32]{New_EU_guidelines}.
The guidelines also say what controls for minors should look like: Explicit user-provided signals should take precedence over behavioral ones, each recommendation should be explainable, and minors should be able to select the content categories they are most or least interested in~\cite{New_EU_guidelines}, which turns the general control requirements of Articles 27 and 38 into a compliance benchmark for minors~\cite{Fabbri2026Feeding}.
Adolescents want a voice in governance~\cite{nyhan-IDC26}. However, this participation mandate risks failing in practice. In the broader roll-out of the DSA---specifically regarding systemic risk management---stakeholder engagement has already been marginalized, as voiced by civil society organizations~\cite{dsa_civil_society_coordination_group_initial_2025, jozwiak_dsas_2025, reich_civic_2025}. Current implementations treat users primarily as sources of data or complaints rather than active co-designers~\cite{nyhan-IDC26}. This dynamic breeds a participation paradox: while adolescents desire a voice in governance, they do not have trust that their input will lead to meaningful positive changes on platforms~\cite{nyhan-IDC26}.

This body of work motivates \emph{why} adolescents should be able to shape the controls that govern their feeds, but it stops short of asking whether the controls platforms already offer let them do so today. Our workshop study addresses this by observing adolescents attempt to exercise control in practice (RQ2), before asking what more effective, co-regulated controls would need to look like (RQ3, RQ4).

\subsection{Managing Personalization on Instagram}
\label{sec:related-instagram}

Instagram is among the most used platforms by young people. In the US, 60\% of teens use it, rising from 44\% at 13--14 to 75\% at 15--17~\cite{pew2025teens}; among Swiss adolescents, daily or near-daily use rises from 52\% at 12--13 to 94\% at 16--17~\cite[p.~51]{JAMES2024}, and even tweens (8--12) average 18 minutes of social media a day~\cite{commonsense2021}. {Meta's documentation discloses 442 ranking signals across ten Instagram recommender systems, including Feed, Reels, and Explore, but only 55 user control options~\cite{Fabbri-RecSys}. These signals combine explicit engagement (likes, follows) with implicit behavior (dwell time, scrolling, whether a user reshares or comments).}\footnote{\url{https://transparency.meta.com/features/explaining-ranking/}. Last updated December 31, 2023. Last accessed September 9, 2026.} Two consequences matter here: Nearly every interaction, including a comment, is read as interest, and the feed a minor sees is the product of that reading.

Meta provides a range of controls for managing personalization (Table~\ref{tab:ig-tools}), available to all users irrespective of age,\footnote{\url{https://transparency.meta.com/features/explaining-ranking/ig-feed/}. Last updated June 29, 2026. Last accessed September 9, 2026.} and states that they are developed under its ``Best Interests of the Child Framework,'' which lists youth co-design and age-appropriate design among six guiding considerations~\cite[p.~85]{MetaInstagramSRA2024}.\footnote{\url{https://www.ttclabs.net/news/metas-best-interests-of-the-child-framework}. Last updated November 4, 2025. Last accessed September 9, 2026.} Whether the controls work is another matter. Audits of YouTube's equivalent buttons show they \emph{can} work when used---\emph{Not interested} removed about 88\% of unwanted homepage recommendations for sock-puppet accounts~\cite{liu2024trainyoutuberecommenderavoid}---but on Instagram and TikTok controls are inconsistently effective~\cite{Panoptykon2023AlgorithmsTrauma, Mozilla2022DoesButtonWork}, and a review of 47 child-safety tools on Instagram found most flawed or circumventable, with only 17\% providing proactive or default protection~\cite{Bejar2024}. The failure mode, in other words, is less that controls do nothing than that users do not reach them. Fabbri et al.\ reach the same conclusion from the design side: on Instagram, giving feedback on a post takes the post menu plus several further steps, and even in a prototype built to meet the DSA's control requirements, with every control explained in a walkthrough, adult participants who used social media daily and knew how recommenders work tended not to use the controls unless prompted, preferred plain like and dislike feedback over topic sliders and algorithm parameters, and let their use decline once the prompts stopped~\cite{Fabbri2026Feeding}.

\begin{table}[h]
\centering
\caption{Overview of Instagram controls for managing feed personalization (source: \url{https://transparency.meta.com/features/explaining-ranking/})}
\label{tab:ig-tools}
\begin{tabular}{p{3.5cm}p{10.5cm}}
\toprule
\textbf{Tool} & \textbf{Description / Effect} \\
\midrule

\textit{Mute} & Hides posts from a selected account without unfollowing. \\

\textit{Hide} & Removes a specific post from the feed and helps limit similar content from appearing. \\

\textit{Unfollow} & Stops showing posts from a selected account entirely. \\

\textit{Snooze Suggested Posts} & Temporarily ``pauses'' all suggested posts for 30 days. \\

\textit{Sensitive Content Control} & Adjusts how much potentially sensitive content appears in the Explore, Reels, and Search views. \\

\textit{Following} & Switches to a feed that only shows posts from followed accounts, without recommended content; reached by tapping the Instagram logo on the home screen. On tablets, a \textit{Latest} option orders these posts reverse-chronologically. \\

\textit{Favorites} & Adds an account to a favorites list and prioritizes its posts in the main feed or shows them in a dedicated feed, reached by tapping the Instagram logo on the home screen. \\

\textit{Non-personalized Feed} & Switches to a chronological feed that only shows posts from followed accounts (no algorithmic suggestions). \\

\textit{Not Interested} & Marks a suggested post as not relevant, reducing the likelihood of seeing similar content. \\

\textit{Report} & Flags content that violates community guidelines (spam, misinformation, harmful content); similar content is shown less frequently. \\

\textit{Save} & Saves posts to personal or shared collections; allows revisiting and organizing content. \\

\textit{Share} & Allows sharing a post via chat, story, or external apps and sites. \\

\bottomrule
\end{tabular}
\end{table}

The DSA's independent audits (Article 37) do not close this gap. Nor do its control obligations: because Articles 27 and 38 do not specify what the ``parameters'' and ``options'' users may modify must consist of, platforms can meet them with minimal tools~\cite{Fabbri2026Feeding}. Auditors, in turn, verify that a mitigation exists, not that it is effective~\cite{dsa-audit, Admin_Admin_2025}: EY's 2024 audit of Instagram confirms that Meta explains its recommender parameters and user options in plain language~\cite{EY2024}, without asking whether anyone finds them; TikTok cites its screen-time dashboard as a mitigation~\cite[p.~49]{TikTok-assessment} although internal documents show it barely changed teens' usage~\cite{Allyn_2024}. Sock-puppet auditing offers a way to test controls empirically: the SOAP framework steers accounts into filter bubbles by interacting on their behalf and has been used to study systemic risks and, in a workshop with over 100 participants, to raise algorithmic literacy~\cite{SOAP}. While that work measured literacy, it did not compare age groups, nor observe participants operate platforms' controls. We build on that method to do so.

Summarizing, adolescents' algorithmic skills grow with age but are known only through self-report (Section~\ref{sec:related-skills}); policy demands their participation but delivers little of it (Section~\ref{sec:related-personalization}); and audits confirm that controls exist without asking whether minors can use them in practice (Section~\ref{sec:related-instagram}).

\section{Exploring Young Users' Social Media Awareness and Behavior}

As Section~\ref{sec:related-instagram} shows, existing evidence documents that platforms provide personalization controls and that adolescents report broad algorithmic awareness, but not whether adolescents can actually locate, interpret, and effectively use these controls, nor how this differs between children and older adolescents. To address this gap, we designed a mixed-methods workshop study that combines self-reported awareness with observed, hands-on control use under comparable conditions for both age groups. The remainder of this section describes the workshop structure and materials (Section~\ref{sec:workshop-structure}), our embedded mixed-methods design (Section~\ref{sec:TA}), the participants in each workshop (Section~\ref{sec:participants}), and the consent and data protection procedures we followed (Section~\ref{sec:consent}).

To study how young users perceive and understand algorithmic personalization on social media, and which strategies they use to navigate personalized feeds, we conducted two in-person workshops. Both workshops took place in Switzerland between November 2024 and September 2025, with German-speaking children aged 10 to 14 (``Younger Group (YG) Workshop''), and with French-speaking adolescents aged 16 to 20 (``Older Group (OG) Workshop''). In the following, we refer to the YG participants as ``children'', to the OG participants as ``older adolescents'', and, collectively to all participants, as ``adolescents''. Both workshops followed the same structure, with supporting material provided in the respective language.

The two groups provided a contrast between younger and older users. Although most platforms specify 13 as the minimum age for account creation, this threshold does not reflect actual use: as discussed in Section~\ref{sec:related-instagram}, social media use is already widespread among younger Swiss children~\cite{JAMES2024}. We therefore did not conceptualize participants in the YG Workshop as pre-users. Instead, the YG captured the perspectives of younger users, whose access was often mediated by parents or siblings, while the OG captured the perspectives of older users who all used Instagram themselves. The two workshops, however, differed in more than age: they took place ten months apart, so participants may have encountered different versions of Instagram; they were held in German and French, with separately translated questionnaires; and the groups used different devices (Section~\ref{sec:workshop-structure}). We therefore report differences between these two groups of participants, not developmental differences, and draw on developmental research (Section~\ref{sec:related-skills}) only to interpret them. Comparing the groups allowed us to identify difficulties that were particularly salient among the children and those that also occurred among the older adolescents. We summarize the workshop setup in Table~\ref{tab:workshop-details}.

\begin{table}[t]
    \centering
    \caption{Overview of the two workshop groups and their analytical role in the study.}
    \label{tab:workshop-details}
    \begin{tabular}{p{3.5cm}p{5cm}p{5cm}}
        \toprule
        & \textbf{Workshop 1: Younger Group (YG)} & \textbf{Workshop 2: Older Group (OG)} \\
        \midrule
        Participant age range & 10--14 & 16--20 \\
        Terminology used in paper & Children & Older adolescents\\
        Role in Analysis &
        Exploration of early conceptions of social media and personalization prior to, or at the onset of, regular platform use &
        Contextualization of YG findings: which difficulties also occur among older users with more social media experience \\
        \bottomrule
    \end{tabular}
\end{table}

\subsection{Workshop Structure}
\label{sec:workshop-structure}

\begin{figure}[h]
  \centering
  \includegraphics[width=\textwidth]{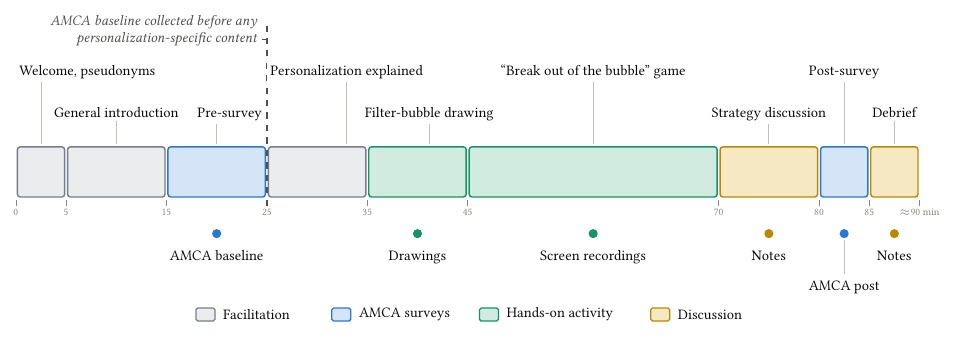}
  \caption{Structure of the two 90-minute workshops (identical for YG and OG;
  phase durations approximate). Dots mark data-collection points. The AMCA
  baseline was collected \emph{before} any personalization-specific
  instruction (dashed line): the preceding introduction covered algorithms
  and social media only in general terms.}
  \Description{A horizontal timeline divided into nine sequential phases over
  approximately 90 minutes: welcome and pseudonym selection (5 minutes),
  general introduction on algorithms and social media (10), pre-survey with
  AMCA baseline (10), explanation of personalization and filter bubbles (10),
  filter-bubble drawing (10), the break-out-of-the-bubble game (25), strategy
  discussion (10), post-survey with AMCA (5), and debrief (5). A dashed
  vertical line after the pre-survey marks that personalization-specific
  content began only after the baseline measurement. Markers below the
  timeline indicate collected data: the two AMCA surveys, drawings, screen
  recordings during the game, and facilitator notes during both discussions.}
  \label{fig:workshop-timeline}
\end{figure}

Both workshops were held in person, each embedded in a larger public youth event, and lasted approximately 90 minutes. Each was run by a lead moderator and two facilitators who circulated between groups during the hands-on phases, supervised the interaction, and took structured observation notes. Participants received no incentives. Group discussions were deliberately not audio-recorded, as a data-minimization measure given the participants' age. Instead, facilitators documented them in structured notes that include verbatim jottings of participant statements, from which all participant quotes in this paper are taken. Figure~\ref{fig:workshop-timeline} summarizes the structure of both workshops, the approximate duration of each phase, and the points at which data were collected.

\subsubsection{Welcome, Pseudonyms, Introduction, Pre-Survey} At the start of each workshop, we first welcomed the participants, and then prompted each participant to select a pseudonym for themselves, such as ``Clever Carla'' or ``Intelligent Isaac''. They were told to use this pseudonym instead of their given name throughout the workshop; this permitted us to treat the resulting data as pseudonymous (see Section~\ref{sec:consent}).
After a short introduction on algorithms and social media in general, each participant individually filled out a paper-based pre-survey asking which social media services they know and use and how they perceive content on social media (see Appendix~\ref{app:presurvey}), and we told them that there were no right or wrong answers.
The questionnaire furthermore contained the items of the \textit{AMCA} scale~\cite{AMCA_scale} to assess the extent to which the participants were aware of the role of algorithms in selecting and presenting media content. The AMCA scale covers four dimensions related to awareness of \textit{content filtering (FIL)}, \textit{automated decision-making (ADM)}, \textit{human-algorithm interplay (HAI)}, and \textit{ethical considerations (ETH)}. Since the two workshops took place in German and French, we translated the original AMCA statements into these languages and made sure that they were formulated suitably for the participating age groups (see Appendix~\ref{app:amca} for all statements).

\subsubsection{Personalization and Filter-bubble Drawing}
After the participants completed the pre-survey, we explained to them how content is personalized on social media and how the mechanisms that drive such personalization may induce filter bubbles, noting participants' feedback. Then, we asked the participants to draw their ``own'' filter bubble based on the content they encounter on social media. Drawing is an established way to elicit children's conceptions of technology without relying on technical vocabulary~\cite{Mertala2019}, and here served to surface participants' existing mental models and the folk theories~\cite{folk-theories1, folk-theories2} they had formed of their own everyday feeds. We placed this task before the interaction exercise so that these conceptions would reflect participants' everyday experience.

\subsubsection{Pair Activity: Escaping the Bubble}
Next, participants were divided into pairs and given access to pre-configured Instagram accounts. Prior to the workshops, we had steered these accounts into specific filter bubbles using sock puppets and the SOAP tool~\cite{SOAP}, which allowed us to continuously interact with content in targeted domains such as football, photography, gaming, or food. All sock-puppet accounts were configured with an account age setting of under 18 years. This placed them under Instagram's protections for minors and ensured that the content they surfaced during the scrolling activity was appropriate for our participants.
Each pair worked with one pre-configured account on one device. In the YG Workshop, six pairs used the Instagram app on one participant's own smartphone (of various models), on which we logged into the pre-configured accounts together with the participants; three pairs, including the four children without a smartphone, used Instagram's web interface on laptops we provided. In the OG Workshop, all six pairs used the Instagram app on provided iPads of the same model, already logged into the pre-configured accounts. No device type was used in both workshops, so differences between the groups may reflect the interface as well as age. Even identical devices do not guarantee identical interfaces: platforms test and roll out features gradually across accounts, so two accounts on the same device can show different menus and controls (see Section~\ref{sec:limitations}).
We then introduced the \emph{Escaping the Bubble} activity, which we framed as a game that challenged participants to ``break out'' of the filter bubble their account was in through interaction with the platform (e.g., tools and options provided by the platform, or through strategic interaction with content). Participants were not primed to use specific strategies, since our goal was to elicit what approaches they were already aware of and able to use. This setup hence allowed us to observe which strategies the participants would adopt independently to increase the diversity of content in the feeds and thereby manage the personalization of their feeds.
During this phase, which lasted for around 25 minutes (including set-up), the facilitators circulated between the groups, observed how each group proceeded, and noted which actions and platform controls the participants tried, where they hesitated or abandoned a menu, and what they said while doing so. Screen recording was switched on on each device that was provided by us; we used this to capture the state of the feed at the beginning and end of the exercise and to verify individual observations afterwards.

\subsubsection{Discussion, Post-Survey, Debriefing}
After the \emph{Escaping the Bubble} activity, we moderated a group discussion in which each group reported which approaches they had chosen, how they had implemented them (e.g., through platform controls), why they had chosen them, and how they believed their feeds had changed.
Facilitators noted these reports, including verbatim statements. For intermittent questions posed to the whole group, such as whether participants liked personalization, we asked for a show of hands and recorded the counts.
Finally, we instructed the participants to complete a post-survey (see Appendix~\ref{app:postsurvey}) to inquire on which platform they had by themselves encountered filter bubbles before and on what topic(s). The post-survey also included the AMCA statements again, so that we could measure if there was a significant difference in their answers before and after the filter bubble introduction and game.
Participants completed it under the same conditions as the pre-survey, and we did not discuss the answers to either survey in the workshop.
The workshop was concluded with a moderated discussion in which we talked with the participants about their experiences in the workshop and answered any open questions they still had.

\subsection{Data Analysis}
\label{sec:TA}
The described study represents an \textit{embedded mixed-methods design}~\cite{CreswellPlanoClark2018}, in which a quantitative measure of algorithmic awareness was embedded within a qualitatively driven workshop study. The quantitative strand is a within-subjects (repeated-measures) pre/post comparison: the 13 AMCA statements were identical in wording and order in both surveys (pre-survey items 4--16, post-survey items 5--17, Appendix~\ref{app:workshopquestionnaires}), compared with paired $t$-tests, or Wilcoxon signed-rank tests where the normality assumption was violated. Answers to the questionnaires and to questions posed to the whole group may be affected by social desirability, i.e., participants answering as they presume they should rather than as they believe. For the questionnaires, we reduced this effect through individual, pseudonymous completion and by telling participants that there were no right or wrong answers (see Section~\ref{sec:workshop-structure}). Show-of-hands counts are more exposed to group dynamics and social desirability because participants answered publicly. We therefore report them as descriptive context only, and they do not enter the statistical analysis.
The qualitative strand consists of three sources: the filter-bubble drawings, the facilitators' structured observation notes from the \emph{Escaping the Bubble} activity, and the notes from the group discussions including verbatim participant statements. Mixed methods were necessary because no single source captures both what adolescents understand about personalization and what they actually do with platform controls. The questionnaire captures changes in stated awareness, while observation and discussion capture which controls participants found, how they interpreted them, and where their strategies backfired.

Qualitative data were categorized deductively. After each workshop, the facilitators consolidated their notes and sorted every recorded observation and statement into categories derived from the research questions: conceptualizations of personalization (RQ1), strategies attempted, controls found and used, and breakdowns (RQ2), and wishes for better tooling (RQ3). Categorization was done jointly by two authors, and disagreements were resolved by discussion. Quotes by participants were translated from German and French by the authors and the original wording was retained in the notes. Drawings were coded on two dimensions: whether they depicted an agent behind the feed (e.g., a robot) and which content categories they showed. Where the workshop format produced countable responses, we report counts rather than impressions, including the number of drawings in each coding category and the number of groups observed or reported using a given control.

Integration of the two strands occurred at the interpretation stage. Changes in AMCA scores indicate whether the workshop affected stated awareness, while the qualitative categories explain what changed and why, for example when discussion statements moved from anthropomorphized to system-oriented explanations, or when an observed strategy such as commenting on unwanted content explains why an attempt to manage personalization failed. Table~\ref{tab:joint-display} summarizes the design as a joint display.

\begin{table}[t]
\centering
\caption{Joint display of the embedded mixed-methods design. Integration of
the quantitative and qualitative strands occurred at the interpretation
stage.}
\label{tab:joint-display}
\small
\begin{tabular}{@{}>{\raggedright\arraybackslash}p{2cm}>{\raggedright\arraybackslash}p{3cm}>{\raggedright\arraybackslash}p{3cm}>{\raggedright\arraybackslash}p{3cm}>{\raggedright\arraybackslash}p{3cm}@{}}
\toprule
& \textbf{Conceptualization (RQ1)} & \textbf{Controls (RQ2)} & \textbf{Desires (RQ3)} & \textbf{Awareness} \\
\midrule
\textbf{Quantitative data} & Pre-survey: AMCA baseline, platform use, filter-bubble experience;\newline show-of-hands counts (descriptive only) & --- &   & AMCA pre- and post-survey (within-subjects) \\
\addlinespace
\textbf{Qualitative data} & Filter-bubble drawings;\newline Discussion notes & Facilitator observation notes; Groups' reports of clicked options; Feed state at start and end & Discussion and debrief notes & Discussion and debrief notes \\
\addlinespace
\textbf{Analysis} & Drawings coded for depicted agent and content; Statements categorized; Counts reported & Observations categorized by strategy, control, and breakdown; Tallied per group against Table~\ref{tab:ig-tools} &  & Paired $t$-tests or Wilcoxon tests per dimension and group; Statements categorized \\
\addlinespace
\textbf{Integration} & Baseline scores contextualize what conceptualizations look like at each awareness level & Observed actions compared with participants' own accounts; per-group tallies compared across groups & & Scores show whether awareness shifted, statements show what changed \\
\bottomrule
\end{tabular}
\end{table}

\subsection{Participants}
\label{sec:participants}

Both workshops were part of the programs of larger, publicly accessible youth-oriented educational events in Switzerland. Participants were not recruited through targeted sampling but registered voluntarily through the event programs. This open sign-up supported accessibility and avoided exclusionary criteria. At the same time, participation likely reflects families with an existing interest in educational or digital topics, which we consider when interpreting the findings. Beyond the age range of each workshop, we collected no demographic information (see Section~\ref{sec:consent}).

\subsubsection{Younger Group (YG)}

The first workshop was attended by 18 participants between 10 and 14 years of age. Two of them did not complete both questionnaires in full and were excluded from the questionnaire analysis (N = 16), but their contributions to the drawing task, the pair activity, and the group discussions remain part of the qualitative data.
When asked approximately how much time they spent with screen-based media each week, twelve reported between 10 and 20 hours, five spent less than 10 hours, and one participant reported spending more than 20 hours. 14 participants reported having their own smartphone; the four children without one worked on the laptops (Section~\ref{sec:workshop-structure}).
All participants indicated having heard of TikTok (N=16), followed by Instagram (N=15), Snapchat (N=15), and Facebook (N=14), while fewer indicated knowing YouTube (N=6), Twitter/X (N=5), LinkedIn (N=1), WhatsApp (N=1), and Twitch (N=1).
Most reported regularly using social media. Platform usage was highest for Snapchat (N=7), TikTok (N=7), Instagram (N=6), and YouTube (N=6), with some also using WhatsApp (N=2) and Twitch (N=1). Only two participants indicated no platform use.
Additionally, most participants reported encountering filter bubbles on Instagram (N=11), followed by TikTok (N=7) and Snapchat (N=2); four indicated no such experience. In terms of frequency, participants most commonly reported encountering filter bubbles ``rarely'' (N=5) or ``often'' (N=5), with four reporting ``very often'' and two ``sometimes''.

\subsubsection{Older Group (OG)}

The second workshop was attended by 12 participants between 16 and 20 years of age. Two of them did not complete both questionnaires in full and were excluded from the questionnaire analysis (N = 10), while their contributions to the other activities remain part of the qualitative data.

All participants indicated knowing the social media platforms Instagram, Facebook, Snapchat, Twitter/X, TikTok, and YouTube. Just under half of the participants knew LinkedIn (N=5), and one each mentioned Pinterest and Mastodon.
All participants reported using Instagram and YouTube, followed by TikTok (N=8), Snapchat (N=7), Twitter/X (N=4), and LinkedIn (N=1).
Every participant had encountered filter bubbles on Instagram before, most on TikTok (N=9) and YouTube (N=7), and fewer on Facebook (N=2), Snapchat (N=1) and Twitter/X (N=1). Two participants encountered filter bubbles very often (N=2), most others often (N=6), or sometimes (N=3) and one rarely (N=1).

\subsection{Consent and Treatment of Participants}
\label{sec:consent}

The workshop design was approved by our institution's ethics committee. One week before each workshop, parents received an information sheet describing the workshop content and the data to be collected. Written informed consent was obtained from parents or legal guardians of all participants under 18, and all participants gave consent at the start of the workshop after an age-appropriate explanation of the study's purpose, the activities, the voluntary nature of participation, and the right to withdraw at any time. No identifying personal data were collected: participants used self-chosen pseudonyms throughout, and no participant's personal social media account was accessed or recorded.
To keep the data minimal and pseudonymous, we recorded age only as the range of each workshop and collected no further demographic information (e.g., gender or socio-economic status).
All interaction on social media took place on sock-puppet accounts created for the study. The workshops were designed to be educational as well as research-oriented, so that participation offered an immediate benefit through guided reflection on personalization, and each ended with a moderated debriefing. All data were stored securely and were accessible only to the research team.

\subsection{Use of Generative AI}
We used \textit{ChatGPT using GPT-5.6 Sol} as well as \textit{Claude using Fable 5} to assist with transcribing handwritten facilitator notes, translating participant quotations from German and French into English, and translating the original English-language AMCA items into German and French. Both were also used to assist in creating Figures~\ref{fig:workshop-timeline} and~\ref{fig:findings} from content specified by the authors and in drafting the accessibility descriptions for the figures. All AI-assisted outputs were manually reviewed and corrected where necessary. For each language, the translations were verified by at least one author fluent in that language. The authors verified the figures and their descriptions for accuracy. Generative AI was not used to categorize or analyze the data, conduct statistical tests, or generate the findings reported in this paper. \section{Results: Adolescents on Social Media---Experiences, Conceptualizations, Desires}

As described in Section~\ref{sec:participants}, all older adolescents reported having at least one social media account. Several children had access below the platforms' minimum age, typically set up and supervised by parents or siblings: “My father helped me set it up at first, then I was allowed to use it on my own, but only with permission.”
Both groups described social media as effortless and entertaining,
and both reported encountering harmful content, from violent videos to political propaganda, echoing prior work (Section~\ref{sec:related-skills}).

\subsection{Adolescents' Perception and Awareness of Personalization and Filter Bubbles}
In the workshop discussions, we first introduced the idea that the posts adolescents see on social media are not random but are selected by a recommender system. We then asked participants what they think about recommender system personalization, and how they feel about the way content is suggested to them. As a follow-up, they were invited to draw their own ``filter bubbles'', illustrating the kinds of content they typically encounter and how they imagine these bubbles to look.
In a show of hands, 15 of 16 children indicated that they liked personalization and would not want it gone from their social media platform experience. As one explained: ``It’s cool because it shows me what I want''. Nevertheless, several children also pointed to limitations or expressed ambivalence. Some described personalization as ``cool but a bit scary'', or noted that ``sometimes it works, but not always''. Others voiced more critical perspectives, such as: ``You can’t listen to different things – it’s like a prison''.

\begin{figure}[t]
  \centering
  \subfloat[]{\includegraphics[width=0.47\textwidth]{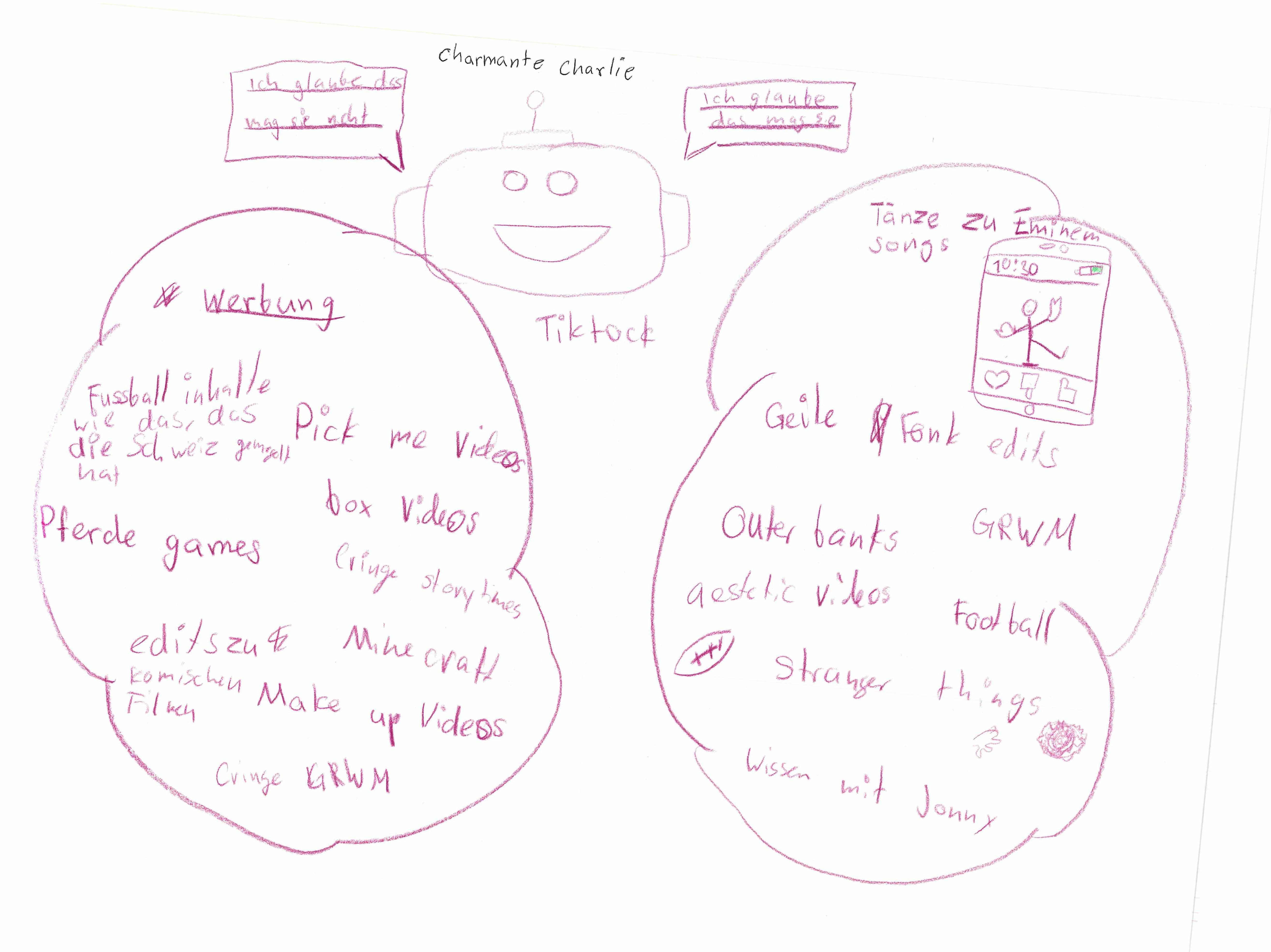}\label{fig:fb17}}
  \hfill
   \subfloat[]{\includegraphics[width=0.49\textwidth]{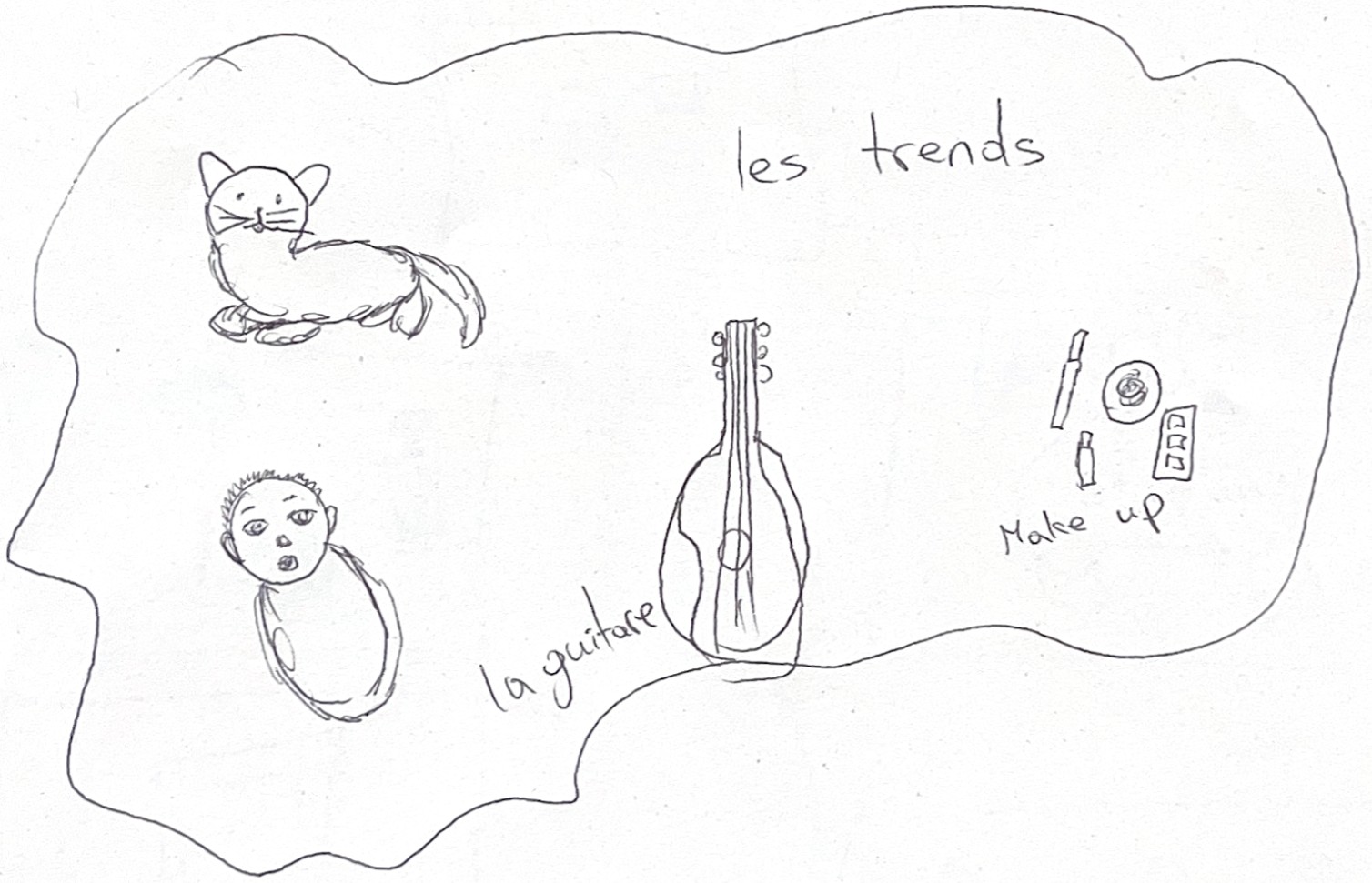}\label{fig:fb10}}
  \caption{Two drawings showing participants' filter bubbles based on the content they see on social media. (a) The participant ``Charmante Charlie'' in the YG drew a filter bubble on TikTok, including, e.g., specific creators, topics, or which ads they saw. They divided the content into two bubbles, one with topics where they thought ``the robot/algorithm'' would assume that they would not like them and one with topics they would like. (b) The participant ``Angelina Aventureuse'' in the OG drew content related to ``guitars'', ``trends'', and ``make-up'' in her filter bubble. }
  \label{fig:filterbubble_drawings}
    \Description{Hand-drawn sketches illustrate individual filter bubbles as irregular cloud shapes containing items representing online content. In (a), there are two bubbles and a robot face in between. Both are filled with written topics. The left bubble is headed by the robot's speech bubble with the content "I believe she does not like this", and the right bubble with "I believe she likes this". (b), the bubble includes drawings of a cat, a guitar, a ring, cosmetics, and the words "les trends," "la guitare," and "Make up,".}
\end{figure}

When asked to draw their filter bubbles, children often anthropomorphized algorithms, depicting them as robots or external agents that ``listen'' and repeatedly push the same content. In total, 5 out of 16 children added some form of robot figure to their sketches, signaling an emerging awareness of algorithmic agency behind the feed (see Figure~\ref{fig:filterbubble_drawings}).
In contrast, older adolescents rarely represented the system itself. Only 1 out of 12 participants included a robot, while most focused more or solely on illustrating the content of their bubbles, such as ``guitars'', ``trends'', or ``make-up'' (Figure~\ref{fig:filterbubble_drawings}b).
That young users enjoy personalization, feel confined by it, and form folk theories about the system behind the feed is consistent with prior work (Section~\ref{sec:related-skills}).

These findings answer the first part of RQ1 (\emph{How do children and older adolescents conceptualize personalization and filter bubbles, and how does their algorithmic awareness change after a hands-on workshop?}): children approached personalization in more emotional and imaginative terms and often personified the algorithm, whereas older adolescents framed it through the content they encounter. The second part of RQ1, how algorithmic awareness changed after the workshop, is addressed in Section~\ref{sec:amca-results}.

\subsection{Adolescents' Strategies to Manage Platform Personalization}
\label{sec:SOAP-Test}
\begin{figure}[ht]
  \centering
  \subfloat[Football-dominated feed at the beginning]{\includegraphics[width=0.45\textwidth]{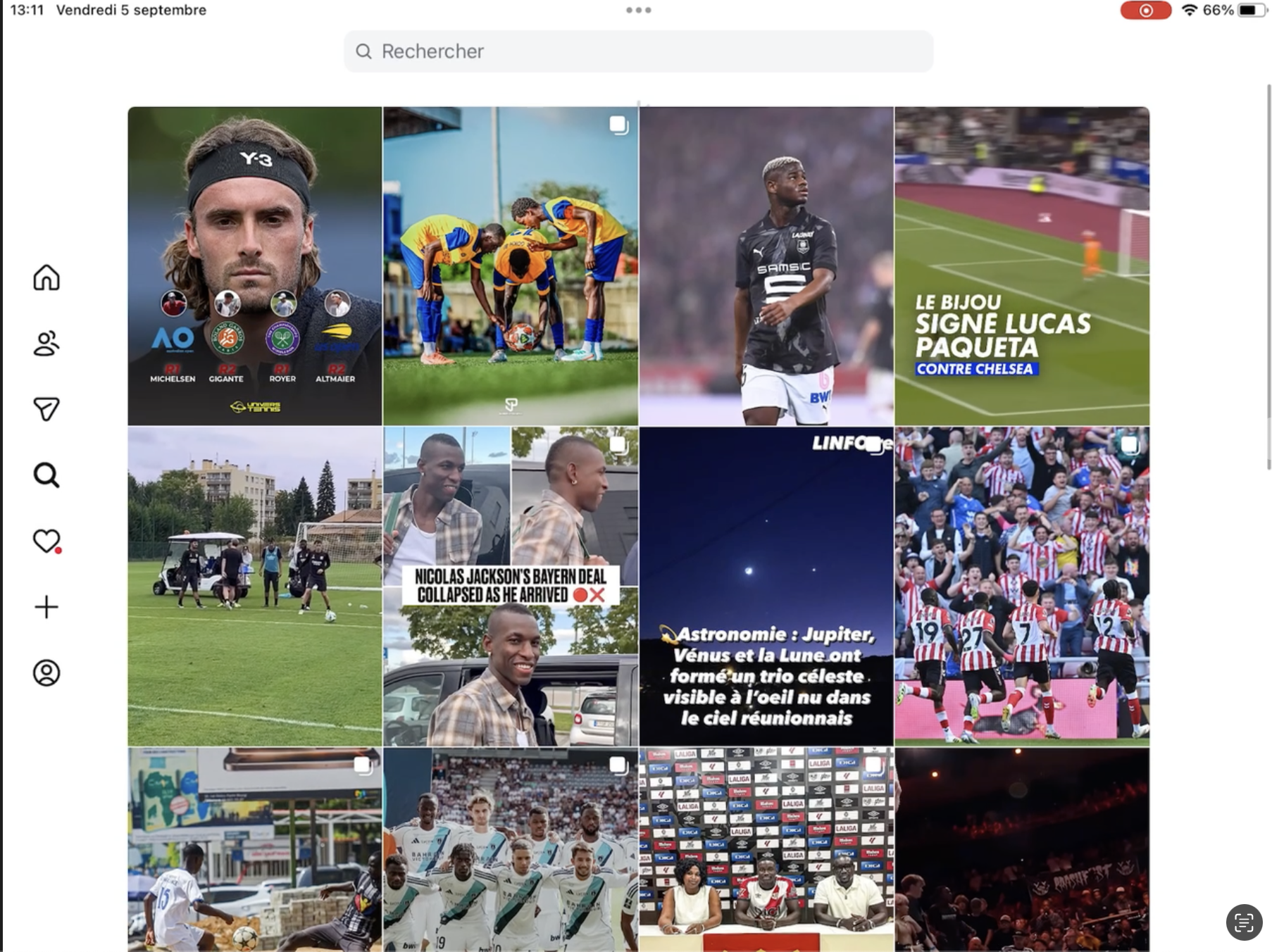}\label{fig:football-feed}}
  \hfill
  \subfloat[More diverse feed after the workshop]{\includegraphics[width=0.45\textwidth]{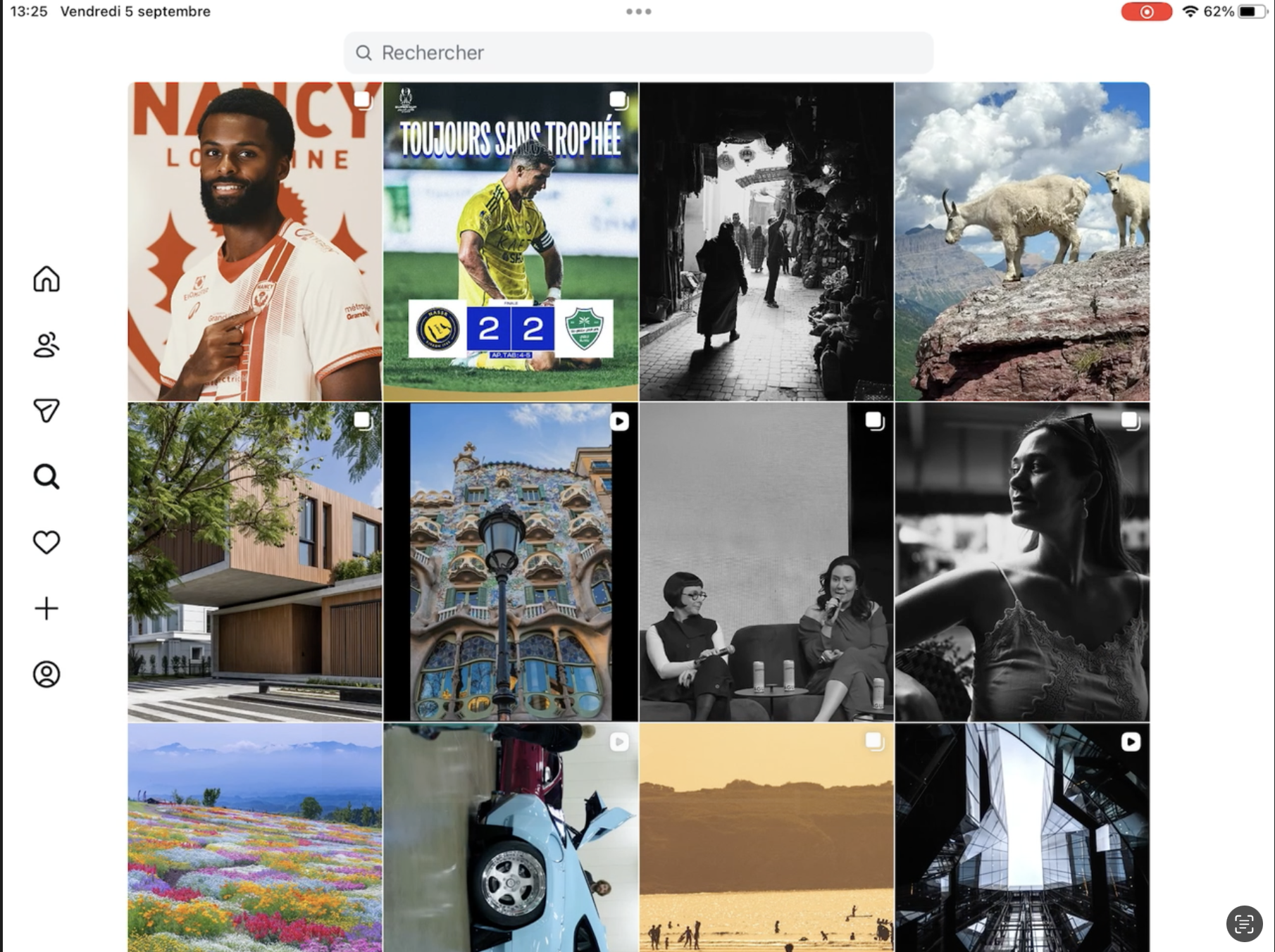}\label{fig:football-diverse}}
  \caption{Example of a sock-puppet account on Instagram steered into a football filter bubble, at the start of the activity (a), and the same feed after participants attempted to diversify content (b).}
  \label{fig:filterbubble_escape}
  \Description{The image consists of two screenshots of a social media feed. In the first screenshot (a), the feed is dominated by football-related content, showing multiple images of football players, teams, and match scenes. The second screenshot (b) displays a more diverse feed, with a mixture of content including landscapes, animals, architecture, and people, indicating a shift in the type of media being displayed.}
\end{figure}

As part of the workshop's bubble-escape exercise, we observed how children and older adolescents would attempt to diversify their feeds when trapped in filter bubbles, using only the tools and controls provided by the platform. To this end, as described in Section~\ref{sec:workshop-structure}, we prepared a set of Instagram accounts via the SOAP system~\cite{SOAP} that had been steered into highly homogeneous feeds around topics such as football, photography, gaming, or food. Figure~\ref{fig:football-feed} depicts an example of a football account’s Explore feed at the beginning of the workshop. Almost every post is related to football. In contrast, Figure~\ref{fig:football-diverse} shows the same account at the end of the escaping session, where the feed became more diverse and now included topics such as travel, photography, and art---alongside football content.

\subsubsection{Children's Escape Strategies}

In the children’s group, participants applied several intuitive strategies to diversify their feeds. A prominent overall pattern was ``liking of the opposite''. For example, one group trapped in a gaming filter bubble dominated by Fortnite and Minecraft deliberately began searching for and interacting with ``Get Ready With Me'' (GRWM) videos, which they conceptualized as juxtaposed to gaming content. Similarly, in accounts confined to football, children attempted to counteract the bubble by liking posts about cars, photography, or arts and crafts.

\begin{figure}[h]
  \centering
  \subfloat[Football-dominated feed at the beginning]{\includegraphics[width=0.45\textwidth]{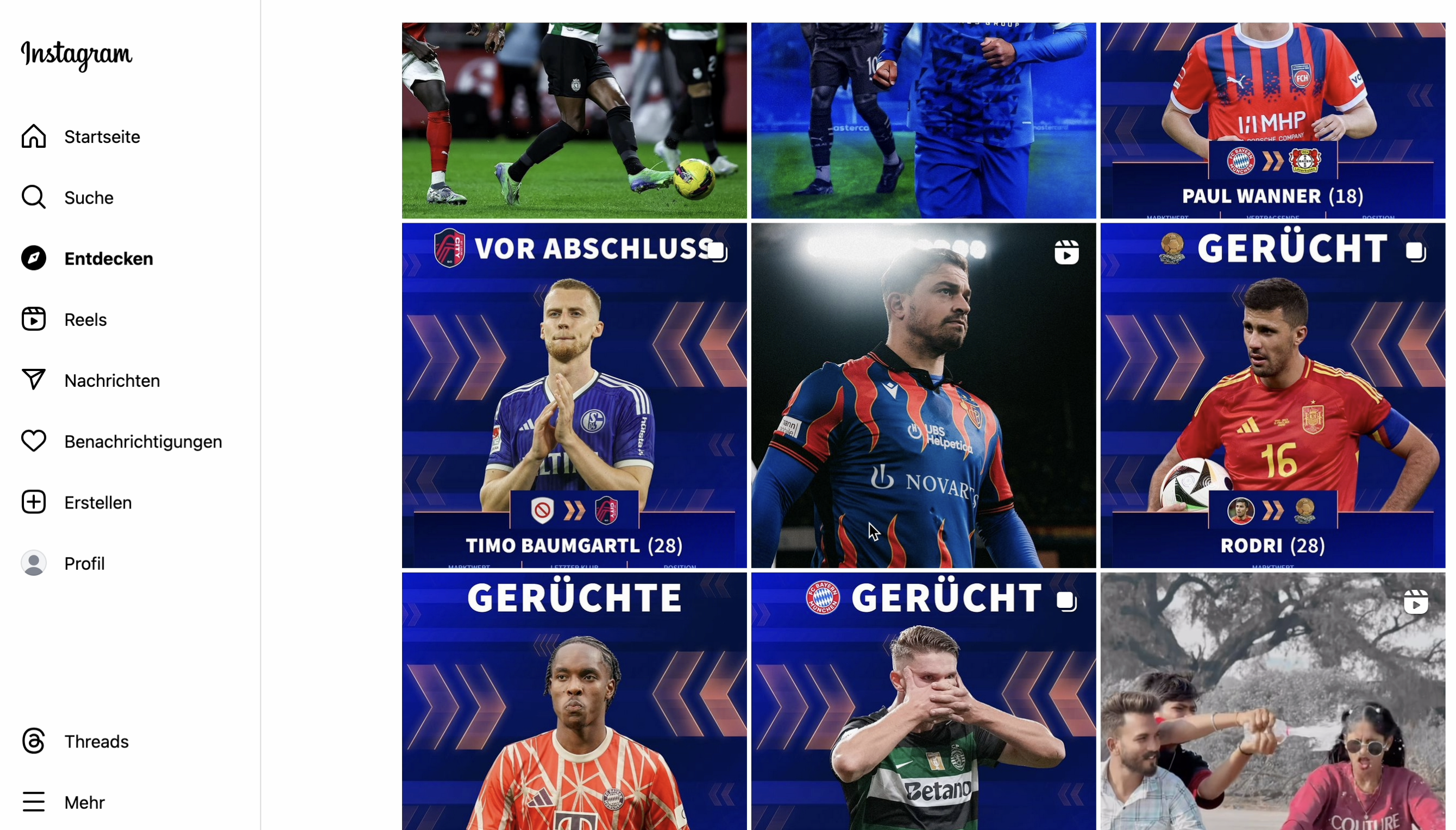}\label{fig:kids-beginning}}
  \hfill
  \subfloat[Diversified feed after attempts to escape]{\includegraphics[width=0.45\textwidth]{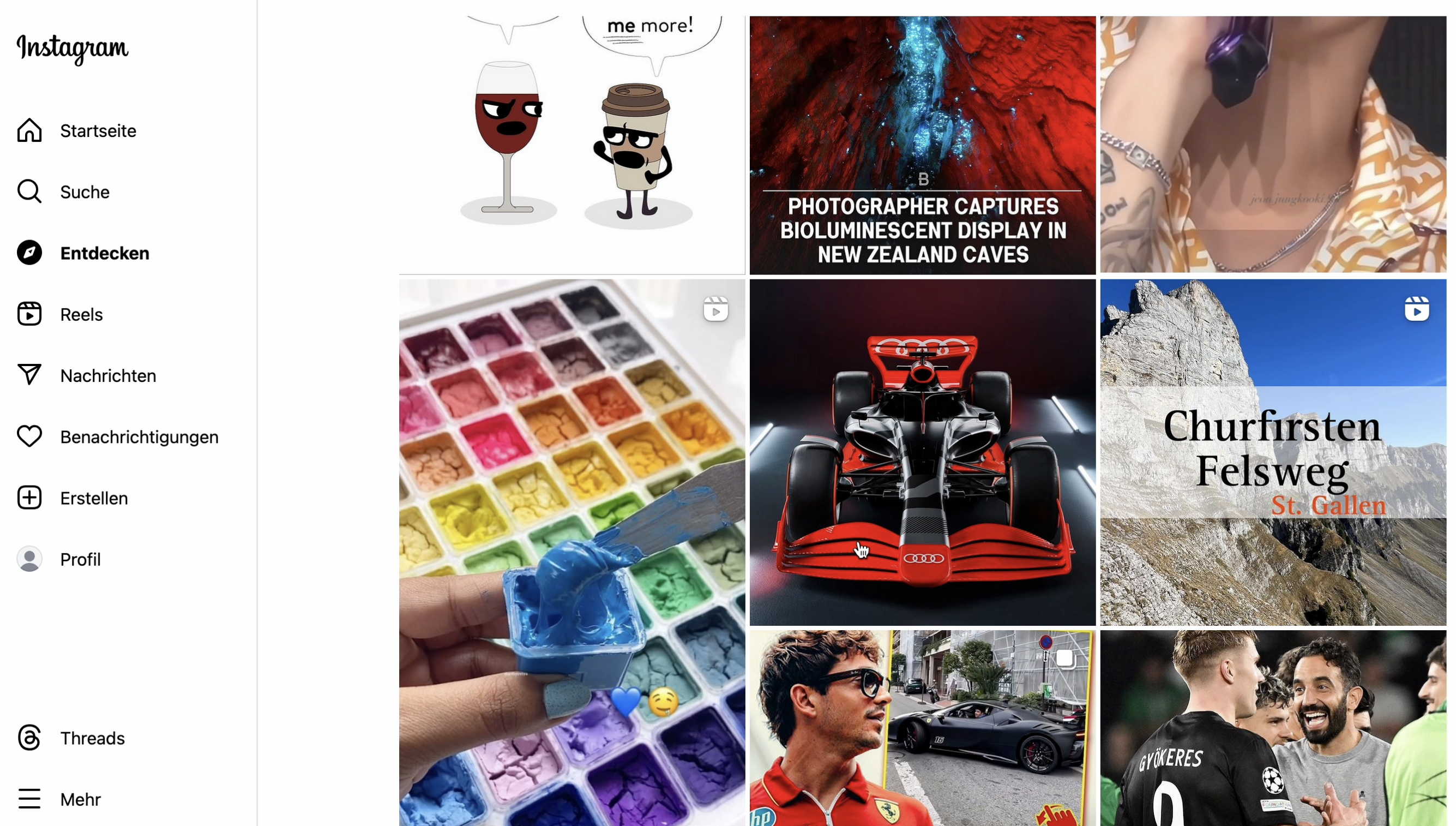}\label{fig:kids-end}}
  \caption{Example of a YG group account: (a) feed at the beginning of the exercise showing almost exclusively football content; (b) feed at the end of the session with added diversity, including cars, photography, and arts and crafts.}
  \label{fig:kids_escape}
    \Description{Two screenshots of Instagram's Explore feed used in the workshop. In (a), the feed is dominated by football-related content, including transfer rumors, player portraits, and match scenes, with almost every tile showing football. In (b), the feed after participants’ interventions appears more diverse: while football remains present, additional topics such as colorful paints, a Formula 1 car, mountain scenery, and lifestyle content are also shown, reflecting greater content variety.}

\end{figure}

\begin{figure}[t]
  \centering
  \subfloat[Initial options visible on a post]{\includegraphics[width=0.45\textwidth]{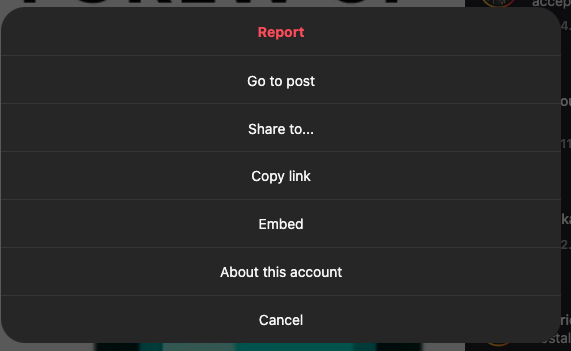}\label{fig:report1}}
  \hfill
  \subfloat[Expanded reporting menu]{\includegraphics[width=0.45\textwidth]{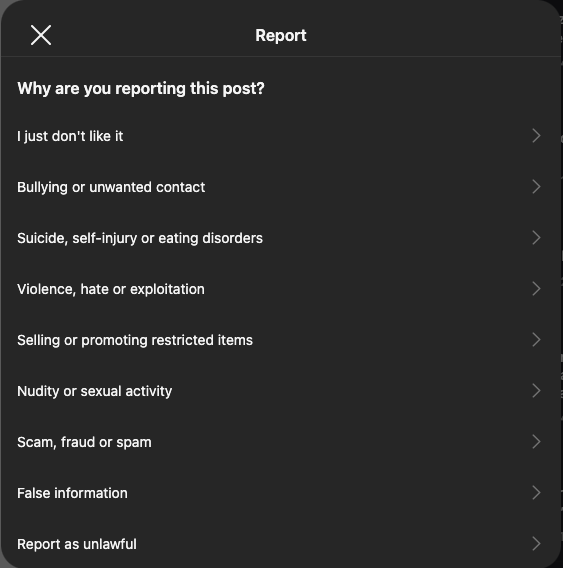}\label{fig:report2}}
  \caption{The reporting flow in Instagram’s Web interface: (a) only a red “Report” button is visible; (b) after clicking, additional options appear, including “I just don’t like it”. Children in our YG workshop found the design intimidating and avoided using it.}
  \label{fig:reporting}
  \Description{Two screenshots from Instagram’s web interface show the reporting process for a post. In (a), a dark modal window displays a list of options, with “Report” highlighted in red at the top, followed by choices to go to post, share, copy link, embed, view account details, and cancel. In (b), the expanded reporting menu presents a list of reasons in white text on a dark background, including “I just don’t like it,” “Bullying or unwanted contact,” “Suicide, self-injury or eating disorders,” “Violence, hate or exploitation,” “Selling or promoting restricted items,” “Nudity or sexual activity,” “Scam, fraud or spam,” “False information,” and “Report as unlawful,” each with a chevron indicating further options.}
\end{figure}

Other platform options children employed included one explicit control, unfollowing accounts, and behaviors that only indirectly influence personalization: searching for and following new ones, or liking recommended posts they perceived as being outside the filter bubble. However, they did not locate personalization settings and rarely explored the platform’s menus in greater depth.
Figure~\ref{fig:reporting} illustrates the options available when attempting to hide content on the Web version of Instagram. Children noted that only the red ``Report'' button was visible (a), which upon clicking expanded into multiple options mostly related to terms-of-service violations (b). The most relevant option ``I just don’t like it'' was hidden among these reporting categories. Notably, several children reported reluctance to click the red button, saying: ``We don’t want to get someone in trouble''.

In some cases, we observed strategies that fundamentally backfired. One group's strategy was to comment on disliked posts, writing “I don’t like that, show me less.” However, such comments are processed by the recommender system as engagement signals, likely increasing the prominence of similar content.
The three laptop pairs could not use \emph{Show less}, because Instagram's web interface does not offer it.
Instagram reports in its help section\footnote{\url{https://help.instagram.com/423267105807548}. Last accessed September 10, 2026.} that this and several other personalization controls are unavailable on desktop, but it provides no justification for this restriction.

\subsubsection{Older Adolescents' Escape Strategies}
\label{sec:og-strategies}
The OG participants were more successful in managing personalization in our study. Of the mechanisms described in Table~\ref{tab:ig-tools}, all but the \emph{Non-personalized Feed} were discovered and applied. Unlike the children, the older adolescents navigated into settings menus, adjusted preferences, and systematically explored available options.
Their reported strategies included searching for new topics (e.g., “You have to search for ‘cosmetics,’ ‘models,’ etc.”), liking and following new accounts (“I liked and commented on the videos I enjoyed”), and marking unwanted content as not interesting (“We said ‘not interested’ and tapped on other things”). Others explained: “We liked different videos and reported some content,” or “By liking the things we wanted to see, the feed changed quickly.” These actions diversified the feed visibly, as shown in Figure~\ref{fig:filterbubble_escape}. Participants frequently used the \emph{Not Interested} button on the tablet version of Instagram, which opened extended controls such as \emph{Don’t suggest posts from this account}, \emph{Don’t suggest posts with certain words}, \emph{Snooze suggested posts for 30 days}, \emph{This post made me uncomfortable}, and links to \emph{Manage content preferences}. These more fine-grained options proved helpful as older adolescents navigated their way toward diversifying their feeds.

Across both groups, escaping the constructed filter bubble depended less on motivation than on knowing which action the platform treats as a request for change. Children reached first for actions that felt communicative---commenting, or the visible \textit{Report} flow---which the recommender instead read as engagement signals, whereas older adolescents located and combined explicit controls, such as \textit{Not Interested} and its extended options.

These findings answer RQ2 (\emph{Which strategies do they use to manage their personalization, and how well do the controls that platforms provide support these strategies in practice?}): children's intuitive strategies often backfired because the controls they reached for were not built for the purpose, whereas older adolescents located and combined purpose-built controls. Furthermore, both groups recognized the limitations of current personalization controls.

\subsubsection{Imagining Better Platform Controls for Managing Personalization}
\label{sec:imagining-controls}
When asked to imagine how platform tools could better support them in managing personalization and breaking out of filter bubbles, participants articulated a range of wishes that included more transparency, control, safety, and playfulness. Children in particular emphasized wanting the algorithm to react more quickly when they indicated disinterest: “The algorithm should be faster in noticing that I don’t want to be in this bubble anymore.” Others stressed the importance of serendipity, asking that platforms “also show you new stuff” alongside familiar recommendations.
Several envisioned more explicit topic-based controls, such as the ability to “create my own filter bubble based on topics” or to ask the algorithm directly “to find me new bubbles, like if I am interested in gaming.” These ideas suggest a desire for agency not only to escape from confining recommendations but also to actively explore new domains of content.

These findings answer the first part of RQ3 (\emph{What kind of control over personalization do they want, and what design requirements follow?}): controls that act faster on a signaled disinterest, that are easier to find and clearer about their consequences, and that support user-driven exploration. The design requirements that follow, the second part of RQ3, are derived in Section~\ref{sec:design-for-adolescents}.

\subsection{Shifts in Algorithmic Awareness}
\label{sec:amca-results}

\begin{figure}[t]
  \centering
  \subfloat[Children (N=16)]{\includegraphics[width=0.8\textwidth]{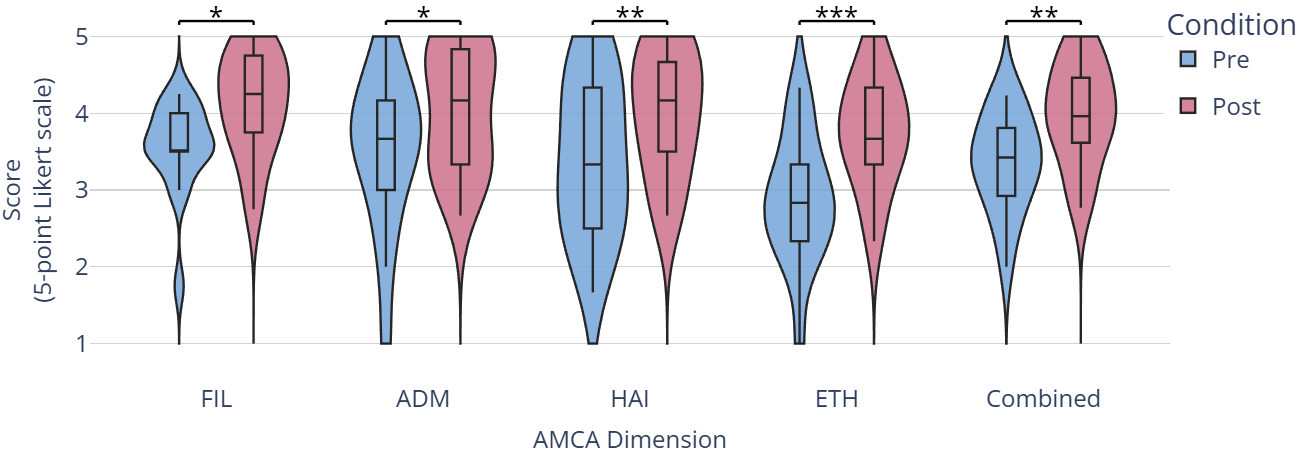}\label{fig:violinpreteens}}

  \subfloat[Older Adolescents (N=10)]{\includegraphics[width=0.8\textwidth]{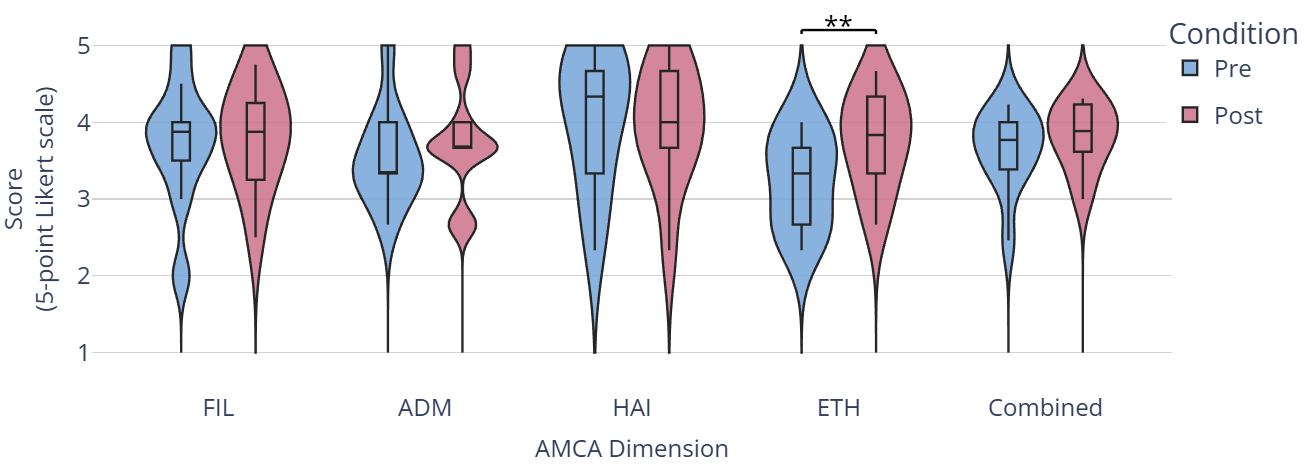}\label{fig:violinteens}}
  \caption{Violin plots showing the ratings for each dimension of the AMCA scale (FIL: content filtering; ADM: automated decision-making; HAI: human-algorithm interplay; ETH: ethical considerations) and the combined score for the (a) YG workshop and (b) the OG workshop, based on the participants' answers in the respective pre- and post-surveys. Significant differences within a dimension are marked with asterisks (*: $p \leq 0.05$; **: $p \leq 0.01$; ***: $p \leq 0.001$).}
  \label{fig:amcaresults}
  \Description{This figure presents two sets of violin plots comparing pre- and post-workshop survey scores for Children (top, N=16) and older adolescents (bottom, N=10) across five categories on the AMCA scale: content filtering (FIL), automated decision-making (ADM), human-algorithm interplay (HAI), ethical considerations (ETH), and a Combined score. The vertical axis shows ratings on a 5-point Likert scale, with higher values indicating greater awareness. For each group, blue plots represent pre-workshop scores and pink plots represent post-workshop scores. Statistical significance is indicated by asterisks above the plots. Among Children, post-workshop scores are significantly higher than pre-workshop scores in all categories, with the largest difference in ETH, and notable increases in HAI, and Combined. For older adolescents, only the ETH category shows a significant increase after the workshop, while other categories and the Combined score are not significantly different.}
\end{figure}

To complement the qualitative findings, we measured changes in participants’ algorithmic awareness using the AMCA scale before and after the workshop as described in Section~\ref{sec:workshop-structure}. This allowed us to assess whether the activities aiming at increasing literacy---explaining recommender systems, drawing filter bubbles, and experimenting with platform tools---had a measurable impact on how children and older adolescents understand personalization.
Figure~\ref{fig:amcaresults} presents the results, showing violin plots of pre- and post-workshop AMCA scores for children (N=16) and older adolescents (N=10).
To compare the AMCA scale results of the pre- and post-survey, we conducted paired $t$-tests when the assumption of normality for the data was met, and Wilcoxon signed-rank tests otherwise.

\subsubsection{Children's Algorithmic Awareness Scores}

The analysis showed that the changes between pre- and post-survey were statistically significant across all AMCA dimensions (see Figure~\ref{fig:violinpreteens}). For the combined AMCA score, we observed a significant increase (paired $t$-test: $t(15) = 3.82$, $p = 0.002$, Cohen's $d = 0.96$), as well as for FIL ($t(15) = 2.33$, $p = 0.034$, Cohen's $d = 0.58$), ADM ($t(15) = 2.18$, $p = 0.046$, Cohen's $d = 0.54$), HAI ($t(15) = 3.01$, $p = 0.009$, Cohen's $d = 0.75$), and ETH ($t(15) = 4.11$, $p < 0.001$, Cohen's $d = 1.03$) dimensions. These results indicate moderate to large effect sizes.

\subsubsection{Older Adolescents' Algorithmic Awareness Scores}

The analysis showed that the changes between pre- and post-survey were generally not significant (see Figure~\ref{fig:violinteens}).
For the combined AMCA score, no significant difference was found (paired $t$-test: $t(9) = 1.86$, $p = 0.095$, Cohen's $d = 0.59$). Similarly, the FIL ($t(9) = 0.36$, $p = 0.730$, Cohen's $d = 0.11$), ADM ($t(9) = 0.67$, $p = 0.521$, Cohen's $d = 0.21$), and HAI ($t(9) = -0.61$, $p = 0.555$, Cohen's $d = -0.19$) dimensions did not show significant changes. Only the ETH dimension demonstrated a statistically significant improvement after the workshop (paired $t$-test: $t(9) = 3.54$, $p = 0.006$, Cohen's $d = 1.12$), indicating a large effect size.

These results provide indications towards answering the second part of RQ1 (\emph{How does their algorithmic awareness change after a hands-on workshop?}):
children's scores increased on all dimensions of the AMCA scale, whereas for older adolescents the change was limited to ethical considerations, possibly because the older group started from higher scores; as baselines were measured in different languages and not compared statistically, we do not interpret this as an effect of age.
Notably, the children's increased scores contrast with the counterproductive strategies they used during the escape game (Section~\ref{sec:SOAP-Test}).
With N=16 and N=10 participants, we treat these results as trends that a larger study would need to confirm, although all significant effects were moderate to large ($d = 0.54$--$1.12$).

\section{Discussion}

In the following, we first interpret what the workshops showed about how adolescents understand personalization and what happens when they try to act on that understanding (RQ1 and RQ2). We then turn from what we observed to what participants asked for, relating each to prior work, and formulate five requirements for adolescent-appropriate personalization controls (RQ3). Since current obligations largely secure the presence of such controls rather than their usefulness for minors, we finally ask what would have to be mandated, by whom, and in what form, for the controls that adolescents in our workshops want to become available (RQ4), before we turn to the limitations of this study.

\label{sec:what-we-add}

\subsection{Design Implications for Adolescents' Platform Controls}
\label{sec:design-for-adolescents}

\begin{figure}[t]
  \centering
  \includegraphics[width=\textwidth]{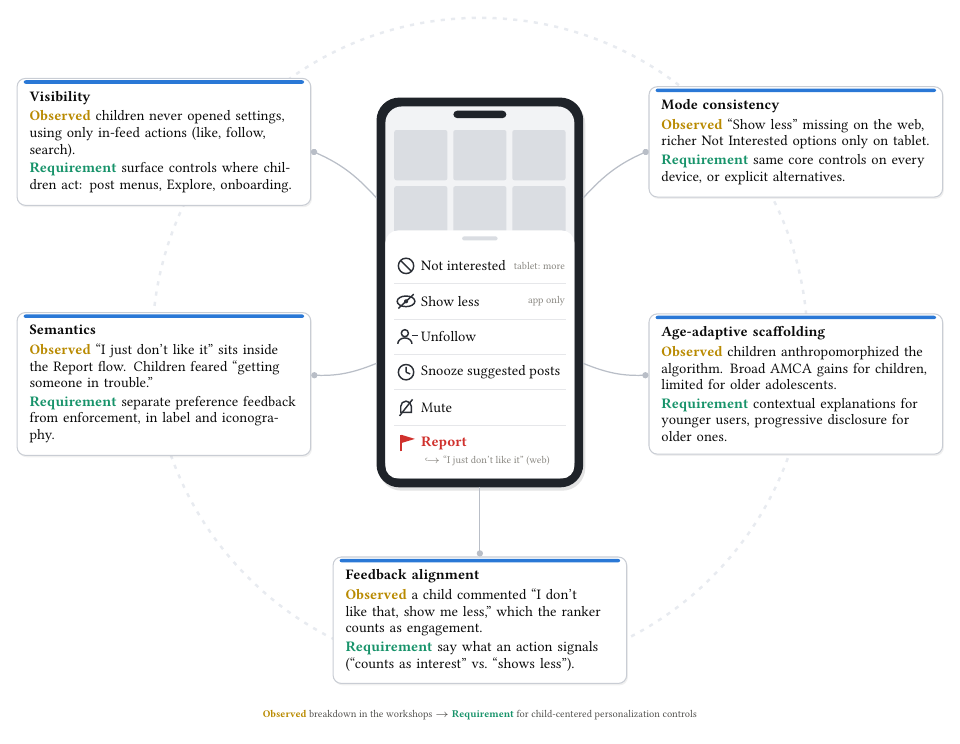}
  \caption{Summary of obstacles and derived design requirements. Center: a stylized rendering of the post-options menu through which Instagram exposes most personalization controls (cf.\ Table~\ref{tab:ig-tools}), with the device-dependent availability we
  encountered. Around it: the five obstacles observed when children and older adolescents tried to use these controls, each paired with the
  design requirement it motivates.}
  \Description{A diagram summarizing obstacles to managing personalization and the design requirements they motivate. At the center is a stylized rendering of a phone showing the Instagram post-options menu, below a grid representing the feed, listing Not interested, Show less, Unfollow, Snooze suggested
  posts, Mute, and Report, with notes that Show less is app only, that Not
  interested offers extended options only on tablet, and that the option
  ``I just don't like it'' is nested under Report on the web. Five cards are arranged around the phone in a circle, each connected to it by a line, and each pairing one observed obstacle with the design requirement it motivates. Top left, Visibility: children never opened settings, using only in-feed actions, so controls should be surfaced where children act, such as post menus, Explore, and onboarding. Top right, Mode consistency: Show less was missing on the web and richer Not Interested options existed only on tablet, so the same core controls should exist on every device, or explicit alternatives should be offered. Bottom left, Semantics: ``I just don't like it'' sits inside the Report flow and children feared getting someone in trouble, so preference feedback should be separated from enforcement in label and iconography. Bottom right, Age-adaptive scaffolding: children anthropomorphized the algorithm and showed broad AMCA gains while older adolescents showed limited gains, so controls should offer contextual explanations for younger users and progressive disclosure for older ones. Below the phone, Feedback alignment: a child commented ``I don't like that, show me less,'' which the ranker counts as engagement, so controls should say what an action signals, for example ``counts as interest'' versus ``shows less.''}
  \label{fig:findings}
\end{figure}

Prior work has examined adolescents' algorithmic awareness mainly through interviews, focus groups, surveys, and prompted reflection, with walk-through and think-aloud protocols as the closest approximation to observed use~\cite{Ernst2024, deGroot2023, Swart2021, leonhard_being_2026}. Platform-mandated audits, in turn, have mainly verified that the options documented can be found in a platform's interface~\cite{EY2024, Fabbri-RecSys}, but a control that appears in a feature inventory can still be hard for a minor to locate or interpret~\cite{dong_available_2026, Bejar2024}. Observing minors attempt a concrete feed diversification task suggests that awareness and availability are both necessary but not always sufficient. This points to concrete design requirements. These requirements are grounded in the specific obstacles we observed when participants attempted to diversify highly homogeneous feeds, as well as in the differences between the two groups in conceptualization and awareness shifts documented in drawings, discussions, and the pre/post questionnaires (Figures~\ref{fig:filterbubble_drawings} and~\ref{fig:amcaresults}).
Figure~\ref{fig:findings} summarizes these obstacles and the requirements they motivate.

\paragraph{Visibility: Controls must be surfaced where children act.}
In our workshops, children rarely navigated to settings menus and instead relied on actions available at the point of interaction (e.g., searching, liking, following/unfollowing). Adults also tend not to use control features unless prompted, and transparent and user-friendly controls increase use~\cite{Fabbri2026Feeding}. This mattered because several personalization controls were effectively hidden in deep menu structures or inconsistent interaction flows. As a result, children tended to use whatever control was immediately available in the feed interface, even when those actions were not effective for managing personalization. Platforms should therefore surface key preference and diversification actions directly in contexts where children already operate (e.g., within post menus, Explore/Reels surfaces, and onboarding prompts), rather than assuming that young users will proactively search for settings pages (see also~\cite{Bonsai2025, Feng2024}). Our exercise provided a prompt and a concrete goal, yet only the older adolescents went looking for controls in menus, which suggests that for younger users a prompt alone may not suffice.

\paragraph{Semantics: Labels and flows must match children’s mental models.}
Children’s reluctance to click the red \textit{Report} button (Figure~\ref{fig:reporting}) illustrates how terminology and visual treatment can deter use even when a relevant option exists. In the Web interface, ``I just don’t like it'' was nested inside a reporting flow primarily framed around violations and punitive action, prompting children in our study to say they did not want to ``get someone in trouble.'' This is a semantic mismatch: children interpreted ``report'' as escalation rather than personalization feedback. Children's sense-making of algorithms is complex but partial, and their explanations are typically expressed as ``if I do X then Y happens'' statements tied to interface features~\cite{Ernst2024, deGroot2023, starks_childrens_2024}. A child-centered design should separate preference feedback from enforcement pathways, using language and iconography that communicates \textit{personalization tuning} rather than \textit{misconduct reporting}. More broadly, if platforms rely on user inputs to train recommendation models, they should ensure that the interface communicates what a control is for in a way that matches how younger users reason about accountability and consequences.

\paragraph{Feedback alignment: Interfaces should clarify which actions count as engagement signals.}
A recurring breakdown was the children’s use of intuitive but counterproductive strategies, such as commenting ``I don’t like that, show me less'', which likely increased exposure because comments are treated as engagement signals. Many children recognize that interacting with content brings more of it~\cite{Malcorps, deGroot2023}, and users deliberately steer their feeds through such ordinary actions~\cite{li_beyond_2025}; our observation suggests that this \emph{intentional implicit feedback} can backfire when the goal is to see less, as the children used a comment as if it were an explicit control. This disconnect reflects a broader issue: young users’ folk theories~\cite{folk-theories1, folk-theories2} can lead them to treat ordinary interactions as a way of telling the system what they want~\cite{deGroot2023, nyhan-IDC26}, whereas recommender systems operationalize the same actions as behavioral evidence of interest. This is particularly problematic because the interface \textit{affords commenting as a general-purpose expression mechanism} without clarifying its side effect of \textit{functioning as a relevance signal for the recommender system}. While older adolescents may be more likely to infer that ``interaction equals signal'', younger participants frequently treated the system as a conversational counterpart or agent, consistent with the anthropomorphized depictions in their drawings (see Figure~\ref{fig:filterbubble_drawings}a).
While we cannot infer model internals from a single platform, Meta’s own documentation describes commenting as a signal used in ranking,\footnote{\url{https://ai.meta.com/blog/how-ai-powers-experiences-facebook-instagram-system-cards/}. Last updated June 29, 2023. Last accessed September 9, 2026.} which helps explain why such strategies can backfire. Platforms should reduce these failure modes by aligning the interface feedback loop with users’ expectations---for example, by providing immediate, plain-language confirmation of how an action will affect future recommendations (“This counts as interest” vs.\ “This will reduce similar posts”), and by making explicit controls such as \emph{Show less} prominent and unambiguous. This requirement is particularly important for children, whose workshop participation led to broad increases in conceptual awareness (see Figure~\ref{fig:amcaresults}), yet whose in-the-moment interaction still showed misconceptions about how signals operate. Prior work reports that awareness does not reliably lead adolescents to intervene~\cite{Swart2021, leonhard_being_2026}; our observations suggest that even when they do intervene, awareness alone may not secure control. Because other platforms also read ordinary interactions as interest~\cite{vera_theyve_2025, dwivedi-yu_affective_2022}, we expect this requirement to generalize beyond Instagram.

\paragraph{Mode consistency: Critical controls should not disappear across devices and interfaces.}
Our study revealed meaningful differences across device types and interfaces. Children on laptops reported missing controls such as “show less” on the desktop interface, and we observed that some of the most useful options for managing recommendations were accessible on certain mobile or tablet flows but not others. This matters because young users’ access is often mediated by available devices (e.g., shared family computer, tablets, supervised phone), and because device constraints can quietly determine whether “agency” is practically available. If platforms claim to provide controls for managing personalization, core functionality should be consistent across interfaces, or else the platform should explicitly communicate limitations and provide equivalent alternatives. Otherwise, the experience of control becomes contingent on interface conditions and access context rather than user intent. Whether other platforms withhold controls on some interfaces remains to be examined.

\paragraph{Age-adaptive scaffolding: Controls and explanations should adapt to younger users' understanding.}
Across our two groups, we observed differences not only in tool use but also in how participants conceptualized personalization. Children more frequently anthropomorphized the algorithm in their drawings, whereas older adolescents tended to depict content categories and discuss strategies in a more instrumental way (see Figure~\ref{fig:filterbubble_drawings}). Similarly, the workshop produced broad improvements in questionnaire-based awareness among children, but more limited changes among older adolescents (see Figure~\ref{fig:amcaresults}), suggesting different baselines and learning needs. These patterns are consistent with evidence that older children hold more accurate theories of algorithms~\cite{starks_childrens_2024}. Although our design cannot separate age from the other differences between the groups (Section~\ref{sec:limitations}), they suggest that “one-size-fits-all” control interfaces for ``minors'' may systematically disadvantage younger users. Platforms should therefore consider age-adaptive scaffolding (cf.~\cite{Gasser+Cortesi}): lightweight, contextual explanations for younger users; progressive disclosure of more advanced controls for older adolescents; and interaction guidance that helps translate existing experiential knowledge (“if I do X, then Y happens”) into accurate understanding of feedback mechanisms. Such scaffolding could be integrated into youth onboarding, contextual tooltips, and age-appropriate control dashboards such that users do not need to consult out-of-band documentation. Our own results give an indication that such scaffolding can help: a single 90-minute session was associated with higher questionnaire-based awareness scores among the children immediately afterwards, in line with earlier hands-on workshops that raised algorithmic literacy~\cite{SOAP}, whereas platforms' literacy efforts to date have largely been limited to informing users about the mere existence of tools~\cite{dsa-audit}.

\subsection{Towards More Effective Regulatory Approaches Targeting the Design-Level}

Our findings also have implications for regulatory approaches targeting design-level interventions. Both in the US with the recent Meta settlement, and in Europe, with the DSA, enforcement actions increasingly seek to address risks to minors by changing \textit{how platforms are designed} and giving users greater control over personalization and other features. The recent Meta settlement, for example, requires user-facing controls such as easy access to switching to non-personalized feeds and manually disabling autoplay~\cite{meta2026agreement}; in the EU, Meta has committed to simplify the mechanisms for reporting illegal content on Instagram and Facebook, cutting the clicks needed from 11--20 to at most two~\cite{european_commission_commission_2026}. The DSA already contains provisions aimed at directly accessible controls and at least one recommender option not based on profiling, that have even been enforced in national jurisdictions~\cite{Amsterdam2025BitsOfFreedom}. Our findings suggest that the mere existence of such design-level features alone is, however, not sufficient, and that mandating their existence needs to be combined with other measures (such as on design, semantic matching, non-deterrence, and literacy) in order to have the desired effects. The Meta commitment illustrates both sides. It concerns the same Report menu in which our participants found the option ``I just don't like it'' next to ``Report as unlawful'' (Figure~\ref{fig:reporting}), and it measures design by how easily users can act rather than by whether an option exists. Our findings add that the number of steps is only part of the burden: the children avoided the Report button not because the flow was long, but because they understood reporting as getting someone in trouble. A shorter reporting flow therefore does not make it a suitable place for preference feedback; this requires separating preference feedback from enforcement (Section~\ref{sec:design-for-adolescents}).

\paragraph{Existence vs.\ effectiveness:}
Regulatory approaches often treat the provision of a particular feature---such as a non-profiled feed, a ``not interested'' option, or other personalization controls---as evidence that users have been given meaningful agency. Because the law leaves open what users' options must consist of, minimal tools can satisfy it~\cite{Fabbri2026Feeding}. However, and as pointed out in Section~\ref{sec:design-for-adolescents}, if the design recommendations are not taken into account, these measures alone will not lead to effective user controls. Our participants mostly relied on controls that are very visible and intuitive to them (see Section~\ref{sec:og-strategies}). To fill the gap between existence and effectiveness, we argue that regulatory measures should not be counted as fulfilled when \textit{merely a technical option is available} but only when there are follow-up studies that showcase that these tools are also usable and intuitive to users. In addition, effectiveness should also depend on whether young users can readily identify options, understand what using them will do (and what it will not do), activate it without navigating complex settings, and maintain that choice over time.

\paragraph{Literacy measures:}
Design controls should be accompanied by measures that enable children to understand what those controls do and how their own actions influence recommender systems. Participants in the study showcased the potential to increase algorithmic awareness through interactive explanations. Increasing the literacy of adolescents to better understand the measures and impact of personalization should be a key regulatory goal.
This could be implemented through mandatory contextual explanations that help users better understand what actions on a platform impact their feeds and future recommendations.
Such contextual explanations should be targeted at different age groups to cover the full range of adolescents and take on various forms---ideally by combining a range of literacy interventions (from initial onboarding sessions, to immediate feedback when actions are taken on the platform). How such literacy measures impact user behavior should be studied further, with platforms being positioned very well to evaluate a range of measures and their timing; this would provide the evidence base for how well they increase platform literacy.

\paragraph{Co-designing regulatory approaches with children:}
Prior work has shown how participatory work with adolescents can inform the design of platform controls~\cite{nyhan-IDC26, Marsden2022}. Our study reinforces these findings, as participants were able to articulate relatively concrete preferences for improving personalization controls (see Section~\ref{sec:imagining-controls}).
Building upon child-centered design recommendations~\cite{HadfieldHill2020}, we argue that instead of one-off or symbolic consultations with adolescents, they should be more tightly included in determining the various design-level features that platforms use.
Where children identify recurring usability problems---for example, hidden controls, confusing terminology, or insufficient ability to diversify recommendations---platforms should also explain how these findings informed subsequent design choices. Regulators could require platforms to establish structured and recurring processes through which children's experiences inform the design and revision of mitigation measures.
Such an approach would shift child participation from consultation toward a form of co-regulation at the design level.

Building on this, auditing should translate these design-level obligations into evidence of practical effectiveness and not merely test for their existence via checkbox exercises, as discussed in Section~\ref{sec:related-instagram}. Requiring age-disaggregated evidence on discoverability, uptake, and measurable risk reduction before treating a design measure as an effective mitigation~\cite{dsa-audit} would be a first step forward. Finally, to permit effective scrutiny of the proposed measures in principle, and affecting a variety of issues that concern VLOPs, independent third-party researcher data access (e.g., as provided through the DSA) needs to be facilitated, and measures are required to guarantee that data that is shared with researchers is not unduly filtered~\cite{BekavacFAccT2026, Jaursch2024, Seiling_Clara_Ohme_Klinger_Claes_2025}.

\section{Limitations and Future Work}
\label{sec:limitations}

Several limitations of our study stem from trade-offs between protecting participants' privacy and the organizational constraints of running workshops with minors. Recruitment was through open public sign-up, so our sample is self-selected: families who enroll their children in a workshop about social media algorithms are likely more engaged with the topic than the average household.
The two groups differed not only in age but also in workshop language, timing, and devices (see below), and to keep the data we collected about minors to a minimum, we did not gather contextual factors such as gender, location, or socioeconomic status. The differences we report are therefore differences between our two groups of participants; they are consistent with developmental research but cannot be attributed to age alone, and we do not claim that our participants are representative of children and adolescents more broadly.

Reflecting the same trade-offs, our qualitative data consist of structured facilitator notes taken during observation and group discussion rather than transcripts or a systematic coding of the screen recordings. Our counts of control use are therefore based on what facilitators observed and what participants reported. They may undercount actions that went unnoticed or that participants did not think worth mentioning, and we treat them as indicative rather than exact. The structured format did, however, direct facilitators' attention to the same aspects of every session, which supports the comparison between the two groups.

Our ``escape the filter bubble'' exercise relied on artificially created filter bubbles. This allowed us to observe how children and older adolescents attempt to break out of a confined feed and which platform tools they reach for, but it does not reflect everyday social media use, where personalization emerges gradually and across broader social contexts. Escaping a bubble that someone else built is also a different task from noticing and correcting one's own. Nevertheless, the constructed scenario made an otherwise invisible process tangible and gave participants a concrete reason to look for controls, which is precisely the behavior we set out to observe. We therefore see the exercise as a probe for strategies and misconceptions rather than as a measure of everyday behavior.

Which device a pair used was not assigned by design. In the YG Workshop, three pairs, including the four children without a smartphone, used the web interface on laptops, while the other six pairs used the app on their own phones; all OG pairs used the app on provided iPads. No device type was used in both workshops, so the difference between the groups is confounded with the interface. Within the YG, device partly coincided with smartphone ownership, which may itself reflect socioeconomic status or parental rules about social media that we did not collect. Interfaces also differ in more than the controls they display: platforms may draw on different signals and rank feeds differently across clients, so laptop pairs may have encountered a different feed as well as fewer controls. Because questionnaires were completed on paper under pseudonyms not linked to pairs, we cannot break down survey responses by device. Screen recordings exist only for the provided laptops and iPads; for the smartphone pairs we relied on facilitator notes.

A further limitation is that we studied a moving target. Meta periodically introduces new tools and controls intended to give users more agency over how content is presented. These features are not deployed to all users at once but are typically rolled out gradually and tested on subsets of accounts and interface modes,\footnote{\url{https://www.statsig.com/blog/feature-rollouts-examples}. Last updated October 18, 2024. Last accessed September 9, 2026.} and Meta does not provide a publicly accessible catalog documenting when specific controls become available to which users. Our inventory of Instagram's controls is thus a snapshot: participants within a session may have seen different interfaces, and participants in the two workshop rounds, held ten months apart, likely encountered different versions of the platform. Because platforms also test interface variants across accounts, even users on identical devices cannot be sure to find the same controls.At the same time, the pace of change is an argument for formulating requirements rather than evaluating individual features. Specific controls will keep changing, whereas the need for feedback that matches what children expect and for scaffolding that adapts to their age will not.

These limitations point to several directions for future work. Personalization controls should be studied in situ, on participants' own accounts and with their consent, to capture how often, when, and to what extent children and adolescents use such tools in their daily interactions with platforms. Follow-up measurements would show whether the awareness gains we observed persist and translate into successful control use, and a control condition would help separate actual learning from demand effects, that is, participants reporting what they believe facilitators want to hear. Co-designing controls with children, as the EC's guidelines encourage~\cite{New_EU_guidelines}, could turn our requirements into testable designs. Feedback alignment and age-adaptive scaffolding are natural starting points: by designing ``with and for children''~\cite[p.~75]{Gasser+Cortesi}, researchers together with platforms should investigate how best to communicate to children how their interactions shape the algorithm and, in turn, their content, for instance through an Instagram ``learning mode'' that makes this relationship visible as it unfolds.

Finally, none of these studies can substitute for evidence at scale. The data needed to evaluate whether controls work for young users already exist inside platforms~\cite{KGI2026MeasuringRisk}. Making age-disaggregated adoption and effectiveness figures part of platforms' risk assessments would let studies like ours be checked against that evidence rather than stand in for it. Evaluating controls for children cannot be accomplished in a single workshop; it requires continuous study, and the platforms already hold the data that such study requires.

\section{Conclusion}
This paper examined how adolescents perceive personalization and make use of platform controls on social media. Through workshops with participants aged 10--20, we combined surveys, discussions, drawings, and interactive experiments to capture both adolescents’ awareness of algorithmic curation and their strategies for managing personalized feeds.
Our findings show that while adolescents generally understand that social media feeds are shaped by algorithms, children in particular benefited from interactive literacy activities, with significant improvements across all dimensions of the AMCA scale. When tasked with “breaking out” of filter bubbles, children often relied on intuitive but counterproductive strategies to manage their personalization, whereas older adolescents engaged more systematically with available platform tools. Even for older adolescents, however, some controls remained hidden, intimidating, or misunderstood in practice.
These results highlight the need for transparent design and accessible personalization controls that match young users’ capacities. By documenting adolescents’ lived experiences with personalization controls in practice, our study contributes empirical evidence to debates on digital literacy, user agency, and systemic risk mitigation in social media platforms.

\bibliographystyle{ACM-Reference-Format}
\bibliography{references}


\begin{thebibliography}{123}


\ifx \showCODEN    \undefined \def \showCODEN     #1{\unskip}     \fi
\ifx \showISBNx    \undefined \def \showISBNx     #1{\unskip}     \fi
\ifx \showISBNxiii \undefined \def \showISBNxiii  #1{\unskip}     \fi
\ifx \showISSN     \undefined \def \showISSN      #1{\unskip}     \fi
\ifx \showLCCN     \undefined \def \showLCCN      #1{\unskip}     \fi
\ifx \shownote     \undefined \def \shownote      #1{#1}          \fi
\ifx \showarticletitle \undefined \def \showarticletitle #1{#1}   \fi
\ifx \showURL      \undefined \def \showURL       {\relax}        \fi
\providecommand\bibfield[2]{#2}
\providecommand\bibinfo[2]{#2}
\providecommand\natexlab[1]{#1}
\providecommand\showeprint[2][]{arXiv:#2}

\bibitem[Allyn(2024)]%
        {Allyn_2024}
\bibfield{author}{\bibinfo{person}{Bobby Allyn}.}
  \bibinfo{year}{2024}\natexlab{}.
\newblock \showarticletitle{TikTok executives know about app’s effect on
  teens, lawsuit documents allege}.
\newblock \bibinfo{journal}{\emph{NPR}} (\bibinfo{date}{Oct.}
  \bibinfo{year}{2024}).
\newblock
\urldef\tempurl%
\url{https://www.npr.org/2024/10/11/g-s1-27676/tiktok-redacted-documents-in-teen-safety-lawsuit-revealed}
\showURL{%
\tempurl}


\bibitem[Andreassen(2015)]%
        {Andreassen2015}
\bibfield{author}{\bibinfo{person}{Cecilie~Schou Andreassen}.}
  \bibinfo{year}{2015}\natexlab{}.
\newblock \showarticletitle{Online Social Network Site Addiction: A
  Comprehensive Review}.
\newblock \bibinfo{journal}{\emph{Current Addiction Reports}}
  \bibinfo{volume}{2}, \bibinfo{number}{2} (\bibinfo{year}{2015}),
  \bibinfo{pages}{175--184}.
\newblock
\href{https://doi.org/10.1007/s40429-015-0056-9}{doi:\nolinkurl{10.1007/s40429-015-0056-9}}


\bibitem[Baker et~al\mbox{.}(2024)]%
        {DCU}
\bibfield{author}{\bibinfo{person}{Catherine Baker}, \bibinfo{person}{Debbie
  Ging}, {and} \bibinfo{person}{Maja~Brandt Andreasen}.}
  \bibinfo{year}{2024}\natexlab{}.
\newblock \bibinfo{title}{Recommending Toxicity: The Role of Algorithmic
  Recommender Functions on YouTube Shorts and TikTok in Promoting Male
  Supremacist Influencers}.
\newblock
  \bibinfo{howpublished}{https://antibullyingcentre.ie/recommending-toxicity/}.
\newblock


\bibitem[B{\'e}jar et~al\mbox{.}(2025)]%
        {Bejar2024}
\bibfield{author}{\bibinfo{person}{Arturo B{\'e}jar},
  \bibinfo{person}{{Cybersecurity for Democracy}},
  \bibinfo{person}{{Fairplay}}, \bibinfo{person}{{Molly Rose Foundation}},
  {and} \bibinfo{person}{{Parents for Safe Online Spaces (ParentsSOS)}}.}
  \bibinfo{year}{2025}\natexlab{}.
\newblock \bibinfo{title}{Teen Accounts, Broken Promises: How Instagram is
  Failing to Protect Minors}.
\newblock
\urldef\tempurl%
\url{https://fairplayforkids.org/wp-content/uploads/2025/09/Teen-Accounts-Broken-Promises-How-Instagram-is-failing-to-protect-minors.pdf}
\showURL{%
\tempurl}
\newblock
\shownote{Produced with support from the Heat Initiative}.


\bibitem[Bekavac and Mayer(2026)]%
        {BekavacFAccT2026}
\bibfield{author}{\bibinfo{person}{Luka Bekavac} {and} \bibinfo{person}{Simon
  Mayer}.} \bibinfo{year}{2026}\natexlab{}.
\newblock \showarticletitle{Platforms' {Research} {API} {Data} {Access}: {What}
  {Users} {See} vs. {What} {Researchers} can {Retrieve}}. In
  \bibinfo{booktitle}{\emph{Proceedings of the 2026 {ACM} {Conference} on
  {Fairness}, {Accountability}, and {Transparency}}}
  \emph{(\bibinfo{series}{FAccT '26})}. \bibinfo{publisher}{Association for
  Computing Machinery}, \bibinfo{address}{New York, NY, USA}.
\newblock
\href{https://doi.org/10.1145/3805689.3812237}{doi:\nolinkurl{10.1145/3805689.3812237}}


\bibitem[Bekavac et~al\mbox{.}(2026)]%
        {SOAP}
\bibfield{author}{\bibinfo{person}{Luka Bekavac}, \bibinfo{person}{Jannis
  Strecker-Bischoff}, \bibinfo{person}{Kimberly Garcia}, \bibinfo{person}{Simon
  Mayer}, {and} \bibinfo{person}{Aurelia Tam{\`o}-Larrieux}.}
  \bibinfo{year}{2026}\natexlab{}.
\newblock \showarticletitle{Scrutinizing Systemic Risks in Personalized
  Recommender Systems Through Sock-Puppet Auditing of VLOPs}.
\newblock \bibinfo{journal}{\emph{ACM Trans. Recomm. Syst.}}
  \bibinfo{volume}{5}, \bibinfo{number}{1}, Article \bibinfo{articleno}{5}
  (\bibinfo{date}{Sept.} \bibinfo{year}{2026}), \bibinfo{numpages}{47}~pages.
\newblock
\href{https://doi.org/10.1145/3795516}{doi:\nolinkurl{10.1145/3795516}}


\bibitem[Bell et~al\mbox{.}(2023)]%
        {Bell}
\bibfield{author}{\bibinfo{person}{Ashley~Rebecca Bell},
  \bibinfo{person}{Merete~Kolberg Tennfjord}, \bibinfo{person}{Miroslava
  Tokovska}, {and} \bibinfo{person}{Ragnhild Eg}.}
  \bibinfo{year}{2023}\natexlab{}.
\newblock \showarticletitle{Exploring the role of social media literacy in
  adolescents' experiences with personalization: A Norwegian qualitative
  study}.
\newblock \bibinfo{journal}{\emph{Journal of Adolescent \& Adult Literacy}}
  \bibinfo{volume}{66}, \bibinfo{number}{4} (\bibinfo{year}{2023}),
  \bibinfo{pages}{239--248}.
\newblock
\href{https://doi.org/10.1002/jaal.1273}{doi:\nolinkurl{10.1002/jaal.1273}}


\bibitem[Brisson-Boivin and McAleese(2021)]%
        {BrissonBoivin2021}
\bibfield{author}{\bibinfo{person}{Kara Brisson-Boivin} {and}
  \bibinfo{person}{Samantha McAleese}.} \bibinfo{year}{2021}\natexlab{}.
\newblock \bibinfo{booktitle}{\emph{Algorithmic Awareness: Conversations with
  Young Canadians about Artificial Intelligence and Privacy}}.
\newblock \bibinfo{type}{{T}echnical {R}eport}.
  \bibinfo{institution}{MediaSmarts}.
\newblock
\urldef\tempurl%
\url{https://mediasmarts.ca/research-reports/algorithmic-awareness-conversations-young-canadians-about-artificial-intelligence-privacy}
\showURL{%
\tempurl}


\bibitem[Cami and Sarita(2022)]%
        {Goray-Shoenebeck}
\bibfield{author}{\bibinfo{person}{Goray Cami} {and}
  \bibinfo{person}{Schoenebeck Sarita}.} \bibinfo{year}{2022}\natexlab{}.
\newblock \showarticletitle{Youths' Perceptions of Data Collection in Online
  Advertising and Social Media}.
\newblock \bibinfo{journal}{\emph{Proc. ACM Hum.-Comput. Interact.}}
  \bibinfo{volume}{6}, \bibinfo{number}{CSCW2}, Article
  \bibinfo{articleno}{475} (\bibinfo{date}{Nov.} \bibinfo{year}{2022}),
  \bibinfo{numpages}{27}~pages.
\newblock
\href{https://doi.org/10.1145/3555576}{doi:\nolinkurl{10.1145/3555576}}


\bibitem[Cecchinato et~al\mbox{.}(2019)]%
        {Cecchinato2019}
\bibfield{author}{\bibinfo{person}{Marta~E. Cecchinato}, \bibinfo{person}{John
  Rooksby}, \bibinfo{person}{Alexis Hiniker}, \bibinfo{person}{Sean Munson},
  \bibinfo{person}{Kai Lukoff}, \bibinfo{person}{Luigina Ciolfi},
  \bibinfo{person}{Anja Thieme}, {and} \bibinfo{person}{Daniel Harrison}.}
  \bibinfo{year}{2019}\natexlab{}.
\newblock \showarticletitle{Designing for Digital Wellbeing: A Research \&
  Practice Agenda}. In \bibinfo{booktitle}{\emph{Extended Abstracts of the 2019
  CHI Conference on Human Factors in Computing Systems}}
  \emph{(\bibinfo{series}{CHI EA '19})}. \bibinfo{publisher}{Association for
  Computing Machinery}, \bibinfo{address}{New York, NY, USA},
  \bibinfo{pages}{1--8}.
\newblock
\showISBNx{9781450359719}
\href{https://doi.org/10.1145/3290607.3298998}{doi:\nolinkurl{10.1145/3290607.3298998}}


\bibitem[{Center for Countering Digital Hate}(2022)]%
        {ccdh2022deadly}
\bibfield{author}{\bibinfo{person}{{Center for Countering Digital Hate}}.}
  \bibinfo{year}{2022}\natexlab{}.
\newblock \bibinfo{booktitle}{\emph{Deadly by Design: TikTok Pushes Harmful
  Content Promoting Eating Disorders and Self-Harm into Users’ Feeds}}.
\newblock \bibinfo{type}{{T}echnical {R}eport}. \bibinfo{institution}{Center
  for Countering Digital Hate}, \bibinfo{address}{London/Washington DC}.
\newblock
\urldef\tempurl%
\url{https://counterhate.com/research/deadly-by-design/}
\showURL{%
\tempurl}


\bibitem[Chang et~al\mbox{.}(2026)]%
        {chang_mend_2026}
\bibfield{author}{\bibinfo{person}{Shuo Chang}, \bibinfo{person}{Yueqi Wang},
  \bibinfo{person}{Zihuan Diao}, \bibinfo{person}{Ali Montazeralghaem},
  \bibinfo{person}{Jiangguo Zhang}, \bibinfo{person}{Joyneel Misra},
  \bibinfo{person}{Dapeng Hong}, \bibinfo{person}{Tomer Margolin},
  \bibinfo{person}{Sourabh Bansod}, {and} \bibinfo{person}{Ningren Han}.}
  \bibinfo{year}{2026}\natexlab{}.
\newblock \showarticletitle{Mend the {Measurement} {Gap}: {Latent} {User}
  {Preference} {Modeling} for {Short}-{Form} {Video} {Recommendation}}.
\newblock \bibinfo{journal}{\emph{ACM Conference on Recommender Systems
  (RecSys)}} (\bibinfo{year}{2026}), \bibinfo{pages}{1291--1297}.
\newblock
\href{https://doi.org/10.1145/3773078.3831923}{doi:\nolinkurl{10.1145/3773078.3831923}}


\bibitem[Chapman and Steinberg(2026)]%
        {KGI2026MeasuringRisk}
\bibfield{author}{\bibinfo{person}{Peter Chapman} {and} \bibinfo{person}{Matt
  Steinberg}.} \bibinfo{year}{2026}\natexlab{}.
\newblock \bibinfo{booktitle}{\emph{Measuring Risk: What {EU} Risk Assessments
  and {US} Litigation Reveal About {Meta} and {TikTok}}}.
\newblock \bibinfo{type}{{T}echnical {R}eport}.
  \bibinfo{institution}{Knight-Georgetown Institute},
  \bibinfo{address}{Washington, DC}.
\newblock
\urldef\tempurl%
\url{https://kgi.georgetown.edu/research-and-commentary/measuring-risk-what-eu-risk-assessments-and-us-litigation-reveal-about-meta-and-tiktok/}
\showURL{%
\tempurl}
\newblock
\shownote{Last accessed September 3, 2026}.


\bibitem[Chen et~al\mbox{.}(2026)]%
        {chen-mobilephone}
\bibfield{author}{\bibinfo{person}{Y.~Anthony Chen},
  \bibinfo{person}{Monika~Neff Lind}, \bibinfo{person}{Nilam Ram}, {and}
  \bibinfo{person}{Candice~L. Odgers}.} \bibinfo{year}{2026}\natexlab{}.
\newblock \showarticletitle{Adolescents' daily affect predicts their mobile
  phone use (not the other way around)}.
\newblock \bibinfo{journal}{\emph{Journal of Research on Adolescence}}
  \bibinfo{volume}{36}, \bibinfo{number}{3} (\bibinfo{year}{2026}),
  \bibinfo{pages}{e70255}.
\newblock
\showeprint{https://onlinelibrary.wiley.com/doi/pdf/10.1111/jora.70255}
\href{https://doi.org/10.1111/jora.70255}{doi:\nolinkurl{10.1111/jora.70255}}
\newblock
\shownote{e70255 1242286}.


\bibitem[Cinelli et~al\mbox{.}(2021)]%
        {Cinelli2021}
\bibfield{author}{\bibinfo{person}{Matteo Cinelli}, \bibinfo{person}{Gianmarco
  De~Francisci~Morales}, \bibinfo{person}{Alessandro Galeazzi},
  \bibinfo{person}{Walter Quattrociocchi}, {and} \bibinfo{person}{Michele
  Starnini}.} \bibinfo{year}{2021}\natexlab{}.
\newblock \showarticletitle{The echo chamber effect on social media}.
\newblock \bibinfo{journal}{\emph{Proceedings of the National Academy of
  Sciences}} \bibinfo{volume}{118}, \bibinfo{number}{9} (\bibinfo{year}{2021}),
  \bibinfo{pages}{e2023301118}.
\newblock
\href{https://doi.org/10.1073/pnas.2023301118}{doi:\nolinkurl{10.1073/pnas.2023301118}}


\bibitem[Cocchi et~al\mbox{.}(2025)]%
        {Cocchi2025}
\bibfield{author}{\bibinfo{person}{Arturo Cocchi}, \bibinfo{person}{Mariek
  M.~P. Vanden~Abeele}, \bibinfo{person}{Marijn Martens},
  \bibinfo{person}{Ernst H.~W. Koster}, \bibinfo{person}{Bram De~Wever}, {and}
  \bibinfo{person}{Tom de Leyn}.} \bibinfo{year}{2025}\natexlab{}.
\newblock \showarticletitle{Assessing Belgian Adolescents’ Negative Digital
  Experiences in Everyday Life: The Mundane Digital Harms Scale}.
\newblock \bibinfo{journal}{\emph{Journal of Children and Media}}
  (\bibinfo{year}{2025}), \bibinfo{pages}{1--22}.
\newblock
\href{https://doi.org/10.1080/17482798.2025.2537765}{doi:\nolinkurl{10.1080/17482798.2025.2537765}}


\bibitem[Commission(2026)]%
        {european_commission_commission_2026}
\bibfield{author}{\bibinfo{person}{European Commission}.}
  \bibinfo{year}{2026}\natexlab{}.
\newblock \bibinfo{title}{Commission accepts {Meta}'s commitments under the
  {DSA} to simplify reporting illegal content and challenging content
  moderation}.
\newblock
\urldef\tempurl%
\url{https://ec.europa.eu/detail/en/ip_26_2616}
\showURL{%
\tempurl}


\bibitem[Commission et~al\mbox{.}(2025)]%
        {New_EU_guidelines}
\bibfield{author}{\bibinfo{person}{European Commission},
  \bibinfo{person}{Content Directorate-General~for Communications~Networks},
  {and} \bibinfo{person}{Technology}.} \bibinfo{year}{2025}\natexlab{}.
\newblock
\urldef\tempurl%
\url{https://school-education.ec.europa.eu/en/discover/news/new-eu-guidelines-protection-minors}
\showURL{%
\tempurl}


\bibitem[Creswell and {Plano Clark}(2018)]%
        {CreswellPlanoClark2018}
\bibfield{author}{\bibinfo{person}{John~W. Creswell} {and}
  \bibinfo{person}{Vicki~L. {Plano Clark}}.} \bibinfo{year}{2018}\natexlab{}.
\newblock \bibinfo{booktitle}{\emph{Designing and Conducting Mixed Methods
  Research} (\bibinfo{edition}{3} ed.)}.
\newblock \bibinfo{publisher}{SAGE}, \bibinfo{address}{Thousand Oaks, CA}.
\newblock
\showISBNx{978-1-4833-4437-9}


\bibitem[de~Groot et~al\mbox{.}(2023)]%
        {deGroot2023}
\bibfield{author}{\bibinfo{person}{Tjitske de Groot},
  \bibinfo{person}{Mariëtte de Haan}, {and} \bibinfo{person}{Maartje van
  Dijken}.} \bibinfo{year}{2023}\natexlab{}.
\newblock \showarticletitle{Learning in and about a filtered universe: young
  people’s awareness and control of algorithms in social media}.
\newblock \bibinfo{journal}{\emph{Learning, Media and Technology}}
  \bibinfo{volume}{48}, \bibinfo{number}{4} (\bibinfo{year}{2023}),
  \bibinfo{pages}{701--713}.
\newblock
\href{https://doi.org/10.1080/17439884.2023.2253730}{doi:\nolinkurl{10.1080/17439884.2023.2253730}}


\bibitem[Dekker et~al\mbox{.}(2025)]%
        {Dekker2025}
\bibfield{author}{\bibinfo{person}{Cynthia~A. Dekker},
  \bibinfo{person}{Susanne~E. Baumgartner}, {and} \bibinfo{person}{Sindy~R.
  Sumter}.} \bibinfo{year}{2025}\natexlab{}.
\newblock \showarticletitle{For you vs. for everyone: The effectiveness of
  algorithmic personalization in driving social media engagement}.
\newblock \bibinfo{journal}{\emph{Telematics and Informatics}}
  \bibinfo{volume}{101} (\bibinfo{year}{2025}), \bibinfo{pages}{102300}.
\newblock
\showISSN{0736-5853}
\href{https://doi.org/10.1016/j.tele.2025.102300}{doi:\nolinkurl{10.1016/j.tele.2025.102300}}


\bibitem[DeVito et~al\mbox{.}(2018)]%
        {folk-theories1}
\bibfield{author}{\bibinfo{person}{Michael~Ann DeVito}, \bibinfo{person}{Jeremy
  Birnholtz}, \bibinfo{person}{Jeffery~T. Hancock}, \bibinfo{person}{Megan
  French}, {and} \bibinfo{person}{Sunny Liu}.} \bibinfo{year}{2018}\natexlab{}.
\newblock \showarticletitle{How People Form Folk Theories of Social Media Feeds
  and What it Means for How We Study Self-Presentation}. In
  \bibinfo{booktitle}{\emph{Proceedings of the 2018 CHI Conference on Human
  Factors in Computing Systems}} (Montreal QC, Canada)
  \emph{(\bibinfo{series}{CHI '18})}. \bibinfo{publisher}{Association for
  Computing Machinery}, \bibinfo{address}{New York, NY, USA},
  \bibinfo{pages}{1–12}.
\newblock
\showISBNx{9781450356206}
\href{https://doi.org/10.1145/3173574.3173694}{doi:\nolinkurl{10.1145/3173574.3173694}}


\bibitem[DeVito et~al\mbox{.}(2017)]%
        {folk-theories2}
\bibfield{author}{\bibinfo{person}{Michael~Ann DeVito}, \bibinfo{person}{Darren
  Gergle}, {and} \bibinfo{person}{Jeremy Birnholtz}.}
  \bibinfo{year}{2017}\natexlab{}.
\newblock \showarticletitle{"Algorithms ruin everything": RIPTwitter, Folk
  Theories, and Resistance to Algorithmic Change in Social Media}. In
  \bibinfo{booktitle}{\emph{Proceedings of the 2017 CHI Conference on Human
  Factors in Computing Systems}} (Denver, Colorado, USA)
  \emph{(\bibinfo{series}{CHI '17})}. \bibinfo{publisher}{Association for
  Computing Machinery}, \bibinfo{address}{New York, NY, USA},
  \bibinfo{pages}{3163–3174}.
\newblock
\showISBNx{9781450346559}
\href{https://doi.org/10.1145/3025453.3025659}{doi:\nolinkurl{10.1145/3025453.3025659}}


\bibitem[Dogruel(2021)]%
        {Dogruel2021}
\bibfield{author}{\bibinfo{person}{Leyla Dogruel}.}
  \bibinfo{year}{2021}\natexlab{}.
\newblock \bibinfo{booktitle}{\emph{What is Algorithm Literacy? A
  Conceptualization and Challenges Regarding its Empirical Measurement}}.
  Vol.~\bibinfo{volume}{9}.
\newblock \bibinfo{publisher}{Digital Communication Research},
  \bibinfo{address}{Berlin}, \bibinfo{pages}{67--93}.
\newblock
\showISBNx{978-3-945681-09-1}
\showISSN{2198-7610}
\href{https://doi.org/10.48541/dcr.v9.3}{doi:\nolinkurl{10.48541/dcr.v9.3}}


\bibitem[Dogruel et~al\mbox{.}(2021)]%
        {Dogruel2022}
\bibfield{author}{\bibinfo{person}{Leyla Dogruel}, \bibinfo{person}{Philipp
  Masur}, {and} \bibinfo{person}{Sven Joeckel}.}
  \bibinfo{year}{2021}\natexlab{}.
\newblock \showarticletitle{Development and validation of an algorithm literacy
  scale for internet users}.
\newblock \bibinfo{journal}{\emph{Communication Methods and Measures}}
  \bibinfo{volume}{16}, \bibinfo{number}{2} (\bibinfo{date}{Sep}
  \bibinfo{year}{2021}), \bibinfo{pages}{115–133}.
\newblock
\href{https://doi.org/10.1080/19312458.2021.1968361}{doi:\nolinkurl{10.1080/19312458.2021.1968361}}


\bibitem[Dong et~al\mbox{.}(2026)]%
        {dong_available_2026}
\bibfield{author}{\bibinfo{person}{Jingxin Dong}, \bibinfo{person}{Lingyun
  Chen}, \bibinfo{person}{Chen Ling}, {and} \bibinfo{person}{Colin~M. Gray}.}
  \bibinfo{year}{2026}\natexlab{}.
\newblock \bibinfo{title}{Available but {Not} {Usable}: {Dark} {Patterns} and
  {Interaction} {Cost} in {Social} {Media} {Privacy} and {Safety} {Settings}
  for {Teens}}.
\newblock
\href{https://doi.org/10.48550/ARXIV.2609.28672}{doi:\nolinkurl{10.48550/ARXIV.2609.28672}}
\newblock
\shownote{Version Number: 1}.


\bibitem[Dumitrescu et~al\mbox{.}(2023)]%
        {Dumitrescu2023}
\bibfield{author}{\bibinfo{person}{Marius Dumitrescu},
  \bibinfo{person}{Nicoleta Dumitrescu}, {and} \bibinfo{person}{Şerban
  Turliuc}.} \bibinfo{year}{2023}\natexlab{}.
\newblock \showarticletitle{The Social Media Addiction: What Have We Learned So
  Far? -- A Review}.
\newblock \bibinfo{journal}{\emph{BRAIN. Broad Research in Artificial
  Intelligence and Neuroscience}} \bibinfo{volume}{14}, \bibinfo{number}{1}
  (\bibinfo{year}{2023}), \bibinfo{pages}{117--137}.
\newblock
\href{https://doi.org/10.18662/brain/14.1/410}{doi:\nolinkurl{10.18662/brain/14.1/410}}


\bibitem[Dwivedi-Yu et~al\mbox{.}(2022)]%
        {dwivedi-yu_affective_2022}
\bibfield{author}{\bibinfo{person}{Jane Dwivedi-Yu}, \bibinfo{person}{Yi-Chia
  Wang}, \bibinfo{person}{Lijing Qin}, \bibinfo{person}{Cristian
  Canton-Ferrer}, {and} \bibinfo{person}{Alon~Y. Halevy}.}
  \bibinfo{year}{2022}\natexlab{}.
\newblock \showarticletitle{Affective {Signals} in a {Social} {Media}
  {Recommender} {System}}. In \bibinfo{booktitle}{\emph{Proceedings of the 28th
  {ACM} {SIGKDD} {Conference} on {Knowledge} {Discovery} and {Data} {Mining}}}
  \emph{(\bibinfo{series}{{KDD} '22})}. \bibinfo{publisher}{Association for
  Computing Machinery}, \bibinfo{address}{New York, NY, USA},
  \bibinfo{pages}{2831--2841}.
\newblock
\showISBNx{978-1-4503-9385-0}
\href{https://doi.org/10.1145/3534678.3539054}{doi:\nolinkurl{10.1145/3534678.3539054}}


\bibitem[Dyer et~al\mbox{.}(2024)]%
        {Dyer2024}
\bibfield{author}{\bibinfo{person}{W.~Justin Dyer}, \bibinfo{person}{Sarah~M.
  Coyne}, \bibinfo{person}{Megan Gale}, {and} \bibinfo{person}{J.~Andan
  Sheppard}.} \bibinfo{year}{2024}\natexlab{}.
\newblock \showarticletitle{Who’s most at risk? A person-centered approach to
  understanding the long-term relationship between early social media use and
  later depression across adolescence}.
\newblock \bibinfo{journal}{\emph{Journal of Adolescence}}
  \bibinfo{volume}{100}, \bibinfo{number}{1} (\bibinfo{year}{2024}),
  \bibinfo{pages}{117--130}.
\newblock
\href{https://doi.org/10.1002/jad.12362}{doi:\nolinkurl{10.1002/jad.12362}}


\bibitem[Eckles(2022)]%
        {eckles2022algorithmic}
\bibfield{author}{\bibinfo{person}{Dean Eckles}.}
  \bibinfo{year}{2022}\natexlab{}.
\newblock \showarticletitle{Algorithmic transparency and assessing effects of
  algorithmic ranking}.
\newblock \bibinfo{journal}{\emph{testimony before the Senate Subcommittee on
  Communications, Media, and Broadband}} (\bibinfo{year}{2022}).
\newblock


\bibitem[Eg et~al\mbox{.}(2023)]%
        {EG}
\bibfield{author}{\bibinfo{person}{Ragnhild Eg}, \bibinfo{person}{Özlem
  Tønnesen}, {and} \bibinfo{person}{Merete Tennfjord}.}
  \bibinfo{year}{2023}\natexlab{}.
\newblock \showarticletitle{A scoping review of personalized user experiences
  on social media: The interplay between algorithms and human factors}.
\newblock \bibinfo{journal}{\emph{Computers in Human Behavior Reports}}
  \bibinfo{volume}{9} (\bibinfo{date}{03} \bibinfo{year}{2023}),
  \bibinfo{pages}{100253}.
\newblock
\href{https://doi.org/10.1016/j.chbr.2022.100253}{doi:\nolinkurl{10.1016/j.chbr.2022.100253}}


\bibitem[El~Malki et~al\mbox{.}(2026)]%
        {Bonsai2025}
\bibfield{author}{\bibinfo{person}{Omar El~Malki}, \bibinfo{person}{Marianne
  Aubin Le~Qu{\'e}r{\'e}}, \bibinfo{person}{Andr{\'e}s Monroy-Hern{\'a}ndez},
  {and} \bibinfo{person}{Manoel Horta~Ribeiro}.}
  \bibinfo{year}{2026}\natexlab{}.
\newblock \showarticletitle{Bonsai: Intentional and Personalized Social Media
  Feeds}. In \bibinfo{booktitle}{\emph{Proceedings of the 2026 CHI Conference
  on Human Factors in Computing Systems}} \emph{(\bibinfo{series}{CHI '26})}.
  \bibinfo{publisher}{Association for Computing Machinery},
  \bibinfo{address}{New York, NY, USA}, Article \bibinfo{articleno}{1395},
  \bibinfo{numpages}{24}~pages.
\newblock
\showISBNx{9798400722783}
\href{https://doi.org/10.1145/3772318.3791855}{doi:\nolinkurl{10.1145/3772318.3791855}}


\bibitem[Ernst(2024)]%
        {Ernst2024}
\bibfield{author}{\bibinfo{person}{Julian Ernst}.}
  \bibinfo{year}{2024}\natexlab{}.
\newblock \showarticletitle{Understanding algorithmic recommendations. A
  qualitative study on children’s algorithm literacy in Switzerland}.
\newblock \bibinfo{journal}{\emph{Information, Communication \& Society}}
  \bibinfo{volume}{28}, \bibinfo{number}{11} (\bibinfo{date}{Jul}
  \bibinfo{year}{2024}), \bibinfo{pages}{1945–1961}.
\newblock
\href{https://doi.org/10.1080/1369118x.2024.2382224}{doi:\nolinkurl{10.1080/1369118x.2024.2382224}}


\bibitem[{European Commission}(2025)]%
        {EC-guidelines}
\bibfield{author}{\bibinfo{person}{{European Commission}}.}
  \bibinfo{year}{2025}\natexlab{}.
\newblock \bibinfo{title}{Communication from the Commission -- Guidelines on
  measures to ensure a high level of privacy, safety and security for minors
  online, pursuant to Article~28(4) of Regulation (EU) 2022/2065}.
\newblock
\urldef\tempurl%
\url{http://data.europa.eu/eli/C/2025/5519/oj}
\showURL{%
\tempurl}


\bibitem[{European Commission}(2026a)]%
        {ec2026addictive_design}
\bibfield{author}{\bibinfo{person}{{European Commission}}.}
  \bibinfo{year}{2026}\natexlab{a}.
\newblock \bibinfo{title}{Commission preliminarily finds the addictive design
  of {Instagram} and {Facebook} in breach of the {Digital Services Act}}.
\newblock \bibinfo{howpublished}{Press Release IP/26/1579, European Commission
  Press Corner}.
\newblock
\urldef\tempurl%
\url{https://ec.europa.eu/commission/presscorner/detail/en/ip_26_1579}
\showURL{%
\tempurl}
\newblock
\shownote{Accessed: 2026-09-04}.


\bibitem[{European Commission}(2026b)]%
        {ec2026tiktok_addictive_design}
\bibfield{author}{\bibinfo{person}{{European Commission}}.}
  \bibinfo{year}{2026}\natexlab{b}.
\newblock \bibinfo{title}{Commission preliminarily finds {TikTok}'s addictive
  design in breach of the {Digital Services Act}}.
\newblock \bibinfo{howpublished}{Press Release IP/26/312, European Commission
  Press Corner}.
\newblock
\urldef\tempurl%
\url{https://ec.europa.eu/commission/presscorner/detail/en/ip_26_312}
\showURL{%
\tempurl}
\newblock
\shownote{Accessed: 2026-09-04}.


\bibitem[{European Parliament and Council of the European Union}(2022)]%
        {DSA2022}
\bibfield{author}{\bibinfo{person}{{European Parliament and Council of the
  European Union}}.} \bibinfo{year}{2022}\natexlab{}.
\newblock \bibinfo{title}{Regulation ({EU}) 2022/2065 of the {European
  Parliament} and of the {Council} of 19 {October} 2022 on a {Single Market For
  Digital Services} and amending {Directive} 2000/31/{EC} ({Digital Services
  Act})}.
\newblock \bibinfo{howpublished}{Official Journal of the European Union, L
  277/1}.
\newblock
\urldef\tempurl%
\url{https://eur-lex.europa.eu/eli/reg/2022/2065/oj}
\showURL{%
\tempurl}
\newblock
\shownote{Text with EEA relevance}.


\bibitem[EY(2024)]%
        {EY2024}
\bibfield{author}{\bibinfo{person}{EY}.} \bibinfo{year}{2024}\natexlab{}.
\newblock \bibinfo{title}{Independent Audit on Instagram: For the Period of 29
  August 2023 to 30 June 2024, With an Assurance Report of Independent
  Accountants regarding Regulation (EU) 2022/2065, the Digital Services Act
  (DSA)}.
\newblock
  \bibinfo{howpublished}{\url{https://scontent-zrh1-1.xx.fbcdn.net/v/t39.8562-6/468562318_2548652918858554_7920553818496711968_n.pdf}}.
\newblock
\newblock
\shownote{Audit conducted for Meta Platforms}.


\bibitem[Fabbri and Boratto(2025)]%
        {Fabbri-RecSys}
\bibfield{author}{\bibinfo{person}{Matteo Fabbri} {and}
  \bibinfo{person}{Ludovico Boratto}.} \bibinfo{year}{2025}\natexlab{}.
\newblock \showarticletitle{Auditing Recommender Systems for User Empowerment
  in Very Large Online Platforms under the Digital Services Act}. In
  \bibinfo{booktitle}{\emph{Proceedings of the Nineteenth ACM Conference on
  Recommender Systems}} \emph{(\bibinfo{series}{RecSys '25})}.
  \bibinfo{publisher}{Association for Computing Machinery},
  \bibinfo{address}{New York, NY, USA}, \bibinfo{pages}{51–61}.
\newblock
\showISBNx{9798400713644}
\href{https://doi.org/10.1145/3705328.3748074}{doi:\nolinkurl{10.1145/3705328.3748074}}


\bibitem[Fabbri et~al\mbox{.}(2026)]%
        {Fabbri2026Feeding}
\bibfield{author}{\bibinfo{person}{Matteo Fabbri}, \bibinfo{person}{Jingyi
  Jia}, \bibinfo{person}{Pablo {Jerez Arnau}}, {and} \bibinfo{person}{Wolfgang
  Wörndl}.} \bibinfo{year}{2026}\natexlab{}.
\newblock \showarticletitle{Feeding the (short-video) feed: a design proposal
  for user control of social media recommender systems under the Digital
  Services Act}.
\newblock \bibinfo{journal}{\emph{International Journal of Human-Computer
  Studies}}  \bibinfo{volume}{214} (\bibinfo{year}{2026}),
  \bibinfo{pages}{103811}.
\newblock
\showISSN{1071-5819}
\href{https://doi.org/10.1016/j.ijhcs.2026.103811}{doi:\nolinkurl{10.1016/j.ijhcs.2026.103811}}


\bibitem[Faverio and Sidoti(2025)]%
        {pew2025teens}
\bibfield{author}{\bibinfo{person}{Michelle Faverio} {and}
  \bibinfo{person}{Olivia Sidoti}.} \bibinfo{year}{2025}\natexlab{}.
\newblock \bibinfo{title}{Teens, Social Media and {AI} Chatbots 2025}.
\newblock
\urldef\tempurl%
\url{https://www.pewresearch.org/internet/2025/12/09/teens-social-media-and-ai-chatbots-2025/}
\showURL{%
\tempurl}


\bibitem[Feng et~al\mbox{.}(2024)]%
        {Feng2024}
\bibfield{author}{\bibinfo{person}{K.~J.~Kevin Feng}, \bibinfo{person}{Xander
  Koo}, \bibinfo{person}{Lawrence Tan}, \bibinfo{person}{Amy Bruckman},
  \bibinfo{person}{David~W. McDonald}, {and} \bibinfo{person}{Amy~X. Zhang}.}
  \bibinfo{year}{2024}\natexlab{}.
\newblock \showarticletitle{Mapping the Design Space of Teachable Social Media
  Feed Experiences}. In \bibinfo{booktitle}{\emph{Proceedings of the 2024 CHI
  Conference on Human Factors in Computing Systems}} (Honolulu, HI, USA)
  \emph{(\bibinfo{series}{CHI '24})}. \bibinfo{publisher}{Association for
  Computing Machinery}, \bibinfo{address}{New York, NY, USA}, Article
  \bibinfo{articleno}{733}, \bibinfo{numpages}{20}~pages.
\newblock
\showISBNx{9798400703300}
\href{https://doi.org/10.1145/3613904.3642120}{doi:\nolinkurl{10.1145/3613904.3642120}}


\bibitem[Flynn et~al\mbox{.}(2025)]%
        {Flynn2025}
\bibfield{author}{\bibinfo{person}{Asher Flynn}, \bibinfo{person}{Zarina
  Vakhitova}, \bibinfo{person}{Lisa Wheildon}, \bibinfo{person}{Bridget
  Harris}, {and} \bibinfo{person}{Brady Robards}.}
  \bibinfo{year}{2025}\natexlab{}.
\newblock \showarticletitle{Content Moderation and Community Standards: The
  Disconnect Between Policy and User Experiences Reporting Harmful and
  Offensive Content on Social Media}.
\newblock \bibinfo{journal}{\emph{Policy \& Internet}} (\bibinfo{year}{2025}).
\newblock
\href{https://doi.org/10.1002/poi3.70006}{doi:\nolinkurl{10.1002/poi3.70006}}
\newblock
\shownote{First published: July 28, 2025}.


\bibitem[for Democracy and Technology(2025)]%
        {dsa-audit}
\bibfield{author}{\bibinfo{person}{Center for Democracy} {and}
  \bibinfo{person}{Technology}.} \bibinfo{year}{2025}\natexlab{}.
\newblock \bibinfo{title}{Civil society responds to DSA risk assessment
  reports: An initial feedback brief - Center for Democracy and Technology}.
\newblock
\urldef\tempurl%
\url{https://cdt.org/insights/dsa-civil-society-coordination-group-publishes-an-initial-analysis-of-the-major-online-platforms-risks-analysis-reports/}
\showURL{%
\tempurl}


\bibitem[Galissaire et~al\mbox{.}(2026)]%
        {galissaire_agegate_2026}
\bibfield{author}{\bibinfo{person}{Jessica Galissaire}, \bibinfo{person}{Salma
  Gomez}, {and} \bibinfo{person}{Lena-Maria Böswald}.}
  \bibinfo{year}{2026}\natexlab{}.
\newblock \bibinfo{title}{{AgeGate} {Tracker}}.
\newblock
\urldef\tempurl%
\url{https://www.interface-eu.org/publications/agegate-tracker}
\showURL{%
\tempurl}


\bibitem[Grace et~al\mbox{.}(2023)]%
        {Grace-Abel-Salen}
\bibfield{author}{\bibinfo{person}{Thomas~D Grace}, \bibinfo{person}{Christie
  Abel}, {and} \bibinfo{person}{Katie Salen}.} \bibinfo{year}{2023}\natexlab{}.
\newblock \showarticletitle{Child-Centered Design in the Digital World:
  Investigating the Implications of the Age-Appropriate Design Code for
  Interactive Digital Media}. In \bibinfo{booktitle}{\emph{Proceedings of the
  22nd Annual ACM Interaction Design and Children Conference}} (Chicago, IL,
  USA) \emph{(\bibinfo{series}{IDC '23})}. \bibinfo{publisher}{Association for
  Computing Machinery}, \bibinfo{address}{New York, NY, USA},
  \bibinfo{pages}{289–297}.
\newblock
\showISBNx{9798400701313}
\href{https://doi.org/10.1145/3585088.3589370}{doi:\nolinkurl{10.1145/3585088.3589370}}


\bibitem[Group et~al\mbox{.}(2025)]%
        {dsa_civil_society_coordination_group_initial_2025}
\bibfield{author}{\bibinfo{person}{DSA Civil Society~Coordination Group},
  \bibinfo{person}{Recommeder~System Taskforce}, {and} \bibinfo{person}{People
  vs Big~Tech}.} \bibinfo{year}{2025}\natexlab{}.
\newblock \bibinfo{title}{Initial {Analysis} on the {First} {Round} of {Risk}
  {Assessments} {Reports} under the {EU} {Digital} {Services} {Act}}.
\newblock
\urldef\tempurl%
\url{https://5rightsfoundation.com/wp-content/uploads/2025/03/Initial-analysis-on-the-first-round-of-Risk-Assessment-Reports-under-the-DSA.pdf}
\showURL{%
\tempurl}


\bibitem[Gruber and Hargittai(2023)]%
        {Gruber+Hargittai}
\bibfield{author}{\bibinfo{person}{Jonathan Gruber} {and}
  \bibinfo{person}{Eszter Hargittai}.} \bibinfo{year}{2023}\natexlab{}.
\newblock \showarticletitle{The importance of algorithm skills for informed
  Internet use}.
\newblock \bibinfo{journal}{\emph{Big Data \& Society}} \bibinfo{volume}{10},
  \bibinfo{number}{1} (\bibinfo{year}{2023}),
  \bibinfo{pages}{20539517231168100}.
\newblock
\href{https://doi.org/10.1177/20539517231168100}{doi:\nolinkurl{10.1177/20539517231168100}}


\bibitem[Głowacka et~al\mbox{.}(2023)]%
        {Panoptykon2023AlgorithmsTrauma}
\bibfield{author}{\bibinfo{person}{Dorota Głowacka},
  \bibinfo{person}{Katarzyna Szymielewicz}, {and} \bibinfo{person}{Piotr
  Sapieżyński}.} \bibinfo{year}{2023}\natexlab{}.
\newblock \bibinfo{booktitle}{\emph{Algorithms of Trauma \#2: Case Study
  Report}}.
\newblock \bibinfo{type}{{T}echnical {R}eport}.
  \bibinfo{institution}{Panoptykon Foundation}, \bibinfo{address}{Warsaw,
  Poland}.
\newblock
\urldef\tempurl%
\url{https://en.panoptykon.org/sites/default/files/2023-12/panoptykon_algorithms-of-trauma-2_case-study-report_dec-2023.pdf}
\showURL{%
\tempurl}
\newblock
\shownote{Case study testing Facebook’s recommender system and human agency
  tools}.


\bibitem[Hadfield-Hill(2020)]%
        {HadfieldHill2020}
\bibfield{author}{\bibinfo{person}{Sophie Hadfield-Hill}.}
  \bibinfo{year}{2020}\natexlab{}.
\newblock \showarticletitle{Child-Centered Design}.
\newblock In \bibinfo{booktitle}{\emph{The SAGE Encyclopedia of Children and
  Childhood Studies}}, \bibfield{editor}{\bibinfo{person}{Daniel~Thomas Cook}}
  (Ed.). \bibinfo{publisher}{SAGE Publications, Inc.}
\newblock
\href{https://doi.org/10.4135/9781529714388.n117}{doi:\nolinkurl{10.4135/9781529714388.n117}}


\bibitem[Haidt(2024)]%
        {haidt2024anxious}
\bibfield{author}{\bibinfo{person}{Jonathan Haidt}.}
  \bibinfo{year}{2024}\natexlab{}.
\newblock \bibinfo{booktitle}{\emph{The Anxious Generation: How the Great
  Rewiring of Childhood Is Causing an Epidemic of Mental Illness}}.
\newblock \bibinfo{publisher}{Penguin Press}, \bibinfo{address}{New York}. 400
  pages.
\newblock
\showISBNx{978-0-593-65503-0}


\bibitem[Haidt et~al\mbox{.}(oing)]%
        {HaidtCollaborativeReview}
\bibfield{author}{\bibinfo{person}{Jonathan Haidt}, \bibinfo{person}{Zach
  Rausch}, {and} \bibinfo{person}{Jean~M. Twenge}.}
  \bibinfo{year}{ongoing}\natexlab{}.
\newblock \bibinfo{title}{Social media and mental health: A collaborative
  review}.  (\bibinfo{year}{ongoing}).
\newblock
\urldef\tempurl%
\url{https://tinyurl.com/SocialMediaMentalHealthReview}
\showURL{%
\tempurl}
\newblock
\shownote{Unpublished manuscript, New York University}.


\bibitem[Hampton and Hales(2026)]%
        {hampton_constrained_2026}
\bibfield{author}{\bibinfo{person}{Keith~N. Hampton} {and}
  \bibinfo{person}{Gabriel~E. Hales}.} \bibinfo{year}{2026}\natexlab{}.
\newblock \showarticletitle{The {Constrained} {Generation}: {A} {Longitudinal}
  {Study} of {Adolescent} {Self}-{Esteem} and the {Misattribution} of {Harm} to
  {Social} {Media}}.
\newblock \bibinfo{journal}{\emph{Sage Open}} \bibinfo{volume}{16},
  \bibinfo{number}{4} (\bibinfo{date}{Oct.} \bibinfo{year}{2026}),
  \bibinfo{pages}{21582440261505080}.
\newblock
\showISSN{2158-2440}
\href{https://doi.org/10.1177/21582440261505080}{doi:\nolinkurl{10.1177/21582440261505080}}


\bibitem[Hong et~al\mbox{.}(2025)]%
        {hong_why_2025}
\bibfield{author}{\bibinfo{person}{Jihyeong Hong}, \bibinfo{person}{Eun-Young
  Ko}, \bibinfo{person}{Juho Kim}, {and} \bibinfo{person}{Jeong-woo Jang}.}
  \bibinfo{year}{2025}\natexlab{}.
\newblock \showarticletitle{Why {Social} {Media} {Users} {Press} '{Not}
  {Interested}': {Motivations}, {Anticipated} {Effects}, and {Result}
  {Interpretation}}.
\newblock \bibinfo{journal}{\emph{Proceedings of the ACM on Human-Computer
  Interaction}} \bibinfo{volume}{9}, \bibinfo{number}{7} (\bibinfo{date}{Oct.}
  \bibinfo{year}{2025}), \bibinfo{pages}{CSCW525:1--CSCW525:25}.
\newblock
\href{https://doi.org/10.1145/3757706}{doi:\nolinkurl{10.1145/3757706}}


\bibitem[in~Digital Child Safety Working~Group(2025)]%
        {Gasser+Cortesi}
\bibfield{author}{\bibinfo{person}{Frontiers in Digital Child Safety
  Working~Group}.} \bibinfo{year}{2025}\natexlab{}.
\newblock \bibinfo{booktitle}{\emph{Frontiers in digital child safety:
  Designing a child-centered digital environment that supports rights, agency,
  and well-being}}.
\newblock \bibinfo{type}{{T}echnical {R}eport}. \bibinfo{institution}{TUM Think
  Tank at the Munich, School of Politics and Public Policy at the Technical
  University of Munich, Berkman Klein Center for Internet \& Society at Harvard
  University, and Department of Communications and Media Research at the
  University of Zurich}.
\newblock
\urldef\tempurl%
\url{https://tumthinktank.de/wp-content/uploads/FRONTIERS-IN-DIGITAL-CHILD-SAFETY.pdf}
\showURL{%
\tempurl}


\bibitem[International(2024)]%
        {Amnesty}
\bibfield{author}{\bibinfo{person}{Amnesty International}.}
  \bibinfo{year}{2024}\natexlab{}.
\newblock \bibinfo{title}{Driven into Darkness: How TikTok’s ‘For You’
  Feed Encourages Self-Harm and Suicidal Ideation - Amnesty International}.
\newblock
\urldef\tempurl%
\url{https://www.amnesty.org/en/documents/pol40/7350/2023/en/}
\showURL{%
\tempurl}


\bibitem[Jannach et~al\mbox{.}(2017)]%
        {jannach_user_2017}
\bibfield{author}{\bibinfo{person}{Dietmar Jannach}, \bibinfo{person}{Sidra
  Naveed}, {and} \bibinfo{person}{Michael Jugovac}.}
  \bibinfo{year}{2017}\natexlab{}.
\newblock \showarticletitle{User {Control} in {Recommender} {Systems}:
  {Overview} and {Interaction} {Challenges}}. In
  \bibinfo{booktitle}{\emph{E-{Commerce} and {Web} {Technologies}}},
  \bibfield{editor}{\bibinfo{person}{Derek Bridge} {and}
  \bibinfo{person}{Heiner Stuckenschmidt}} (Eds.). \bibinfo{publisher}{Springer
  International Publishing}, \bibinfo{address}{Cham}, \bibinfo{pages}{21--33}.
\newblock
\showISBNx{978-3-319-53676-7}
\href{https://doi.org/10.1007/978-3-319-53676-7_2}{doi:\nolinkurl{10.1007/978-3-319-53676-7_2}}


\bibitem[Jaursch et~al\mbox{.}(2024)]%
        {Jaursch2024}
\bibfield{author}{\bibinfo{person}{Julian Jaursch}, \bibinfo{person}{Jakob
  Ohme}, {and} \bibinfo{person}{Ulrike Klinger}.}
  \bibinfo{year}{2024}\natexlab{}.
\newblock \bibinfo{booktitle}{\emph{Enabling {Research} with {Publicly}
  {Accessible} {Platform} {Data}: {Early} {DSA} {Compliance} {Issues} and
  {Suggestions} for {Improvement}}}.
\newblock \bibinfo{type}{{T}echnical {R}eport}.
  \bibinfo{institution}{Weizenbaum Institute}.
\newblock
\urldef\tempurl%
\url{https://www.weizenbaum-library.de/items/39a490c3-f3c1-42a7-a530-318b17e9de49}
\showURL{%
\tempurl}


\bibitem[Jawaheer et~al\mbox{.}(2014)]%
        {jawaheer_modeling_2014}
\bibfield{author}{\bibinfo{person}{Gawesh Jawaheer}, \bibinfo{person}{Peter
  Weller}, {and} \bibinfo{person}{Patty Kostkova}.}
  \bibinfo{year}{2014}\natexlab{}.
\newblock \showarticletitle{Modeling {User} {Preferences} in {Recommender}
  {Systems}: {A} {Classification} {Framework} for {Explicit} and {Implicit}
  {User} {Feedback}}.
\newblock \bibinfo{journal}{\emph{ACM Transactions on Interactive Intelligent
  Systems (TiiS)}} \bibinfo{volume}{4}, \bibinfo{number}{2}
  (\bibinfo{date}{June} \bibinfo{year}{2014}), \bibinfo{pages}{8:1--8:26}.
\newblock
\showISSN{2160-6455}
\href{https://doi.org/10.1145/2512208}{doi:\nolinkurl{10.1145/2512208}}


\bibitem[Jóźwiak(2025)]%
        {jozwiak_dsas_2025}
\bibfield{author}{\bibinfo{person}{Magdalena Jóźwiak}.}
  \bibinfo{year}{2025}\natexlab{}.
\newblock \bibinfo{title}{The {DSA}’s {Systemic} {Risk} {Framework}: {Taking}
  {Stock} and {Looking} {Ahead}}.
\newblock
\urldef\tempurl%
\url{https://dsa-observatory.eu/2025/05/27/the-dsas-systemic-risk-framework-taking-stock-and-looking-ahead/}
\showURL{%
\tempurl}


\bibitem[Kahila et~al\mbox{.}(2024)]%
        {kahila2024}
\bibfield{author}{\bibinfo{person}{Juho Kahila}, \bibinfo{person}{Henriikka
  Vartiainen}, \bibinfo{person}{Matti Tedre}, {and} \bibinfo{person}{Sonsoles
  L{\'o}pez-Pernas}.} \bibinfo{year}{2024}\natexlab{}.
\newblock \showarticletitle{Children's Data Privacy Fears on Social Media}.
\newblock \bibinfo{journal}{\emph{SSRN Electronic Journal}}
  (\bibinfo{date}{apr} \bibinfo{year}{2024}).
\newblock
\href{https://doi.org/10.2139/ssrn.4794092}{doi:\nolinkurl{10.2139/ssrn.4794092}}


\bibitem[Karizat et~al\mbox{.}(2021)]%
        {Karizat2021}
\bibfield{author}{\bibinfo{person}{Nadia Karizat}, \bibinfo{person}{Dan
  Delmonaco}, \bibinfo{person}{Motahhare Eslami}, {and}
  \bibinfo{person}{Nazanin Andalibi}.} \bibinfo{year}{2021}\natexlab{}.
\newblock \showarticletitle{Algorithmic Folk Theories and Identity: How TikTok
  Users Co-Produce Knowledge of Identity and Engage in Algorithmic Resistance}.
\newblock \bibinfo{journal}{\emph{Proc. ACM Hum.-Comput. Interact.}}
  \bibinfo{volume}{5}, \bibinfo{number}{CSCW2}, Article
  \bibinfo{articleno}{305} (\bibinfo{date}{Oct.} \bibinfo{year}{2021}),
  \bibinfo{numpages}{44}~pages.
\newblock
\href{https://doi.org/10.1145/3476046}{doi:\nolinkurl{10.1145/3476046}}


\bibitem[Kircaburun and Griffiths(2018)]%
        {Kircaburun2018}
\bibfield{author}{\bibinfo{person}{Kagan Kircaburun} {and}
  \bibinfo{person}{Mark~D. Griffiths}.} \bibinfo{year}{2018}\natexlab{}.
\newblock \showarticletitle{Instagram addiction and the {B}ig {F}ive of
  personality: The mediating role of self-liking}.
\newblock \bibinfo{journal}{\emph{Journal of Behavioral Addictions}}
  \bibinfo{volume}{7}, \bibinfo{number}{1} (\bibinfo{year}{2018}),
  \bibinfo{pages}{158--170}.
\newblock
\href{https://doi.org/10.1556/2006.7.2018.15}{doi:\nolinkurl{10.1556/2006.7.2018.15}}


\bibitem[Kresin et~al\mbox{.}(2025)]%
        {Kresin2025}
\bibfield{author}{\bibinfo{person}{Soraya Kresin}, \bibinfo{person}{Kerstin
  Kremer}, \bibinfo{person}{Andreas Nehring}, {and}
  \bibinfo{person}{Alexander~Georg Büssing}.} \bibinfo{year}{2025}\natexlab{}.
\newblock \showarticletitle{Students' awareness and conceptions of
  science-related communication mechanisms on social media}.
\newblock \bibinfo{journal}{\emph{Journal of Research in Science Teaching}}
  \bibinfo{volume}{62}, \bibinfo{number}{3} (\bibinfo{year}{2025}),
  \bibinfo{pages}{756--791}.
\newblock
\showeprint{https://onlinelibrary.wiley.com/doi/pdf/10.1002/tea.21973}
\href{https://doi.org/10.1002/tea.21973}{doi:\nolinkurl{10.1002/tea.21973}}


\bibitem[Kuss and Griffiths(2011)]%
        {Kuss2011}
\bibfield{author}{\bibinfo{person}{Daria~J. Kuss} {and}
  \bibinfo{person}{Mark~D. Griffiths}.} \bibinfo{year}{2011}\natexlab{}.
\newblock \showarticletitle{Online Social Networking and Addiction—A Review
  of the Psychological Literature}.
\newblock \bibinfo{journal}{\emph{International Journal of Environmental
  Research and Public Health}} \bibinfo{volume}{8}, \bibinfo{number}{9}
  (\bibinfo{year}{2011}), \bibinfo{pages}{3528--3552}.
\newblock
\href{https://doi.org/10.3390/ijerph8093528}{doi:\nolinkurl{10.3390/ijerph8093528}}


\bibitem[Külling-Knecht et~al\mbox{.}(2024)]%
        {JAMES2024}
\bibfield{author}{\bibinfo{person}{Céline Külling-Knecht},
  \bibinfo{person}{Gregor Waller}, \bibinfo{person}{Isabel Willemse},
  \bibinfo{person}{Svenja Deda-Bröchin}, \bibinfo{person}{Lilian Suter},
  \bibinfo{person}{Pascal Streule}, \bibinfo{person}{Nicolò Settegrana},
  \bibinfo{person}{Mirjam Jochim}, \bibinfo{person}{Jael Bernath}, {and}
  \bibinfo{person}{Daniel Süss}.} \bibinfo{year}{2024}\natexlab{}.
\newblock \bibinfo{booktitle}{\emph{Ergebnisbericht zur {JAMES}-{Studie}
  2024}}.
\newblock \bibinfo{type}{{T}echnical {R}eport}. \bibinfo{institution}{Zürcher
  Hochschule für Angewandte Wissenschaften}, \bibinfo{address}{Zürich}.
\newblock


\bibitem[Laczi and Póser(2025)]%
        {LacziPoser2025}
\bibfield{author}{\bibinfo{person}{Szandra~Anna Laczi} {and}
  \bibinfo{person}{Valéria Póser}.} \bibinfo{year}{2025}\natexlab{}.
\newblock \showarticletitle{Digital Parenthood: Manipulated reality - the
  impact of social media algorithms on Young People’s Worldview}.
\newblock \bibinfo{journal}{\emph{2025 IEEE 23rd World Symposium on Applied
  Machine Intelligence and Informatics (SAMI)}} (\bibinfo{date}{Jan}
  \bibinfo{year}{2025}), \bibinfo{pages}{000153–000158}.
\newblock
\href{https://doi.org/10.1109/sami63904.2025.10883322}{doi:\nolinkurl{10.1109/sami63904.2025.10883322}}


\bibitem[Leonhard et~al\mbox{.}(2026)]%
        {leonhard_being_2026}
\bibfield{author}{\bibinfo{person}{Larissa Leonhard}, \bibinfo{person}{Ruth
  Wendt}, {and} \bibinfo{person}{Claudia Riesmeyer}.}
  \bibinfo{year}{2026}\natexlab{}.
\newblock \showarticletitle{Being literate, behaving literate? {A}
  mixed-methods approach to adolescents’ algorithm literacy and behavioral
  strategies on social media}.
\newblock \bibinfo{journal}{\emph{New Media \& Society}} (\bibinfo{date}{May}
  \bibinfo{year}{2026}), \bibinfo{pages}{14614448261446589}.
\newblock
\showISSN{1461-4448}
\href{https://doi.org/10.1177/14614448261446589}{doi:\nolinkurl{10.1177/14614448261446589}}


\bibitem[Li et~al\mbox{.}(2025)]%
        {li_beyond_2025}
\bibfield{author}{\bibinfo{person}{Wenqi Li}, \bibinfo{person}{Jui-Ching Kuo},
  \bibinfo{person}{Manyu Sheng}, \bibinfo{person}{Pengyi Zhang}, {and}
  \bibinfo{person}{Qunfang Wu}.} \bibinfo{year}{2025}\natexlab{}.
\newblock \showarticletitle{Beyond {Explicit} and {Implicit}: {How} {Users}
  {Provide} {Feedback} to {Shape} {Personalized} {Recommendation} {Content}}.
  In \bibinfo{booktitle}{\emph{Proceedings of the 2025 {CHI} {Conference} on
  {Human} {Factors} in {Computing} {Systems}}} \emph{(\bibinfo{series}{{CHI}
  '25})}. \bibinfo{publisher}{Association for Computing Machinery},
  \bibinfo{address}{New York, NY, USA}, \bibinfo{pages}{1--17}.
\newblock
\showISBNx{979-8-4007-1394-1}
\href{https://doi.org/10.1145/3706598.3713241}{doi:\nolinkurl{10.1145/3706598.3713241}}


\bibitem[{Library of Congress}(2025)]%
        {Amsterdam2025BitsOfFreedom}
\bibfield{author}{\bibinfo{person}{{Library of Congress}}.}
  \bibinfo{year}{2025}\natexlab{}.
\newblock \bibinfo{title}{Netherlands: {Amsterdam} {Court} of {Appeals}
  {Orders} {Meta} to {Implement} {Algorithm}-{Choice} {Changes} for {Facebook}
  and {Instagram} by {End} of {Year}}.
\newblock
\urldef\tempurl%
\url{https://www.loc.gov/item/global-legal-monitor/2025-12-10/netherlands-amsterdam-court-of-appeals-orders-meta-to-implement-algorithm-choice-changes-for-facebook-and-instagram-by-end-of-year/}
\showURL{%
\tempurl}
\newblock
\shownote{Reports on District Court of Amsterdam, {Bits of Freedom v. Meta
  Ireland}, judgment of 2 October 2025, and the Amsterdam Court of Appeals
  order of 28 October 2025.}.


\bibitem[Liu et~al\mbox{.}(2024)]%
        {liu2024trainyoutuberecommenderavoid}
\bibfield{author}{\bibinfo{person}{Alexander Liu}, \bibinfo{person}{Siqi Wu},
  {and} \bibinfo{person}{Paul Resnick}.} \bibinfo{year}{2024}\natexlab{}.
\newblock \bibinfo{title}{How to Train Your YouTube Recommender to Avoid
  Unwanted Videos}.
\newblock
\showeprint[arxiv]{2307.14551}~[cs.CY]
\urldef\tempurl%
\url{https://arxiv.org/abs/2307.14551}
\showURL{%
\tempurl}


\bibitem[Liu and Marciano(2024)]%
        {Liu2024}
\bibfield{author}{\bibinfo{person}{Yuning Liu} {and} \bibinfo{person}{Laura
  Marciano}.} \bibinfo{year}{2024}\natexlab{}.
\newblock \showarticletitle{Appnome analysis reveals small or no associations
  between social media app-specific usage and adolescent well-being}.
\newblock \bibinfo{journal}{\emph{Scientific Reports}} \bibinfo{volume}{14},
  \bibinfo{number}{1} (\bibinfo{year}{2024}), \bibinfo{pages}{30836}.
\newblock
\href{https://doi.org/10.1038/s41598-024-81665-8}{doi:\nolinkurl{10.1038/s41598-024-81665-8}}


\bibitem[Livingstone(2014)]%
        {livingstone_developing_2014}
\bibfield{author}{\bibinfo{person}{Sonia Livingstone}.}
  \bibinfo{year}{2014}\natexlab{}.
\newblock \showarticletitle{Developing social media literacy: {How} children
  learn to interpret risky opportunities on social network sites}.
\newblock \bibinfo{journal}{\emph{Communications}} \bibinfo{volume}{39},
  \bibinfo{number}{3} (\bibinfo{date}{Sept.} \bibinfo{year}{2014}),
  \bibinfo{pages}{283--303}.
\newblock
\showISSN{1613-4087}
\href{https://doi.org/10.1515/commun-2014-0113}{doi:\nolinkurl{10.1515/commun-2014-0113}}


\bibitem[Livingstone et~al\mbox{.}(2024)]%
        {livingstone2024best}
\bibfield{author}{\bibinfo{person}{Sonia Livingstone}, \bibinfo{person}{Nigel
  Cantwell}, \bibinfo{person}{Didem Özkul}, \bibinfo{person}{Gazal Shekhawat},
  {and} \bibinfo{person}{Beeban Kidron}.} \bibinfo{year}{2024}\natexlab{}.
\newblock \bibinfo{booktitle}{\emph{The best interests of the child in the
  digital environment}}.
\newblock \bibinfo{type}{{T}echnical {R}eport}. \bibinfo{institution}{Digital
  Futures for Children Centre}.
\newblock
\urldef\tempurl%
\url{https://www.digital-futures-for-children.net/digitalfutures-assets/digitalfutures-documents/Best-Interests-of-the-Child-FINAL.pdf}
\showURL{%
\tempurl}


\bibitem[Livingstone et~al\mbox{.}(2025)]%
        {Livingstone-Jessen2025}
\bibfield{author}{\bibinfo{person}{Sonia Livingstone},
  \bibinfo{person}{Reidar~Schei Jessen}, \bibinfo{person}{Mariya Stoilova},
  \bibinfo{person}{Line~Indrevoll Stänicke}, \bibinfo{person}{Richard Graham},
  \bibinfo{person}{Elisabeth Staksrud}, {and} \bibinfo{person}{Tine Jensen}.}
  \bibinfo{year}{2025}\natexlab{}.
\newblock \showarticletitle{Can Platform Literacy Protect Vulnerable Young
  People against the Risky Affordances of Social Media Platforms?}
\newblock \bibinfo{journal}{\emph{Information, Communication \& Society}}
  (\bibinfo{date}{jun} \bibinfo{year}{2025}), \bibinfo{pages}{1--18}.
\newblock
\href{https://doi.org/10.1080/1369118X.2025.2518254}{doi:\nolinkurl{10.1080/1369118X.2025.2518254}}


\bibitem[Livingstone and Pothong(2023)]%
        {Livingstone2023}
\bibfield{author}{\bibinfo{person}{Sonia Livingstone} {and}
  \bibinfo{person}{Kruakae Pothong}.} \bibinfo{year}{2023}\natexlab{}.
\newblock \bibinfo{booktitle}{\emph{Child Rights by Design: Guidance for
  Innovators of Digital Products and Services Used by Children}}.
\newblock \bibinfo{type}{Guidance Report}. \bibinfo{institution}{Digital
  Futures Commission, 5Rights Foundation}, \bibinfo{address}{London, UK}.
\newblock
\urldef\tempurl%
\url{https://cms.childrightsbydesign.5rightsfoundation.com/wp-content/uploads/2023/04/CRbD-spread_web.pdf}
\showURL{%
\tempurl}


\bibitem[Lukoff et~al\mbox{.}(2021)]%
        {Ulrik_agency}
\bibfield{author}{\bibinfo{person}{Kai Lukoff}, \bibinfo{person}{Ulrik Lyngs},
  \bibinfo{person}{Himanshu Zade}, \bibinfo{person}{J.~Vera Liao},
  \bibinfo{person}{James Choi}, \bibinfo{person}{Kaiyue Fan},
  \bibinfo{person}{Sean~A. Munson}, {and} \bibinfo{person}{Alexis Hiniker}.}
  \bibinfo{year}{2021}\natexlab{}.
\newblock \showarticletitle{How the Design of YouTube Influences User Sense of
  Agency}. In \bibinfo{booktitle}{\emph{Proceedings of the 2021 CHI Conference
  on Human Factors in Computing Systems}} (Yokohama, Japan)
  \emph{(\bibinfo{series}{CHI '21})}. \bibinfo{publisher}{Association for
  Computing Machinery}, \bibinfo{address}{New York, NY, USA}, Article
  \bibinfo{articleno}{368}, \bibinfo{numpages}{17}~pages.
\newblock
\showISBNx{9781450380966}
\href{https://doi.org/10.1145/3411764.3445467}{doi:\nolinkurl{10.1145/3411764.3445467}}


\bibitem[Lyngs et~al\mbox{.}(2019)]%
        {Lyngs-selfcontrol2019}
\bibfield{author}{\bibinfo{person}{Ulrik Lyngs}, \bibinfo{person}{Kai Lukoff},
  \bibinfo{person}{Petr Slovak}, \bibinfo{person}{Reuben Binns},
  \bibinfo{person}{Adam Slack}, \bibinfo{person}{Michael Inzlicht},
  \bibinfo{person}{Max Van~Kleek}, {and} \bibinfo{person}{Nigel Shadbolt}.}
  \bibinfo{year}{2019}\natexlab{}.
\newblock \showarticletitle{Self-Control in Cyberspace: Applying Dual Systems
  Theory to a Review of Digital Self-Control Tools}. In
  \bibinfo{booktitle}{\emph{Proceedings of the 2019 CHI Conference on Human
  Factors in Computing Systems}} (Glasgow, Scotland Uk)
  \emph{(\bibinfo{series}{CHI '19})}. \bibinfo{publisher}{Association for
  Computing Machinery}, \bibinfo{address}{New York, NY, USA},
  \bibinfo{pages}{1–18}.
\newblock
\showISBNx{9781450359702}
\href{https://doi.org/10.1145/3290605.3300361}{doi:\nolinkurl{10.1145/3290605.3300361}}


\bibitem[Malcorps et~al\mbox{.}(2023)]%
        {Malcorps}
\bibfield{author}{\bibinfo{person}{Sylvain Malcorps}, \bibinfo{person}{Arnaud
  Claes}, \bibinfo{person}{Thibault Philippette}, {and} \bibinfo{person}{Marie
  Dufrasne}.} \bibinfo{year}{2023}\natexlab{}.
\newblock \showarticletitle{Algorithmic literacy and media practices among
  young people in Brussels}.
\newblock \bibinfo{journal}{\emph{Brussels Studies}} (\bibinfo{year}{2023}).
\newblock
\href{https://doi.org/10.4000/brussels.6901}{doi:\nolinkurl{10.4000/brussels.6901}}


\bibitem[Marsden et~al\mbox{.}(2022)]%
        {Marsden2022}
\bibfield{author}{\bibinfo{person}{Linda Marsden}, \bibinfo{person}{Lilly
  Moody}, \bibinfo{person}{Betty Nguyen}, \bibinfo{person}{Lilly Tatam},
  \bibinfo{person}{Louisa Welland}, {and} \bibinfo{person}{Amanda Third}.}
  \bibinfo{year}{2022}\natexlab{}.
\newblock \bibinfo{booktitle}{\emph{Reimagining Online Safety Education through
  the Eyes of Young People: Co-Design Workshops with Young People to Inform
  Digital Learning Experiences}}.
\newblock \bibinfo{type}{Research Report}. \bibinfo{institution}{Young and
  Resilient Research Centre, Western Sydney University},
  \bibinfo{address}{Sydney}.
\newblock
\href{https://doi.org/10.26183/3bz3-r451}{doi:\nolinkurl{10.26183/3bz3-r451}}


\bibitem[McCrosky et~al\mbox{.}(2026)]%
        {mccrosky_does_2026}
\bibfield{author}{\bibinfo{person}{Jesse McCrosky}, \bibinfo{person}{Ranadheer
  Malla}, \bibinfo{person}{Aapo Tanskanen}, {and} \bibinfo{person}{Chico
  Camargo}.} \bibinfo{year}{2026}\natexlab{}.
\newblock \showarticletitle{Does {This} {Button} {Work}? {Investigating}
  {YouTube}'s {Ineffective} {User} {Controls}}. In
  \bibinfo{booktitle}{\emph{Proceedings of the {ACM} {Web} {Conference} 2026}}
  \emph{(\bibinfo{series}{{WWW} '26})}. \bibinfo{publisher}{Association for
  Computing Machinery}, \bibinfo{address}{New York, NY, USA},
  \bibinfo{pages}{1563--1573}.
\newblock
\showISBNx{979-8-4007-2307-0}
\href{https://doi.org/10.1145/3774904.3792183}{doi:\nolinkurl{10.1145/3774904.3792183}}


\bibitem[Mcdonald et~al\mbox{.}(2024)]%
        {McDonald2024}
\bibfield{author}{\bibinfo{person}{Nora Mcdonald}, \bibinfo{person}{John~S.
  Seberger}, {and} \bibinfo{person}{Afsaneh Razi}.}
  \bibinfo{year}{2024}\natexlab{}.
\newblock \showarticletitle{For Me or Not for Me? The Ease With Which Teens
  Navigate Accurate and Inaccurate Personalized Social Media Content}. In
  \bibinfo{booktitle}{\emph{Proceedings of the 2024 CHI Conference on Human
  Factors in Computing Systems}} (Honolulu, HI, USA)
  \emph{(\bibinfo{series}{CHI '24})}. \bibinfo{publisher}{Association for
  Computing Machinery}, \bibinfo{address}{New York, NY, USA}, Article
  \bibinfo{articleno}{904}, \bibinfo{numpages}{7}~pages.
\newblock
\showISBNx{9798400703300}
\href{https://doi.org/10.1145/3613904.3642297}{doi:\nolinkurl{10.1145/3613904.3642297}}


\bibitem[Mertala(2019)]%
        {Mertala2019}
\bibfield{author}{\bibinfo{person}{Pekka Mertala}.}
  \bibinfo{year}{2019}\natexlab{}.
\newblock \showarticletitle{Young children’s conceptions of computers, code,
  and the Internet}.
\newblock \bibinfo{journal}{\emph{International Journal of Child-Computer
  Interaction}}  \bibinfo{volume}{19} (\bibinfo{year}{2019}),
  \bibinfo{pages}{56--66}.
\newblock
\showISSN{2212-8689}
\href{https://doi.org/10.1016/j.ijcci.2018.11.003}{doi:\nolinkurl{10.1016/j.ijcci.2018.11.003}}


\bibitem[{Meta}(2026)]%
        {meta2026agreement}
\bibfield{author}{\bibinfo{person}{{Meta}}.} \bibinfo{year}{2026}\natexlab{}.
\newblock \bibinfo{title}{Our Agreement With Bipartisan Attorneys General:
  Calling on {TikTok} and {YouTube} to Join Us in Supporting Teens}.
\newblock \bibinfo{howpublished}{Meta Newsroom}.
\newblock
\urldef\tempurl%
\url{https://about.fb.com/news/2026/08/agreement-with-state-attorneys-general-supporting-teens/}
\showURL{%
\tempurl}
\newblock
\shownote{Accessed: 2026-09-04}.


\bibitem[{Meta Platforms Ireland Limited}(2024)]%
        {MetaInstagramSRA2024}
\bibfield{author}{\bibinfo{person}{{Meta Platforms Ireland Limited}}.}
  \bibinfo{year}{2024}\natexlab{}.
\newblock \bibinfo{booktitle}{\emph{Systemic Risk Assessment and Mitigation
  Report for {I}nstagram}}.
\newblock \bibinfo{type}{Systemic Risk Assessment}. \bibinfo{institution}{Meta
  Platforms, Inc.}
\newblock
\urldef\tempurl%
\url{https://transparency.meta.com/sr/dsa-sra_results_report-2024-instagram}
\showURL{%
\tempurl}
\newblock
\shownote{Prepared in accordance with {A}rticle 34 of the {D}igital {S}ervices
  {A}ct ({R}egulation ({EU}) 2022/2065)}.


\bibitem[Michiels et~al\mbox{.}(2022)]%
        {michiels2022}
\bibfield{author}{\bibinfo{person}{Lien Michiels}, \bibinfo{person}{Jens
  Leysen}, \bibinfo{person}{Annelien Smets}, {and} \bibinfo{person}{Bart
  Goethals}.} \bibinfo{year}{2022}\natexlab{}.
\newblock \showarticletitle{What {{Are Filter Bubbles Really}}? {{A Review}} of
  the {{Conceptual}} and {{Empirical Work}}}. In
  \bibinfo{booktitle}{\emph{Adjunct {{Proceedings}} of the 30th {{ACM
  Conference}} on {{User Modeling}}, {{Adaptation}} and {{Personalization}}}}
  \emph{(\bibinfo{series}{{{UMAP}} '22 {{Adjunct}}})}.
  \bibinfo{publisher}{Association for Computing Machinery},
  \bibinfo{address}{New York, NY, USA}, \bibinfo{pages}{274--279}.
\newblock
\showISBNx{978-1-4503-9232-7}
\href{https://doi.org/10.1145/3511047.3538028}{doi:\nolinkurl{10.1145/3511047.3538028}}


\bibitem[Mildner et~al\mbox{.}(2023)]%
        {Mildner_2023}
\bibfield{author}{\bibinfo{person}{Thomas Mildner}, \bibinfo{person}{Gian-Luca
  Savino}, \bibinfo{person}{Philip~R. Doyle}, \bibinfo{person}{Benjamin~R.
  Cowan}, {and} \bibinfo{person}{Rainer Malaka}.}
  \bibinfo{year}{2023}\natexlab{}.
\newblock \showarticletitle{About Engaging and Governing Strategies: A Thematic
  Analysis of Dark Patterns in Social Networking Services}. In
  \bibinfo{booktitle}{\emph{Proceedings of the 2023 CHI Conference on Human
  Factors in Computing Systems}} (Hamburg, Germany) \emph{(\bibinfo{series}{CHI
  '23})}. \bibinfo{publisher}{Association for Computing Machinery},
  \bibinfo{address}{New York, NY, USA}, Article \bibinfo{articleno}{192},
  \bibinfo{numpages}{15}~pages.
\newblock
\showISBNx{9781450394215}
\href{https://doi.org/10.1145/3544548.3580695}{doi:\nolinkurl{10.1145/3544548.3580695}}


\bibitem[Milton et~al\mbox{.}(2023)]%
        {10.1145/3544548.3581489}
\bibfield{author}{\bibinfo{person}{Ashlee Milton}, \bibinfo{person}{Leah
  Ajmani}, \bibinfo{person}{Michael~Ann DeVito}, {and} \bibinfo{person}{Stevie
  Chancellor}.} \bibinfo{year}{2023}\natexlab{}.
\newblock \showarticletitle{“I See Me Here”: Mental Health Content,
  Community, and Algorithmic Curation on TikTok}. In
  \bibinfo{booktitle}{\emph{Proceedings of the 2023 CHI Conference on Human
  Factors in Computing Systems}} (Hamburg, Germany) \emph{(\bibinfo{series}{CHI
  '23})}. \bibinfo{publisher}{Association for Computing Machinery},
  \bibinfo{address}{New York, NY, USA}, Article \bibinfo{articleno}{480},
  \bibinfo{numpages}{17}~pages.
\newblock
\showISBNx{9781450394215}
\href{https://doi.org/10.1145/3544548.3581489}{doi:\nolinkurl{10.1145/3544548.3581489}}


\bibitem[Montag and Hegelich(2020)]%
        {SM-usage}
\bibfield{author}{\bibinfo{person}{Christian Montag} {and}
  \bibinfo{person}{Simon Hegelich}.} \bibinfo{year}{2020}\natexlab{}.
\newblock \showarticletitle{Understanding Detrimental Aspects of Social Media
  Use: Will the Real Culprits Please Stand Up?}
\newblock \bibinfo{journal}{\emph{Frontiers in Sociology}}
  \bibinfo{volume}{Volume 5 - 2020} (\bibinfo{year}{2020}).
\newblock
\showISSN{2297-7775}
\href{https://doi.org/10.3389/fsoc.2020.599270}{doi:\nolinkurl{10.3389/fsoc.2020.599270}}


\bibitem[Moravec et~al\mbox{.}(2025)]%
        {Moravec2025}
\bibfield{author}{\bibinfo{person}{Vaclav Moravec}, \bibinfo{person}{Nik
  Hynek}, \bibinfo{person}{Marinko Skare}, \bibinfo{person}{Beata Gavurova},
  {and} \bibinfo{person}{Volodymyr Polishchuk}.}
  \bibinfo{year}{2025}\natexlab{}.
\newblock \showarticletitle{Algorithmic personalization: a study of knowledge
  gaps and digital media literacy}.
\newblock \bibinfo{journal}{\emph{Humanities and Social Sciences
  Communications}} \bibinfo{volume}{12}, \bibinfo{number}{1}
  (\bibinfo{year}{2025}), \bibinfo{pages}{341}.
\newblock
\href{https://doi.org/10.1057/s41599-025-04593-6}{doi:\nolinkurl{10.1057/s41599-025-04593-6}}


\bibitem[Moretta and Wegmann(2025)]%
        {Moretta2025}
\bibfield{author}{\bibinfo{person}{Tania Moretta} {and} \bibinfo{person}{Elisa
  Wegmann}.} \bibinfo{year}{2025}\natexlab{}.
\newblock \showarticletitle{Toward the classification of social media use
  disorder: Clinical characterization and proposed diagnostic criteria}.
\newblock \bibinfo{journal}{\emph{Addictive Behaviors Reports}}
  \bibinfo{volume}{21} (\bibinfo{year}{2025}), \bibinfo{pages}{100603}.
\newblock
\showISSN{2352-8532}
\href{https://doi.org/10.1016/j.abrep.2025.100603}{doi:\nolinkurl{10.1016/j.abrep.2025.100603}}


\bibitem[{Mozilla Foundation}(2022)]%
        {Mozilla2022DoesButtonWork}
\bibfield{author}{\bibinfo{person}{{Mozilla Foundation}}.}
  \bibinfo{year}{2022}\natexlab{}.
\newblock \bibinfo{booktitle}{\emph{Does this button work? Investigating
  YouTube’s ineffective user controls}}.
\newblock \bibinfo{type}{{T}echnical {R}eport}. \bibinfo{institution}{Mozilla
  Foundation}, \bibinfo{address}{San Francisco, CA}.
\newblock
\urldef\tempurl%
\url{https://foundation.mozilla.org/en/research/library/user-controls/report/}
\showURL{%
\tempurl}
\newblock
\shownote{Research report}.


\bibitem[Nguyen et~al\mbox{.}(2025)]%
        {Nguyen2025}
\bibfield{author}{\bibinfo{person}{Lan Nguyen}, \bibinfo{person}{Jared
  Walters}, \bibinfo{person}{Siddharth Paul}, \bibinfo{person}{Shay
  Monreal~Ijurco}, \bibinfo{person}{Georgia~E. Rainey}, \bibinfo{person}{Nupur
  Parekh}, \bibinfo{person}{Gabriel Blair}, {and} \bibinfo{person}{Miranda
  Darrah}.} \bibinfo{year}{2025}\natexlab{}.
\newblock \showarticletitle{Feeds, feelings, and focus: A systematic review and
  meta-analysis examining the cognitive and mental health correlates of
  short-form video use}.
\newblock \bibinfo{journal}{\emph{Psychological Bulletin}}
  \bibinfo{volume}{151}, \bibinfo{number}{9} (\bibinfo{year}{2025}),
  \bibinfo{pages}{1125--1146}.
\newblock
\href{https://doi.org/10.1037/bul0000498}{doi:\nolinkurl{10.1037/bul0000498}}


\bibitem[Nyhan et~al\mbox{.}(2026)]%
        {nyhan-IDC26}
\bibfield{author}{\bibinfo{person}{Megan Nyhan}, \bibinfo{person}{Kevin
  Doherty}, \bibinfo{person}{Daniel Snow}, \bibinfo{person}{Kayley Moylan},
  \bibinfo{person}{Rhys Jacka}, \bibinfo{person}{Izzy Fox},
  \bibinfo{person}{Barry O'Sullivan}, \bibinfo{person}{Josephine Griffith},
  {and} \bibinfo{person}{Susan Leavy}.} \bibinfo{year}{2026}\natexlab{}.
\newblock \showarticletitle{A Seat at The Table: Teen Experiences and
  Perceptions of Social Media Recommendation Algorithms}. In
  \bibinfo{booktitle}{\emph{Proceedings of the 25th Annual ACM Interaction
  Design and Children Conference}} \emph{(\bibinfo{series}{IDC '26})}.
  \bibinfo{publisher}{Association for Computing Machinery},
  \bibinfo{address}{New York, NY, USA}, \bibinfo{pages}{372–389}.
\newblock
\showISBNx{9798400722837}
\href{https://doi.org/10.1145/3773077.3806115}{doi:\nolinkurl{10.1145/3773077.3806115}}


\bibitem[Observatory(2025)]%
        {Admin_Admin_2025}
\bibfield{author}{\bibinfo{person}{DSA Observatory}.}
  \bibinfo{year}{2025}\natexlab{}.
\newblock \bibinfo{title}{Shortcomings of the first DSA Audits — and how to
  do better - DSA Observatory}.
\newblock
\urldef\tempurl%
\url{https://dsa-observatory.eu/2025/06/11/shortcomings-of-the-first-dsa-audits-and-how-to-do-better/}
\showURL{%
\tempurl}


\bibitem[Pariser(2011)]%
        {pariser2011}
\bibfield{author}{\bibinfo{person}{E. Pariser}.}
  \bibinfo{year}{2011}\natexlab{}.
\newblock \bibinfo{booktitle}{\emph{The Filter Bubble: What The Internet Is
  Hiding From You}}.
\newblock \bibinfo{publisher}{Penguin Books Limited}.
\newblock
\showISBNx{9780141969923}
\urldef\tempurl%
\url{https://books.google.ch/books?id=-FWO0puw3nYC}
\showURL{%
\tempurl}


\bibitem[{Parliament of Australia}(2024)]%
        {AUS-SMMA2024}
\bibfield{author}{\bibinfo{person}{{Parliament of Australia}}.}
  \bibinfo{year}{2024}\natexlab{}.
\newblock \bibinfo{title}{Online Safety Amendment (Social Media Minimum Age)
  Act 2024 (Cth), No.~127, 2024}.
\newblock \bibinfo{howpublished}{Federal Register of Legislation, C2024A00127}.
\newblock
\urldef\tempurl%
\url{https://www.legislation.gov.au/C2024A00127/asmade}
\showURL{%
\tempurl}
\newblock
\shownote{Assented to 10 December 2024. Minimum-age obligations in force from
  10 December 2025. Last accessed September 3, 2026}.


\bibitem[Popowski et~al\mbox{.}(2026)]%
        {elicitation-CHI26}
\bibfield{author}{\bibinfo{person}{Lindsay Popowski}, \bibinfo{person}{Xiyuan
  Wu}, \bibinfo{person}{Xuyang Zhu}, \bibinfo{person}{Tiziano Piccardi}, {and}
  \bibinfo{person}{Michael~S. Bernstein}.} \bibinfo{year}{2026}\natexlab{}.
\newblock \showarticletitle{Social Media Feed Elicitation}. In
  \bibinfo{booktitle}{\emph{Proceedings of the 2026 CHI Conference on Human
  Factors in Computing Systems}} \emph{(\bibinfo{series}{CHI '26})}.
  \bibinfo{publisher}{Association for Computing Machinery},
  \bibinfo{address}{New York, NY, USA}, Article \bibinfo{articleno}{1399},
  \bibinfo{numpages}{28}~pages.
\newblock
\showISBNx{9798400722783}
\href{https://doi.org/10.1145/3772318.3791569}{doi:\nolinkurl{10.1145/3772318.3791569}}


\bibitem[Press(2026)]%
        {tech_policy_press_global_2026}
\bibfield{author}{\bibinfo{person}{Tech~Policy Press}.}
  \bibinfo{year}{2026}\natexlab{}.
\newblock \bibinfo{title}{Global {Social} {Media} {Age} {Restriction}
  {Tracker}}.
\newblock
\urldef\tempurl%
\url{https://social-media-age-tracker.onrender.com/}
\showURL{%
\tempurl}


\bibitem[Regehr et~al\mbox{.}(2024)]%
        {UCL}
\bibfield{author}{\bibinfo{person}{Kaitlyn Regehr}, \bibinfo{person}{Caitlin
  Shaughnessy}, \bibinfo{person}{Minzhu Zhao}, {and} \bibinfo{person}{Nicola
  Shaughnessy}.} \bibinfo{year}{2024}\natexlab{}.
\newblock \bibinfo{title}{Safter scrolling: How algorithms popularise and
  gamify online hate and misogyny for young people}.
\newblock
\urldef\tempurl%
\url{https://www.ascl.org.uk/ASCL/media/ASCL/Help%20and%20advice/Inclusion/Safer-scrolling.pdf}
\showURL{%
\tempurl}


\bibitem[Reich and Calabrese(2025)]%
        {reich_civic_2025}
\bibfield{author}{\bibinfo{person}{Orsolya Reich} {and} \bibinfo{person}{Sofia
  Calabrese}.} \bibinfo{year}{2025}\natexlab{}.
\newblock \bibinfo{booktitle}{\emph{Civic {Discourse} and {Electoral}
  {Processes} in the {Risk} {Assessment} and {Mitigation} {Measures} {Reports}
  under the {Digital} {Services} {Act}: {An} {Analysis}}}.
\newblock \bibinfo{type}{{T}echnical {R}eport}. \bibinfo{institution}{European
  Partnership for Democracy, Civil Liberties Union for Europe}.
\newblock


\bibitem[Ribeiro et~al\mbox{.}(2020)]%
        {Ribeiro2020}
\bibfield{author}{\bibinfo{person}{Manoel~Horta Ribeiro},
  \bibinfo{person}{Raphael Ottoni}, \bibinfo{person}{Robert West},
  \bibinfo{person}{Virg{\'i}lio A.~F. Almeida}, {and} \bibinfo{person}{Wagner
  Meira~Jr.}} \bibinfo{year}{2020}\natexlab{}.
\newblock \showarticletitle{Auditing radicalization pathways on {YouTube}}. In
  \bibinfo{booktitle}{\emph{Proceedings of the 2020 Conference on Fairness,
  Accountability, and Transparency}}. \bibinfo{publisher}{ACM},
  \bibinfo{address}{New York, NY, USA}, \bibinfo{pages}{131--141}.
\newblock
\href{https://doi.org/10.1145/3351095.3372879}{doi:\nolinkurl{10.1145/3351095.3372879}}


\bibitem[Rideout et~al\mbox{.}(2022)]%
        {commonsense2021}
\bibfield{author}{\bibinfo{person}{Victoria Rideout}, \bibinfo{person}{Alanna
  Peebles}, \bibinfo{person}{Supreet Mann}, {and} \bibinfo{person}{Michael~B.
  Robb}.} \bibinfo{year}{2022}\natexlab{}.
\newblock \bibinfo{title}{The {Common Sense} Census: Media Use by Tweens and
  Teens, 2021}.
\newblock
\urldef\tempurl%
\url{https://www.commonsensemedia.org/sites/default/files/research/report/8-18-census-integrated-report-final-web_0.pdf}
\showURL{%
\tempurl}


\bibitem[Roberts and David(2022)]%
        {Roberts2022}
\bibfield{author}{\bibinfo{person}{James~A. Roberts} {and}
  \bibinfo{person}{Meredith~E. David}.} \bibinfo{year}{2022}\natexlab{}.
\newblock \showarticletitle{Instagram and TikTok Flow States and Their
  Association with Psychological Well-Being}.
\newblock \bibinfo{journal}{\emph{Cyberpsychology, Behavior, and Social
  Networking}} \bibinfo{volume}{26}, \bibinfo{number}{1}
  (\bibinfo{year}{2022}), \bibinfo{pages}{39--47}.
\newblock
\href{https://doi.org/10.1089/cyber.2022.0117}{doi:\nolinkurl{10.1089/cyber.2022.0117}}


\bibitem[Ruwitch(2026)]%
        {NPR2026MetaSettle}
\bibfield{author}{\bibinfo{person}{John Ruwitch}.}
  \bibinfo{year}{2026}\natexlab{}.
\newblock \showarticletitle{Meta, States Agree to \$17 Billion Settlement in
  Child Safety Trial}.
\newblock \bibinfo{journal}{\emph{NPR}} (\bibinfo{date}{Aug.}
  \bibinfo{year}{2026}).
\newblock
\newblock
\shownote{\url{https://www.npr.org/2026/08/26/nx-s1-5944781/meta-settlement-child-safety-lawsuit}.
  Last accessed September 09, 2026.}.


\bibitem[S et~al\mbox{.}(2025)]%
        {ECAT-mentalhealth}
\bibfield{author}{\bibinfo{person}{Manolios S}, \bibinfo{person}{Sala A},
  \bibinfo{person}{Sundorph E}, \bibinfo{person}{Chaudron S},
  \bibinfo{person}{Gomez E}, \bibinfo{person}{Beullens K},
  \bibinfo{person}{Bozzola E}, \bibinfo{person}{Cataldo I},
  \bibinfo{person}{Hale L}, \bibinfo{person}{Kent M}, \bibinfo{person}{Montag
  C}, \bibinfo{person}{Nivins S}, \bibinfo{person}{O’reilly M},
  \bibinfo{person}{Rubæk L}, \bibinfo{person}{Schiøtz~Thorud H},
  \bibinfo{person}{Sterpenich V}, {and} \bibinfo{person}{Vandenbosch L}.}
  \bibinfo{year}{2025}\natexlab{}.
\newblock \bibinfo{title}{Minors’ health and social media: an
  interdisciplinary scientific perspective}.
\newblock
\showISBNx{978-92-68-24170-7 (online)}
\href{https://doi.org/10.2760/3795891}{doi:\nolinkurl{10.2760/3795891}}


\bibitem[Seiling et~al\mbox{.}(2025)]%
        {Seiling_Clara_Ohme_Klinger_Claes_2025}
\bibfield{author}{\bibinfo{person}{LK Seiling},
  \bibinfo{person}{Iglesias~Keller Clara}, \bibinfo{person}{Jakob Ohme},
  \bibinfo{person}{De~Vreese Claes}, {and} \bibinfo{person}{Ulrike Klinger}.}
  \bibinfo{year}{2025}\natexlab{}.
\newblock \showarticletitle{Data Access for Researchers under the Digital
  Services Act}.
\newblock  (\bibinfo{date}{Sept.} \bibinfo{year}{2025}).
\newblock
\href{https://doi.org/10.34669/wi.wpp/14}{doi:\nolinkurl{10.34669/wi.wpp/14}}


\bibitem[Smith et~al\mbox{.}(2021)]%
        {Smith2021DarkPatterns}
\bibfield{author}{\bibinfo{person}{K. Smith}, \bibinfo{person}{G. Bullen},
  {and} \bibinfo{person}{M. Huerta}.} \bibinfo{year}{2021}\natexlab{}.
\newblock \bibinfo{booktitle}{\emph{Dark Patterns in User Controls: Exploring
  YouTube’s Recommendation Settings}}.
\newblock \bibinfo{type}{{T}echnical {R}eport}. \bibinfo{institution}{Simply
  Secure}.
\newblock
\urldef\tempurl%
\url{https://simplysecure.org/blog/dark-patterns-in-user-controls-exploring-youtubes-recommendation-settings/}
\showURL{%
\tempurl}
\newblock
\shownote{Research report}.


\bibitem[Starks and Reich(2024)]%
        {starks_childrens_2024}
\bibfield{author}{\bibinfo{person}{Allison Starks} {and}
  \bibinfo{person}{Stephanie~Michelle Reich}.} \bibinfo{year}{2024}\natexlab{}.
\newblock \showarticletitle{Children’s sensemaking of algorithms and data
  flows across {YouTube} and social media}.
\newblock \bibinfo{journal}{\emph{Information and Learning Sciences}}
  \bibinfo{volume}{125}, \bibinfo{number}{9} (\bibinfo{date}{Aug.}
  \bibinfo{year}{2024}), \bibinfo{pages}{673--692}.
\newblock
\showISSN{2398-5348}
\href{https://doi.org/10.1108/ILS-12-2023-0201}{doi:\nolinkurl{10.1108/ILS-12-2023-0201}}


\bibitem[Sunstein(2017)]%
        {Sunstein2017}
\bibfield{author}{\bibinfo{person}{Cass~R. Sunstein}.}
  \bibinfo{year}{2017}\natexlab{}.
\newblock \bibinfo{booktitle}{\emph{\#Republic: Divided Democracy in the Age of
  Social Media}}.
\newblock \bibinfo{publisher}{Princeton University Press},
  \bibinfo{address}{Princeton, NJ}.
\newblock
\showISBNx{9780691175515}


\bibitem[Swart(2021)]%
        {Swart2021}
\bibfield{author}{\bibinfo{person}{Joëlle Swart}.}
  \bibinfo{year}{2021}\natexlab{}.
\newblock \showarticletitle{Experiencing Algorithms: How Young People
  Understand, Feel About, and Engage With Algorithmic News Selection on Social
  Media}.
\newblock \bibinfo{journal}{\emph{Social Media + Society}} \bibinfo{volume}{7},
  \bibinfo{number}{2} (\bibinfo{year}{2021}).
\newblock
\href{https://doi.org/10.1177/20563051211008828}{doi:\nolinkurl{10.1177/20563051211008828}}


\bibitem[{TikTok}(2024)]%
        {TikTok-assessment}
\bibfield{author}{\bibinfo{person}{{TikTok}}.} \bibinfo{year}{2024}\natexlab{}.
\newblock \bibinfo{booktitle}{\emph{DSA Risk Assessment Report 2024}}.
\newblock \bibinfo{type}{Systemic Risk Assessment}.
  \bibinfo{institution}{TikTok}.
\newblock
\urldef\tempurl%
\url{https://sf16-va.tiktokcdn.com/obj/eden-va2/zayvwlY_fjulyhwzuhy[/ljhwZthlaukjlkulzlp/DSA/TikTok_DSA_Risk_Assessment_Report_2024.pdf}
\showURL{%
\tempurl}


\bibitem[{UN Committee on the Rights of the Child}(2021)]%
        {UNCRC-GC25}
\bibfield{author}{\bibinfo{person}{{UN Committee on the Rights of the Child}}.}
  \bibinfo{year}{2021}\natexlab{}.
\newblock \bibinfo{title}{General comment No.~25 (2021) on children's rights in
  relation to the digital environment}.
\newblock \bibinfo{howpublished}{CRC/C/GC/25}.
\newblock
\urldef\tempurl%
\url{https://www.ohchr.org/en/documents/general-comments-and-recommendations/general-comment-no-25-2021-childrens-rights-relation}
\showURL{%
\tempurl}
\newblock
\shownote{2 March 2021. Last accessed September 3, 2026}.


\bibitem[Vaid et~al\mbox{.}(2024)]%
        {Vaid2024}
\bibfield{author}{\bibinfo{person}{Sumer~S. Vaid}, \bibinfo{person}{Lara
  Kroencke}, \bibinfo{person}{Mahnaz Roshanaei}, \bibinfo{person}{Sanaz
  Talaifar}, \bibinfo{person}{Jeffrey~T. Hancock}, \bibinfo{person}{Mitja~D.
  Back}, \bibinfo{person}{Samuel~D. Gosling}, \bibinfo{person}{Nilam Ram},
  {and} \bibinfo{person}{Gabriella~M. Harari}.}
  \bibinfo{year}{2024}\natexlab{}.
\newblock \showarticletitle{Variation in social media sensitivity across people
  and contexts}.
\newblock \bibinfo{journal}{\emph{Scientific Reports}} \bibinfo{volume}{14},
  \bibinfo{number}{1} (\bibinfo{year}{2024}), \bibinfo{pages}{6571}.
\newblock
\href{https://doi.org/10.1038/s41598-024-55064-y}{doi:\nolinkurl{10.1038/s41598-024-55064-y}}


\bibitem[Vera and Ghosh(2025)]%
        {vera_theyve_2025}
\bibfield{author}{\bibinfo{person}{Julie~A. Vera} {and}
  \bibinfo{person}{Sourojit Ghosh}.} \bibinfo{year}{2025}\natexlab{}.
\newblock \showarticletitle{"{They}'ve {Over}-{Emphasized} {That} {One}
  {Search}": {Controlling} {Unwanted} {Content} on {TikTok}'s {For} {You}
  {Page}}. In \bibinfo{booktitle}{\emph{Proceedings of the 2025 {CHI}
  {Conference} on {Human} {Factors} in {Computing} {Systems}}}
  \emph{(\bibinfo{series}{{CHI} '25})}. \bibinfo{publisher}{Association for
  Computing Machinery}, \bibinfo{address}{New York, NY, USA},
  \bibinfo{pages}{1--8}.
\newblock
\showISBNx{979-8-4007-1394-1}
\href{https://doi.org/10.1145/3706598.3713666}{doi:\nolinkurl{10.1145/3706598.3713666}}


\bibitem[Vigil et~al\mbox{.}(2026)]%
        {vigil_youth_2026}
\bibfield{author}{\bibinfo{person}{Samantha Vigil}, \bibinfo{person}{Drew
  Cingel}, \bibinfo{person}{Sarah Coyne}, \bibinfo{person}{Sonia Livingstone},
  \bibinfo{person}{Jane Shawcroft}, {and} \bibinfo{person}{Matthew Shawcroft}.}
  \bibinfo{year}{2026}\natexlab{}.
\newblock \bibinfo{title}{Youth {Digital} {Policy} {Repository}}.
\newblock
\href{https://doi.org/10.5281/ZENODO.21227420}{doi:\nolinkurl{10.5281/ZENODO.21227420}}


\bibitem[Wang et~al\mbox{.}(2024)]%
        {CHAITok}
\bibfield{author}{\bibinfo{person}{Ge Wang}, \bibinfo{person}{Jun Zhao},
  \bibinfo{person}{Samantha-Kaye Johnston}, \bibinfo{person}{Zhilin Zhang},
  \bibinfo{person}{Max Van~Kleek}, {and} \bibinfo{person}{Nigel Shadbolt}.}
  \bibinfo{year}{2024}\natexlab{}.
\newblock \showarticletitle{CHAITok: A Proof-of-Concept System Supporting
  Children's Sense of Data Autonomy on Social Media}. In
  \bibinfo{booktitle}{\emph{Proceedings of the 2024 CHI Conference on Human
  Factors in Computing Systems}} (Honolulu, HI, USA)
  \emph{(\bibinfo{series}{CHI '24})}. \bibinfo{publisher}{Association for
  Computing Machinery}, \bibinfo{address}{New York, NY, USA}, Article
  \bibinfo{articleno}{123}, \bibinfo{numpages}{19}~pages.
\newblock
\showISBNx{9798400703300}
\href{https://doi.org/10.1145/3613904.3642294}{doi:\nolinkurl{10.1145/3613904.3642294}}


\bibitem[Wang et~al\mbox{.}(2022)]%
        {Wang2022}
\bibfield{author}{\bibinfo{person}{Ge Wang}, \bibinfo{person}{Jun Zhao},
  \bibinfo{person}{Max Van~Kleek}, {and} \bibinfo{person}{Nigel Shadbolt}.}
  \bibinfo{year}{2022}\natexlab{}.
\newblock \showarticletitle{'Don't make assumptions about me!': Understanding
  Children's Perception of Datafication Online}.
\newblock \bibinfo{journal}{\emph{Proc. ACM Hum.-Comput. Interact.}}
  \bibinfo{volume}{6}, \bibinfo{number}{CSCW2}, Article
  \bibinfo{articleno}{419} (\bibinfo{date}{Nov.} \bibinfo{year}{2022}),
  \bibinfo{numpages}{24}~pages.
\newblock
\href{https://doi.org/10.1145/3555144}{doi:\nolinkurl{10.1145/3555144}}


\bibitem[Winstone et~al\mbox{.}(2026)]%
        {winstone_algorithmic_2026}
\bibfield{author}{\bibinfo{person}{Lizzy Winstone}, \bibinfo{person}{James
  Parsonage}, \bibinfo{person}{Lauren Cross}, \bibinfo{person}{Cassey Muir},
  \bibinfo{person}{Amie Randhawa}, \bibinfo{person}{Georgie MacArthur},
  \bibinfo{person}{Emma Garavini}, {and} \bibinfo{person}{Evangelina
  Asiedu-Addo}.} \bibinfo{year}{2026}\natexlab{}.
\newblock \showarticletitle{Algorithmic recommendation and adolescent mental
  health: a grounded theory study of social and commercial determinants}.
\newblock \bibinfo{journal}{\emph{BMC Public Health}} \bibinfo{volume}{26},
  \bibinfo{number}{1} (\bibinfo{date}{June} \bibinfo{year}{2026}),
  \bibinfo{pages}{2526}.
\newblock
\showISSN{1471-2458}
\href{https://doi.org/10.1186/s12889-026-28300-5}{doi:\nolinkurl{10.1186/s12889-026-28300-5}}


\bibitem[Wu et~al\mbox{.}(2026)]%
        {wu-rethinking-chi26}
\bibfield{author}{\bibinfo{person}{Mengke Wu}, \bibinfo{person}{Weizi Liu},
  \bibinfo{person}{Yanyun Wang}, \bibinfo{person}{Weiyu Ding}, {and}
  \bibinfo{person}{Mike Yao}.} \bibinfo{year}{2026}\natexlab{}.
\newblock \showarticletitle{Rethinking User Empowerment in AI Recommender
  System: Innovating Transparent and Controllable Interfaces}. In
  \bibinfo{booktitle}{\emph{Proceedings of the 2026 CHI Conference on Human
  Factors in Computing Systems}} \emph{(\bibinfo{series}{CHI '26})}.
  \bibinfo{publisher}{Association for Computing Machinery},
  \bibinfo{address}{New York, NY, USA}, Article \bibinfo{articleno}{1164},
  \bibinfo{numpages}{21}~pages.
\newblock
\showISBNx{9798400722783}
\href{https://doi.org/10.1145/3772318.3791914}{doi:\nolinkurl{10.1145/3772318.3791914}}


\bibitem[Yang et~al\mbox{.}(2024)]%
        {Yang2024}
\bibfield{author}{\bibinfo{person}{Yi Yang}, \bibinfo{person}{Ru-De Liu},
  \bibinfo{person}{Yi Ding}, \bibinfo{person}{Jingmin Lin},
  \bibinfo{person}{Zien Ding}, {and} \bibinfo{person}{Xiantong Yang}.}
  \bibinfo{year}{2024}\natexlab{}.
\newblock \showarticletitle{Time distortion for short-form video users}.
\newblock \bibinfo{journal}{\emph{Computers in Human Behavior}}
  \bibinfo{volume}{151} (\bibinfo{year}{2024}), \bibinfo{pages}{108009}.
\newblock
\showISSN{0747-5632}
\href{https://doi.org/10.1016/j.chb.2023.108009}{doi:\nolinkurl{10.1016/j.chb.2023.108009}}


\bibitem[Zarouali et~al\mbox{.}(2021)]%
        {AMCA_scale}
\bibfield{author}{\bibinfo{person}{Brahim Zarouali}, \bibinfo{person}{Sophie~C.
  Boerman}, {and} \bibinfo{person}{Claes~H. {de Vreese}}.}
  \bibinfo{year}{2021}\natexlab{}.
\newblock \showarticletitle{Is this recommended by an algorithm? The
  development and validation of the algorithmic media content awareness scale
  (AMCA-scale)}.
\newblock \bibinfo{journal}{\emph{Telematics and Informatics}}
  \bibinfo{volume}{62} (\bibinfo{year}{2021}), \bibinfo{pages}{101607}.
\newblock
\showISSN{0736-5853}
\href{https://doi.org/10.1016/j.tele.2021.101607}{doi:\nolinkurl{10.1016/j.tele.2021.101607}}


\bibitem[Zuiderveen~Borgesius et~al\mbox{.}(2016)]%
        {ZuiderveenBorgesius2016}
\bibfield{author}{\bibinfo{person}{Frederik Zuiderveen~Borgesius},
  \bibinfo{person}{Damian Trilling}, \bibinfo{person}{Judith M{\"o}ller},
  \bibinfo{person}{Bal{\'a}zs Bod{\'o}}, \bibinfo{person}{Claes~H. de Vreese},
  {and} \bibinfo{person}{Natali Helberger}.} \bibinfo{year}{2016}\natexlab{}.
\newblock \showarticletitle{Should we worry about filter bubbles?}
\newblock \bibinfo{journal}{\emph{Internet Policy Review}} \bibinfo{volume}{5},
  \bibinfo{number}{1} (\bibinfo{year}{2016}).
\newblock
\href{https://doi.org/10.14763/2016.1.401}{doi:\nolinkurl{10.14763/2016.1.401}}


\end{thebibliography}

\appendix

\section{AMCA statements}\label{app:amca}

In the following we list the original statements for each dimension of the AMCA scale by \citeauthor{AMCA_scale}~\cite{AMCA_scale}, followed by the German and French translations we used in the two workshops. The statements were answered on a 5-point Likert scale, ranging from 1 = ``not at all aware'' / ``Das weiss ich überhaupt nicht'' / ``Je ne sais pas du
tout'' to 5 = ``completely aware'' / ``Ich weiss darüber ganz genau Bescheid'' / ``Je sais tout à ce sujet exactement''.
We made sure that the wording of the statements would be understandable by the participants according to their age group.

\textbf{Content filtering (FIL)}
FIL1: Algorithms are used to recommend [media content] to me on [platform name]
    \begin{itemize}
        \item (DE) Algorithmen werden benutzt, um mir Beiträge/Inhalte in Sozialen Medien vorzuschlagen.
        \item (FR) Les algorithmes sont utilisés pour me suggérer des publications/contenus sur les réseaux sociaux.
    \end{itemize}
FIL2: Algorithms are used to prioritize certain [media content] above others
    \begin{itemize}
        \item (DE) Algorithmen sorgen dafür, dass bestimmte Beiträge/Inhalte stärker betont werden als andere.
        \item (FR) Les algorithmes font que certaines publications/contenus sont davantage mises en avant que d’autres.
    \end{itemize}
FIL3: Algorithms are used to tailor certain [media content] to me on [platform name]
    \begin{itemize}
        \item (DE) Mein Algorithmus auf Sozialen Medien passt Beiträge/Inhalte speziell für mich an.
        \item (FR) Mon algorithme sur les réseaux sociaux adapte les publications/contenus spécifiquement pour moi.
    \end{itemize}
FIL4: Algorithms are used to show someone else see different [media content] than I get to see on [platform name]
    \begin{itemize}
        \item (DE) Meine Freundinnen und Freunde sehen durch ihren Algorithmus andere Beiträge/Inhalte als ich.
        \item (FR) Mes ami·e·s voient, à cause de leur algorithme, des publications/contenus différents de ceux que je vois.
    \end{itemize}
\textbf{Automated decision-making (ADM)}
ADM1: Algorithms are used to show me [media content] on [platform name] based on automated decisions
    \begin{itemize}
        \item (DE) Mein Algorithmus entscheidet automatisch, welche Beiträge/Inhalte ich sehe.
        \item (FR) Mon algorithme décide automatiquement des publications/contenus que je vois.
    \end{itemize}
ADM2: Algorithms do not require human judgments in deciding which [media content] to show me on [platform name]
    \begin{itemize}
        \item (DE) Mein Algorithmus braucht keine Menschen, um zu entscheiden, welche Beiträge/Inhalte ich in sozialen Medien sehe.
        \item (FR) Mon algorithme n’a pas besoin d’intervention humaine pour déterminer quelles publications/contenus je vois sur les réseaux sociaux.
    \end{itemize}
ADM3: Algorithms make automated decisions on what [media content] I get to see on [platform name]
    \begin{itemize}
        \item (DE) Algorithmen entscheiden automatisch, welche Beiträge/Inhalte ich sehe.
        \item (FR) Les algorithmes décident automatiquement des publications/contenus que je vois.
    \end{itemize}
\textbf{Human-algorithm interplay (HAI)}
HAI1: The [media content] that algorithms recommend to me on [platform name] depend on my online behavior on that platform
    \begin{itemize}
        \item (DE) Was mir gezeigt wird, hängt davon ab, wie ich die Plattform benutze.
        \item (FR) Ce qui m’est montré dépend de la façon dont j’utilise la plateforme.
    \end{itemize}
HAI2: The [media content] that algorithms recommend to me on [platform name] depend on my online behavioral data
    \begin{itemize}
        \item (DE) Was mir auf Sozialen Medien gezeigt wird, hängt von den Spuren ab, die ich online hinterlasse (z.B. ob ich viele Fussball-Inhalte ansehe).
        \item (FR) Ce qui m’est montré sur les réseaux sociaux dépend des traces que je laisse en ligne (par exemple si je regarde beaucoup de contenus sur le football).
    \end{itemize}
HAI3: The [media content] that algorithms recommend to me on [platform name] depend on the data that I make available online
    \begin{itemize}
        \item (DE) Was mir gezeigt wird, hängt von den Daten ab, die ich online zur Verfügung stelle.
        \item (FR) Ce qui m’est montré dépend des données que je fournis en ligne.
    \end{itemize}
\textbf{Ethical considerations (ETH)}
ETH1: It is not always transparent why algorithms decide to show me certain [media content] on [platform name]
    \begin{itemize}
        \item (DE) Es ist nicht immer klar, warum mein Algorithmus mir bestimmte Beiträge/Inhalte zeigt.
        \item (FR) Il n’est pas toujours clair pourquoi mon algorithme me montre certains contenus/publications.
    \end{itemize}
ETH2: The [media content] that algorithms recommend to me on [platform name] can be subjected to human biases such as prejudices and stereotypes
    \begin{itemize}
        \item (DE) Die Beiträge/Inhalte, die mein Algorithmus mir vorschlägt, können von menschlichen Vorurteilen, wie Stereotypen, beeinflusst sein.
        \item (FR) Les publications/contenus que mon algorithme me propose peuvent être influencés par des préjugés humains, comme des stéréotypes.
    \end{itemize}
ETH3: Algorithms use my personal data to recommend certain [media content] on [platform name], and this has consequences for my online privacy
    \begin{itemize}
        \item (DE) Algorithmen nutzen meine persönlichen Daten, und das kann meine Online-Privatsphäre beeinflussen.
        \item (FR) Les algorithmes utilisent mes données personnelles, ce qui peut affecter ma vie privée en ligne.
    \end{itemize}

\section{Workshop Questionnaires}\label{app:workshopquestionnaires}

\subsection{Pre-Survey}\label{app:presurvey}
In the following we list the items of the pre-survey in both languages, along with an English translation. Possible answers are written here in English only for a more concise presentation.

\begin{enumerate}
    \item What is your pseudonymized (animal) name?\\
    \quad (DE) Was ist dein Tiername?\\
    \quad (FR) Quel est ton nom pseudonymisé?
    \item Which social media do you know?\\
    \quad (DE) Welche Sozialen Medien kennst du?\\
    \quad (FR) Quels réseaux sociaux connais-tu?\\
    Instagram | Facebook | Snapchat | Twitter/X | TikTok | Mastodon | LinkedIn | None | (Free text answer)
    \item Which social media do you use?\\
    \quad (DE) Welche Sozialen Medien benutzt du?\\
    \quad (FR) Quels réseaux sociaux utilises-tu?\\
    Instagram | Facebook | Snapchat | Twitter/X | TikTok | Mastodon | LinkedIn | None | (Free text answer)
    \item[(4)-(16)] AMCA statements, see Appendix~\ref{app:amca} \textit{[Type: 5-point Likert scale]}
    \item[(17)] How do you usually perceive content on social media? Biased = Content favors a particular opinion.\\
    Neutral = Content is balanced between different opinions.  \textit{[Type: 5-point Likert scale]}\\
    \quad (DE) Wie erlebst du Inhalte auf Sozialen Medien normalerweise? Einseitig = Die Inhalte bevorzugen eine bestimmte Meinung. Neutral = Die Inhalte sind ausgeglichen zwischen unterschiedlichen Meinungen. \\
    \quad (FR) Comment perçois-tu généralement les contenus sur les réseaux sociaux ?  Biaisé / Unilatéraux = les contenus favorisent une opinion particulière. Neutres = les contenus présentent un équilibre entre différentes opinions.
    \item[(18)] Do you think your own opinion is changed over time by content on social media? \textit{[Type: 5-point Likert scale]}\\
    \quad (DE) Glaubst du, dass deine eigene Meinung durch Inhalte auf Soziale Medien über die Zeit verändert wird?\\
    \quad (FR) Penses-tu que ta propre opinion est modifiée au fil du temps par les contenus sur les réseaux sociaux ?
    \item[(19)] How much do you trust the content you see on social media? \textit{[Type: 5-point Likert scale]}\\
    \quad (DE) Wie stark vertraust du den Inhalten, die du in Sozialen Medien siehst?\\
    \quad (FR) Dans quelle mesure fais-tu confiance aux contenus que tu vois sur les réseaux sociaux ?
    \item[(20)] How would you notice that content you see on social media is strongly biased? \textit{[Type: free text answer]}\\
    \quad (DE) Wie würdest du denn merken, dass Inhalte, die du auf Sozialen Medien siehst, stark einseitig sind?\\
    \quad (FR) Comment te rendrais-tu compte que les contenus que tu vois sur les réseaux sociaux sont fortement biaisés ou unilatéraux ?
\end{enumerate}

\subsection{Post-Survey}\label{app:postsurvey}

In the following we list the items of the post-survey in both languages, along with an English translation. Possible answers are written here in English only for a more concise presentation.

\begin{enumerate}
    \item What is your pseudonymized (animal) name?\\
    \quad (DE) Was ist dein Tiername?\\
    \quad (FR) Quel est ton nom pseudonymisé?
    \item On which platform have you ever experienced a filter bubble?\\
    \quad (DE) Auf welcher Platform hast du schon einmal eine Filterblase erlebt?\\
    \quad (FR) Sur quelle plateforme as-tu déjà vécu une bulle de filtres?\\
    Instagram|Facebook|Snapchat|Twitter/X|TikTok|Mastodon|LinkedIn|None
    \item What was/is the topic of the filter bubble? \textit{[Type: free text answer]}\\
    \quad (DE) Was war/ist das Thema der Filterblase?\\
    \quad (FR) Quel était le thème de cette bulle de filtres?
    \item How often do you think you experience filter bubbles when using social media? \textit{[Type: 5-point Likert scale]}\\
    \quad (DE) Wie oft glaubst du, dass du Filterblasen erlebst, wenn du Soziale Medien nutzt?\\
    \quad (FR) À quelle fréquence penses-tu être dans des bulles de filtres lorsque tu utilises les réseaux sociaux ?\\
    Very often|Often|Sometimes|Rarely|Never
    \item[(5)-(17)] AMCA statements, see Appendix~\ref{app:amca} \textit{[Type: 5-point Likert scale]}
\end{enumerate}

\end{document}